\documentclass[12pt]{article}

\usepackage{putex}
\usepackage{graphicx}
\usepackage{caption}
\usepackage{booktabs}
\usepackage{amsmath}
\usepackage{amssymb}
\usepackage{array}
\usepackage{bm}
\usepackage{multirow}
\usepackage{mathtools}
\usepackage{comment}
\usepackage{subcaption}
\usepackage{enumerate}
\usepackage{cite}
\usepackage{youngtab}
\usepackage{tensor}
\usepackage{slashed}
\usepackage[aligntableaux=center]{ytableau}
\usepackage[utf8]{inputenc}
\usepackage{rotating}
\usepackage{bigfoot}
\usepackage[
      colorlinks=true,
      linkcolor=blue,
      urlcolor=blue,
      filecolor=black,
      citecolor=red,
      linktocpage=true
      ]{hyperref}
\usepackage{dsfont}

\newcommand{\grp}[1]{\mathrm{#1}}
\newcommand{\ed}{\,.}
\newcommand{\ec}{\,,}

\newcommand{\grU}{\grp{U}}
\newcommand{\grSU}{\grp{SU}}
\newcommand{\grSO}{\grp{SO}}
\newcommand{\grUSp}{\grp{USp}}

\def\Tr{\mop{Tr}}
\newcommand {\be} {\begin {equation}}
\newcommand {\ee} {\end {equation}}

\newcommand {\bes} {\begin {equation*}}
\newcommand {\ees} {\end {equation*}}

\newcommand{\es}[2]{%
  \begin{equation}
    \begin{aligned}
      #2
    \end{aligned}
    \phantomsection\label{#1}%
  \end{equation}%
}

\newcommand{\CP}{\mathbb{CP}}

\newcommand{\cG}{{\mathcal G}}

\newcommand{\cL}{{\mathcal L}}
\newcommand{\cN}{{\mathcal N}}

\newcommand{\cP}{{\mathcal P}}

\newcommand{\cT}{{\mathcal T}}

\newcommand{\bea}{\begin{equation}\begin{aligned}}
\newcommand{\eea}[1]{\label{#1}\end{aligned}\end{equation}}

\newcommand{\beq}{\begin{equation}}
\newcommand{\eeq}{\end{equation}}

\usepackage[color=gray!10,textsize=scriptsize,linecolor=red]{todonotes}

\def\ie{\begin{equation}\begin{aligned}}
\def\fe{\end{aligned}\end{equation}}

\numberwithin{equation}{section}

\def\<{\langle}
\def\>{\rangle}

\usepackage{tikz}
\usetikzlibrary{decorations.pathmorphing, decorations.markings}
\usepackage{subcaption}

\begin{document}

\preprint{Imperial--TP--2026--DRP--2\\MIT-CTP/6178}

\institution{imperial}{Abdus Salam Centre for Theoretical Physics, Imperial College London,\cr London SW7 2AZ, UK}
\institution{MIT}{Center for Theoretical Physics -- a Leinweber Institute,\cr Massachusetts Institute of Technology, Cambridge, MA 02139, USA}
\institution{NYU}{Center for Cosmology and Particle Physics, New York University,\cr New York, NY 10003, USA}

\title{AdS$_4$ Veneziano amplitudes\\ from flavored ABJM}

\authors{Shai M.~Chester,\worksat{\imperial} Ross Dempsey,\worksat{\MIT} Pietro Ferrero,\worksat{\NYU}  and Daniele R. Pavarini\worksat{\imperial} }

\abstract{
We compute AdS Veneziano amplitudes for type IIA gluon scattering on D6-branes wrapping AdS$_4\times \mathbb{RP}^3$, to second order in the small-curvature expansion. To this end we derive the superblock expansion of the flavor-current correlators of the dual 3d $\mathcal{N}=3$ flavored ABJM theory, and match its flat-space limit to an ansatz for the amplitudes as worldsheet integrals of single-valued multiple polylogarithms. The first curvature correction is fixed up to one parameter, which we determine in two independent ways: from the second curvature correction combined with the shadow symmetry and the non-degeneracy of the leading Regge trajectories, or from an integral constraint that we derive from supersymmetric localization. The second curvature correction is fixed up to one further parameter, for which we conjecture a value by comparing the open-string spectrum with the closed-string spectrum. Our results fix the higher-derivative corrections to the gluon effective action in AdS$_4$ up to order $D^4F^4$ at finite radius.
}
\date{}

\maketitle

\tableofcontents
\newpage

\section{Introduction}\label{sec:intro}

The Veneziano amplitude describes scattering of open strings in flat space string theory, and takes the compact form \cite{Veneziano:1968yb}
\es{VenIntro}{
V(S,T)&=\frac{1}{S+T} \int_0^1 dz \, z^{-S-1} (1-z)^{-T-1}=-\frac{\Gamma(-S) \Gamma(-T)}{\Gamma(1-S-T)}\,.
 }
The Mandelstam variables $S$ and $T$ are defined in terms of momenta $p_i$ as $S=-\ell_s^2(p_1+p_2)^2$ and $T=-\ell_s^2(p_1+p_4)^2$, where $\ell_s$ is the string length. Its form as an integral over the boundary of the upper half plane was part of the inspiration for string theory. The Virasoro-Shapiro amplitude plays a similar role for closed string scattering in flat space string theory \cite{Virasoro:1969me,Shapiro:1970gy}. 

String theory should be definable in any background, but many curved spacetimes---including the AdS backgrounds of holography---require Ramond-Ramond (RR) flux, which cannot be described by the standard on-shell Neveu-Schwarz-Ramond (NSR) worldsheet formalism. As a result, we do not know the analogues of the Veneziano and Virasoro-Shapiro amplitudes in curved spacetime.\footnote{For some backgrounds integrability offers a partial substitute: the quantum spectral curve (QSC) gives the planar spectrum of closed strings at finite $R/\ell_s$ in AdS$_5\times S^5$ \cite{Gromov:2013pga,Gromov:2023hzc}, AdS$_4\times\mathbb{CP}^3$ \cite{Aharony:2008ug,Bombardelli:2018bqz,Cavaglia:2014exa}, and AdS$_3\times S^3\times T^4$ (for which the QSC is so far only understood in the case of pure RR flux) \cite{Cavaglia:2021eqr,Ekhammar:2021pys,Ekhammar:2026ykk}. The strong-coupling spectrum on the lowest Regge trajectory has also recently been computed for AdS$_3\times S^3\times M_4$ \cite{Alday:2026jkn}. However, these methods do not yield scattering amplitudes, and moreover no analogue is known for open strings.}

The worldsheet bootstrap method~\cite{Alday:2022xwz,Alday:2022uxp,Alday:2023mvu,Alday:2023jdk} has yielded progress on AdS scattering of both open and closed strings, in an expansion in the AdS curvature around flat space. The method starts with a Borel transform of the Mellin amplitude of the dual CFT correlator, which reduces to the flat-space amplitude as $R/\ell_s\to\infty$ (where
$R$ is the AdS radius)~\cite{Penedones:2010ue}. Each correction is then constrained in two ways. On the one hand, the superconformal block expansion fixes its poles in terms of OPE data; on the other hand, it is assumed to be a worldsheet integral of the Veneziano or Virasoro-Shapiro type, with an integrand that is a linear combination of single-valued multiple polylogarithms~\cite{Alday:2023jdk}. Matching the poles of the ansatz to the block expansion fixes the integrand, and with it the OPE data, up to some number of unknown parameters.

For closed strings, this method fixes the first AdS curvature correction on AdS$_5\times S^5$ \cite{Alday:2022xwz,Fardelli:2023fyq}, AdS$_4\times \mathbb{CP}^3$ \cite{Chester:2024esn}, and AdS$_3\times S^3\times M_4$ backgrounds (for $M_4\in \{T^4,K3\}$)\footnote{These are the cases with small $\mathcal{N}=4$ supersymmetry, as opposed to $M_4=S^3\times S^1$ that has large $\mathcal{N}=4$ supersymmetry. The AdS correlator was computed here for pure RR flux.} \cite{Chester:2024wnb,Jiang:2025oar}. These results yield predictions for the leading correction to scaling dimensions on the leading Regge trajectory, which match results from the QSC \cite{Gromov:2023hzc,Bombardelli:2018bqz,Cavaglia:2014exa} and from string field theory for these backgrounds~\cite{Cho:2026kue}. The second AdS curvature correction for closed strings is not fully fixed by the worldsheet bootstrap, but remaining undetermined parameters can be found from QSC results \cite{Alday:2023mvu,Chester:2024esn}; the resulting OPE coefficients on the leading Regge trajectory agree with results from the planar numerical bootstrap combined with localization \cite{Caron-Huot:2024tzr}, as well as from the QSC \cite{Ekhammar:2026sli}. The low-energy expansions of these correlators are further constrained by the analytic bootstrap \cite{Alday:2014tsa,Binder:2019mpb} and by integral constraints from supersymmetric localization \cite{Rastelli:2017udc,Binder:2019mpb,Chester:2020dja,Binder:2019jwn,Pestun:2007rz,Kapustin:2010xq,Nosaka:2015iiw}, and combining these with the worldsheet bootstrap fixes many higher-derivative corrections to supergravity.

Open strings are more difficult: the QSC relies on the integrability of closed strings, and no exact integrable description of open strings ending on flavor branes is known. The one example studied so far is open-string scattering on four D7-branes and an O7-plane probing $N$ D3 branes, with fixed-point locus AdS$_5\times S^3$. This scattering is dual to the flavor multiplet correlator in a 4d $\mathcal{N}=2$ $\grUSp(2N)$ gauge theory with $\grSO(8)$ flavor symmetry. In that case, the bootstrap fixed the first curvature correction completely \cite{Alday:2024yax} and the second up to one parameter \cite{Alday:2024ksp}, which was determined using the $D^2F^4$ coefficient from analytic bootstrap along with localization \cite{Behan:2023fqq,Chester:2022sqb}. The AdS Veneziano amplitude was then shown to satisfy AdS monodromy relations \cite{Alday:2025cxr}, and its leading Regge trajectory approximately matches an upper bound from the planar numerical bootstrap combined with localization \cite{Chester:2026uro}.

With only a single example, it is difficult to tell which features of these amplitudes are universal and which are special to AdS$_5$ and the dual 4d $\mathcal{N}=2$ CFT. In this paper we study an example that differs in the holographic dimension and supersymmetry: two stacks of $N_f$ D6-branes wrapping AdS$_4\times\mathbb{RP}^3$ in the AdS$_4\times\mathbb{CP}^3$ background of ABJM theory, which differ by the $\mathbb Z_2$ Wilson line on $\mathbb{RP}^3$~\cite{Gaiotto:2009tk}. This setup is dual to a three-dimensional $\mathcal{N}=3$ $\grU(N)_k \times \grU(N)_{-k}$ Chern-Simons-matter theory with $N_f$ fundamental hypermultiplets coupled to each gauge group and a $U(N_f)\times U(N_f)$ global symmetry; this theory is known as flavored ABJM theory \cite{Okuyama:2011su,Gaiotto:2009tk,Hikida:2009tp,Ammon:2009wc}. 

The open strings are dual to the flavor-current multiplet of one of the two $\grU(N_f)$ symmetries. This multiplet is $\tfrac13$-BPS, so its correlators are not all related by supersymmetry; it contains a dimension-1 scalar $\phi$ and a dimension-2 pseudoscalar $M$, and we show that $\langle \phi\phi\phi\phi\rangle$ and $\langle \phi\phi MM\rangle$ are the independent correlators. Our main results are the AdS Veneziano amplitudes corresponding to each of these correlators.

To compute these, we first derive the superconformal block expansion of these correlators, using established methods \cite{Binder:2020ckj,Bobev:2015jxa,Bobev:2017jhk}. There are four families of long multiplets exchanged in these correlators, denoted $A$, $B$, $C$, and $D$; we find superblocks for each. Then, using the worldsheet bootstrap, we can fix the first AdS curvature correction of the amplitudes up to one parameter, $c_D$, which sets the relation between OPE coefficients for the $A$ and $D$ multiplets. We can determine $c_D = -\tfrac{11}{8}$ using the second curvature correction combined with the shadow symmetry relations \cite{Dolan:2003hv,Dolan:2011dv,Caron-Huot:2024tzr} and the non-degeneracy assumption for the leading Regge trajectories. The worldsheet bootstrap, with the two aforementioned conditions, also fixes the second curvature correction up to a single unknown parameter $x$. Using these first two corrections, we can read off scaling dimensions of the leading Regge trajectories for each family of long multiplet, up to the value of $x$. They are given by the classical folded string result of \cite{Alday:2024yax} up to quantum corrections; the first quantum correction is the same for all four families, and in terms of the mass level $\delta$ (with flat-space mass $M^2=\delta/\ell_s^2$), it is given by $-\tfrac{\sqrt{\delta}}{4}(\ell_s/R)$. The full result for the leading trajectories is given in \eqref{introDelta}.

To find $x$, we compare the open-string spectrum with the closed-string spectrum computed from the AdS${}_4\times \mathbb{CP}^3$ Virasoro-Shapiro amplitude in \cite{Chester:2024esn}. Pairing trajectories by their superconformal Casimir relates the $A$ and $B$ trajectories here to the even- and odd-spin closed-string trajectories, similarly to what was observed for the closed \cite{Alday:2023mvu} and open \cite{Alday:2024yax,Alday:2024ksp} strings on AdS${}_5$. Using a criterion relating data of subleading Regge trajectories in the closed and open string cases, we conjecture $x=\tfrac{5}{16}$. This conjecture is supported by the fact that the same criterion, when applied in AdS$_5$, reproduces a coefficient in~\cite{Alday:2024ksp} whose value is known from supersymmetric localization. We can therfore fix the $F^4$, $D^2F^4$, and $D^4F^4$ higher-derivative corrections to the $F^2$ SYM exchange term at finite AdS radius. We also prove that the amplitudes obtained from the bootstrap automatically satisfy the AdS monodromy relations at any order in the curvature expansion.

Finally, we turn to localization constraints on our flavored ABJM correlators. We derive an integral constraint on the correlators we study from the fourth mass derivative of the sphere free energy, and we compute that derivative at large $N$ using the Fermi-gas method of \cite{Marino:2011eh}. Our constraint requires the tree-level correlators to integrate to zero at all orders in $(\ell_s/R)^2$. This independently fixes $c_D = -\tfrac{11}{8}$, but it is satisfied through order $(\ell_s/R)^8$ for any value of $x$, so that in our case localization cannot independently determine $x$. 

The rest of this paper is organized as follows. In Section~\ref{sec:Flav-Corre} we define the correlators and derive their superblock expansion, flat-space limit, and shadow symmetry relations. In Section~\ref{sec:AdS} we carry out the worldsheet bootstrap. In Section~\ref{sec:localization} we derive the integrated constraint from localization and we impose it on the low-energy expansion of the amplitudes. In Section~\ref{sec:compare}, we compare with closed-string data in order to conjecture $x=\tfrac{5}{16}$. We conclude in Section~\ref{sec:conclusion}. Technical details of the calculations are given in the various Appendices.

\section{Flavor multiplet correlators}
\label{sec:Flav-Corre}

In this section we define the two correlators that we study, their superconformal block expansion and their color-ordered Mellin amplitudes, and we give their gluon-exchange term.
We then take the flat-space limit, read off the spectrum of string states and their leading OPE coefficients from the poles of the flat amplitude, and show that a shadow symmetry of the superblocks gives additional information on the OPE data at odd orders in the curvature expansion in terms of those at lower orders. These are all the CFT inputs to the worldsheet bootstrap of Section~\ref{sec:AdS}.

We work in the planar limit of flavored ABJM theory: $N,k\to\infty$ with $\lambda=N/k$ fixed, and with fixed $N_f$. The D6-branes are probes of the AdS$_4\times\mathbb{CP}^3$ background, so the AdS/CFT dictionary is the same as for ABJM theory \cite{Aharony:2008ug,Bergman:2009zh,Aharony:2009fc},
\begin{equation}\label{eq:dictionary}
    (R/\ell_s)^4 \equiv \nu = 2\pi^2\left(\lambda-\frac{1}{24}\right) + O(1/k)\,.
\end{equation}
The flavor-current multiplet is $\tfrac13$-BPS, like the stress-tensor multiplet of 3d $\mathcal{N} = 6$ theories dual to closed strings. Thus, not all of the correlators of this multiplet will be related by supersymmetry.

\subsection{Correlators}
\label{sec:Corr}
The theory has a $\grU(N_f)\times \grU(N_f)$ flavor symmetry, one factor rotating the $N_f$ hypermultiplets charged under each gauge group. We consider the flavor-current multiplet of the $\grSU(N_f)$ that acts on the hypermultiplets charged under $\grU(N)_k$. Its conformal primaries are given in Table~\ref{tab:multiplet}~\cite{Cordova:2016emh}, where we use the index $A$ for the vector representation of the $SO(3)_R$ $R$-symmetry and the index $a$ for the adjoint representation of $SU(N_f)$.
The superconformal primary is the moment map $\phi^{a,A}$ with $\Delta=1$, and the pseudoscalar $M^{a,A}$ is a superconformal descendant with $\Delta=2$.
\begin{table}[t]
\centering
\begin{tabular}{ccccc}
\toprule
operator & $\Delta$ & spin & $SO(3)_R$ & parity\\ \midrule
$\phi^{a,A}$ & $1$ & $0$ & $\mathbf3$ & $+$\\
$\chi^a_\alpha$ & $3/2$ & $1/2$ & $\mathbf1$ & \\
$\lambda^{a,A}_\alpha$ & $3/2$ & $1/2$ & $\mathbf3$ & \\
$j^a_{\alpha,\beta}$ & $2$ & $1$ & $\mathbf1$ & $+$\\
$M^{a,A}$ & $2$ & $0$ & $\mathbf3$ & $-$\\
\bottomrule
\end{tabular}
\caption{The conformal primaries of the flavor-current multiplet $\Phi$. All of them are in the adjoint representation of the flavor group $SU(N_f)$.}
\label{tab:multiplet}
\end{table}
We normalize the scalars as
\es{normalize-scalars}{\langle\phi^{a,A}(x)\phi^{b,B}(0)\rangle=\frac{\delta^{ab}\delta^{AB}}{x^2}, \qquad \langle M^{a,A}(x)M^{b,B}(0)\rangle=-\frac{\delta^{ab}\delta^{AB}}{x^4} \ec}
so that $M$ is anti-Hermitian in our conventions; the Hermitian pseudoscalar is $iM$.

Scalar correlators with an odd number of $M$'s vanish, since a parity-odd four-point function of scalars vanishes in three dimensions. The correlator $\langle MMMM\rangle$ is fixed by the Ward identities in terms of $\langle \phi\phi\phi\phi\rangle$ and $\langle \phi\phi MM\rangle$, so we will only need those two:
\es{corre-R-structeres}{
	\langle\phi^{a,A}\phi^{b,B}\phi^{c,C}\phi^{d,D}\rangle&=\frac{\beta^i\,G^{abcd}_{\phi\phi,i}(U,V)}{x_{12}^2x_{34}^2},\qquad
\langle\phi^{a,A}\phi^{b,B}M^{c,C}M^{d,D}\rangle=\frac{\beta^i\,G^{abcd}_{\phi M,i}(U,V)}{x_{12}^2x_{34}^4}\,,}
where $U=\frac{x_{12}^2x_{34}^2}{x_{13}^2x_{24}^2}$ and $V=\frac{x_{14}^2x_{23}^2}{x_{13}^2x_{24}^2}$ are the cross ratios, and the sum over $i$ runs over the $R$-symmetry structures
\es{R-structures}{
\beta^i=\{\delta^{AB}\delta^{CD},\ \delta^{AC}\delta^{BD},\ \delta^{AD}\delta^{BC}\}\,.
}

We will use the Mellin representation given, for external scalars of dimensions $\Delta_k$, by
\es{mellin-general}{
	\langle O_1O_2O_3O_4\rangle=\int\frac{ds\,dt}{(4\pi i)^2}\,M(s,t)\prod_{k<l}\Gamma(\delta_{kl})\,x_{kl}^{-2\delta_{kl}},
}
where $\delta_{12}=\frac{\Delta_1+\Delta_2-s}2$, $\delta_{34}=\frac{\Delta_3+\Delta_4-s}2$, $\delta_{14}=\frac{\Delta_1+\Delta_4-t}2$, $\delta_{23}=\frac{\Delta_2+\Delta_3-t}2$, $\delta_{13}=\frac{\Delta_1+\Delta_3-u}2$, $\delta_{24}=\frac{\Delta_2+\Delta_4-u}2$, and $s+t+u=\sum_k\Delta_k$.
For the correlators of interest this becomes
\es{}{G^{abcd}_{\phi\phi,i}(U,V)=\int\frac{ds\,dt}{(4\pi i)^2}\,U^{\frac s2}V^{\frac t2-1}\,\Gamma^2\!\Big(1-\frac s2\Big)\Gamma^2\!\Big(1-\frac t2\Big)\Gamma^2\!\Big(1-\frac u2\Big)M^{abcd}_{\phi\phi,i}(s,t),\quad s+t+u=4,\nonumber}
\vspace*{-0.5cm}
\es{mellin-corr}{
G^{abcd}_{\phi M,i}(U,V)\!=\!\!\int\!\frac{ds\,dt}{(4\pi i)^2}\,U^{\frac s2}V^{\frac t2-\frac32}\,\Gamma\big(1-\tfrac s2\big)\Gamma\big(2-\tfrac s2\big)\Gamma^2\big(\tfrac{3-t}2\big)\Gamma^2\big(\tfrac{3-u}2\big)M^{abcd}_{\phi M,i}(s,t), \!\quad s\!+\!t\!+\!u\!=\!6\,.}

\subsection{Superconformal block expansion}
\label{sec:blocks}
Both correlators have a superconformal block expansion in each of their channels, which we derive in Appendix~\ref{sec:block-exp} by computing the action of the superconformal Casimir operator, following a similar derivation for the stress tensor correlator in 3d $\mathcal{N}=6$ theories \cite{Binder:2020ckj}.
In the $(12)(34)$ channel of $\langle\phi\phi\phi\phi\rangle$ it reads
\es{superOPE}{
G^{abcd}_{\phi\phi,i}(U,V)=\delta^{ab}\delta^{cd}\,\delta_{i,1}+\sum_RP_R^{ab,cd}\sum_{\mathcal O}\varepsilon_f^{(R)}\,\lambda^2_{\Phi\Phi\mathcal O}\,\mathcal G^{\mathcal O}_{\phi\phi,i}(U,V)\ec
}
where the first term is the identity, $P_R^{ab,cd}$ is the projector onto the representation $R\subset\mathbf{adj}\otimes\mathbf{adj}$ of the flavor group, with flavor parity\footnote{$\varepsilon_f$ is $+1$ or $-1$ for representations in the symmetric or antisymmetric product $\mathbf{adj}\times\mathbf{adj}$ respectively and it is unrelated to the spacetime parity $\mathcal{P}$.} $\varepsilon_f$ (with implicit $R$-dependence) defined by $P_R^{ab,dc}=\varepsilon_f P_R^{ab,cd}$, and the second sum runs over the superconformal multiplets $\mathcal O$ that transform in $R$.
Each superblock is a finite sum of conformal blocks,
\es{superblock}{
\mathcal G^{\mathcal O}_{\phi\phi,i}(U,V)=\sum_{O\in\mathcal O}a_O\,K_{\mathbf r}^{\ i}\,g_{\Delta',\ell'}(U,V)\ec
}
over the conformal primaries $O=\{\mathbf r,\Delta',\ell'\}$ of $\mathcal O$, where $K_{\mathbf r}^{\ i}$ projects onto the representation $\mathbf r$ of $SO(3)_R$ and $g_{\Delta',\ell'}$ is a conformal block, both normalized as in Appendix~\ref{sec:block-exp}.
The correlator $\langle\phi\phi MM\rangle$ has two inequivalent channels: the $(12)(34)$ channel, where $\phi\times\phi$ is matched to $M\times M$, and the $(14)(23)$ channel, where $\phi\times M$ is matched to $\phi\times M$. We define its superblocks $\mathcal G^{\mathcal O}_{MM,i}$ and $\mathcal G^{\mathcal O}_{\phi M,i}$ in these two channels in the same way as~\eqref{superblock}, with coefficients $b_O$ and $c_O$ in place of $a_O$.
Note that each multiplet $\mathcal O$ has a single OPE coefficient $\lambda^2_{\Phi\Phi\mathcal O}$, which fixes its couplings to $\phi\phi$, $MM$ and $\phi M$; this coefficient therefore multiplies the $\mathcal{O}$ superblock in every channel of both correlators, so $\langle\phi\phi MM\rangle$ has no independent OPE data of its own.

Table~\ref{tab:superblocks} lists the superblocks that we use: the flavor-current multiplet $\Phi$, which gives the gluon-exchange term, and the long multiplets, which give the massive poles of the amplitudes.
The other short and semishort multiplets that can appear in $\phi\times\phi$, which include the stress tensor multiplet, are given with their superblocks in Appendix~\ref{app:short}.
The long multiplets in $\phi\times\phi$ have an $R$-singlet superconformal primary of dimension $\Delta$ and of integer or half-integer spin $\ell$.
They are further distinguished by the parity of the superconformal primary in the multiplet.
This gives four families of multiplets, $A$ and $D$ for integer $\ell$ and $B$ and $C$ for half-integer $\ell$, each with one superblock.
\begin{table}[t]
\centering
{\renewcommand{\arraystretch}{1.3}
\begin{tabular}{p{2in}p{2in}cc}
\toprule
superblock & normalization & $\cP$ & $\varepsilon_f$\\ \midrule
$\Phi$ & $(a_{\mathbf3,1,0},\,a_{\mathbf1,2,1})=(1,\frac32)$ & $+$ & $-1$\\
$A_{\Delta,\ell}$, integer $\ell$ & $a_{\mathbf1,\Delta,\ell}=1$ & $+$ & $(-1)^\ell$\\
$D_{\Delta,\ell}$, integer $\ell$ & $a_{\mathbf1,\Delta+1,\ell}=1$ & $-$ & $(-1)^\ell$\\
$B_{\Delta,\ell}$, half-integer $\ell$ & $a_{\mathbf1,\Delta+\frac32,\ell+\frac32}=1$ & $+$ & $(-1)^{\ell+\frac32}$\\
$C_{\Delta,\ell}$, half-integer $\ell$ & $a_{\mathbf1,\Delta+\frac32,\ell+\frac12}=1$ & $-$ & $(-1)^{\ell-\frac32}$\\
\bottomrule
\end{tabular}}
\caption{The superblocks of $\phi\times\phi$ and their normalizations, in terms of the coefficients $a_O \equiv a_{\mathbf r,\Delta',\ell'}$ of~\eqref{superblock}, the parity eigenvalue $\cP$ of the superconformal primary, and the flavor parity $\varepsilon_f$ of the flavor representations in which they appear. Here $\Phi$ is the flavor-current multiplet, and $A$, $B$, $C$ and $D$ are the families of long multiplets, each labeled by the dimension $\Delta$ and the spin $\ell$ of their superconformal primary. The conformal primaries $\{\mathbf r,\Delta',\ell'\}$ in $\phi\times\phi$ are parity even, and the superconformal primary has parity $(-1)^{\Delta'-\Delta-\ell'+\ell}$ relative to them.}
\label{tab:superblocks}
\end{table}

The flavor-current multiplet $\Phi$ is exchanged in the adjoint representation, for which $\varepsilon_f=-1$. Since it is short, its superblocks are simple enough to write here, and we need them to normalize the gluon-exchange term in Section~\ref{sec:planar}.
Of its conformal primaries in Table~\ref{tab:multiplet}, only $\phi$ and $j$ appear in $\phi\times\phi$, and only $j$ in $M\times M$, since $\langle M\phi\phi\rangle=\langle MM\phi\rangle=0$,\footnote{It is easy to show that the Ward identities of $\langle\lambda\phi\phi\rangle$ and $\langle\lambda M\phi\rangle$ imply $\langle M\phi\phi\rangle=0$ and $\langle MM\phi\rangle=0$, respectively.} and the superconformal Casimir equation gives\footnote{Up to the normalizations of the conformal blocks and of the $R$-symmetry structures, $\mathcal G^{\Phi}_{\phi\phi,i}$ is the superblock of the flavor-current multiplet in $3d$ $\cN=4$ theories~\cite{Bobev:2017jhk,Alday:2021odx}, whose moment map is a triplet of only one of the two $SU(2)$ factors of the $R$-symmetry and whose multiplet therefore contains the same conformal primaries as $\Phi$.}
\es{shortblock}{
\mathcal G^{\Phi}_{\phi\phi,i}=K_{\mathbf3}^{\ i}\,g_{1,0}+\frac32\,K_{\mathbf1}^{\ i}\,g_{2,1}\ec\qquad
\mathcal G^{\Phi}_{MM,i}=-\frac32\,K_{\mathbf1}^{\ i}\,g_{2,1}\,.
}
$\Phi$ does not appear in $\phi\times M$, since $\langle\phi M\phi\rangle=\langle\phi MM\rangle=0$ and parity forbids $\langle\phi Mj\rangle$. The superblocks of the long multiplets are finite sums of many conformal blocks; we give their coefficients in Appendix~\ref{sec:block-exp} and in the ancillary file.

\subsection{Planar limit}\label{sec:planar}
In the planar limit, the flavor dependence of the amplitudes is only through single-trace invariant tensors. For $\langle\phi\phi\phi\phi\rangle$, we can write the amplitude $M^{abcd}_{\phi\phi,i}$ appearing in \eqref{mellin-corr} in terms of a color-ordered amplitude $M_{\phi\phi,i}(s,t)$ as
\es{colorPP}{
&M^{abcd}_{\phi\phi,i}=-\frac4{\pi^2k_F}\Big[\big(\Tr(T^aT^bT^cT^d)+\Tr(T^aT^dT^cT^b)\big)\,M_{\phi\phi,i}(s,t)\\
&\qquad+\big(\Tr(T^aT^dT^bT^c)+\Tr(T^aT^cT^bT^d)\big)\,\big(M_{\phi\phi,2},M_{\phi\phi,3},M_{\phi\phi,1}\big)_i(t,u)\\
&\qquad+\big(\Tr(T^aT^cT^dT^b)+\Tr(T^aT^bT^dT^c)\big)\,\big(M_{\phi\phi,3},M_{\phi\phi,1},M_{\phi\phi,2}\big)_i(u,s)\Big]\ec
}
where the generators are Hermitian with $\Tr(T^aT^b)=\frac12\delta^{ab}$, and $k_F$ is the flavor central charge, defined by the two-point function of the flavor current in~\eqref{JKnorm}.
As in flat-space open-string amplitudes, each trace appears together with its reflection, multiplying the same function.
The reflection of the ordering exchanges $s\leftrightarrow t$ and the $R$-symmetry structures $\beta^1\leftrightarrow\beta^3$, so consistency requires
\es{crossPP}{
M_{\phi\phi,2}(s,t)=M_{\phi\phi,2}(t,s)\ec\qquad M_{\phi\phi,1}(s,t)=M_{\phi\phi,3}(t,s)\ec
}
and $M_{\phi\phi,3}$ is determined by $M_{\phi\phi,1}$.
Since $\Tr(T^aT^bT^cT^d)^*=\Tr(T^aT^dT^cT^b)$, this form makes the correlator real, and the sum over the three inequivalent orderings makes it Bose symmetric.

For $\langle\phi\phi MM\rangle$, we have less crossing symmetry, so fewer orderings are related. We distinguish orderings in which the two $\phi$ operators are adjacent (adj) or alternating (alt), and write
\es{colorPM}{
&M^{abcd}_{\phi M,i}=-\frac4{\pi^2k_F}\Big[\big(\Tr(T^aT^bT^cT^d)+\Tr(T^aT^dT^cT^b)\big)\,M^{\rm adj}_{\phi M,i}(s,t)\\
&\qquad+\big(\Tr(T^aT^bT^dT^c)+\Tr(T^aT^cT^dT^b)\big)\,\big(M^{\rm adj}_{\phi M,1},M^{\rm adj}_{\phi M,3},M^{\rm adj}_{\phi M,2}\big)_i(s,u)\\
&\qquad+\big(\Tr(T^aT^cT^bT^d)+\Tr(T^aT^dT^bT^c)\big)\,M^{\rm alt}_{\phi M,i}(s,t)\Big]\ed
}
For the adjacent ordering the reflection maps the ordering to itself with the two $\phi$ and the two $M$ exchanged, which leaves $s$, $t$ and each $\beta^i$ unchanged, so the three components of $M^{\rm adj}_{\phi M,i}$ are independent.
For the alternating ordering the reflection exchanges the two $M$, and thus $t\leftrightarrow u$ and $\beta^2\leftrightarrow\beta^3$, which gives
\es{crossalt}{
M^{\rm alt}_{\phi M,1}(s,t)=M^{\rm alt}_{\phi M,1}(s,u)\ec\qquad M^{\rm alt}_{\phi M,3}(s,t)=M^{\rm alt}_{\phi M,2}(s,u)\ec
}
so that $\langle\phi\phi MM\rangle$ is described by five independent functions.
The $s$ channel corresponds to $\phi\phi\to MM$, while the $t$ and $u$ channels involve the $\phi\times M$ OPE, so $M^\text{adj}_{\phi M,i}$ has poles in $s$ and $t$ while $M^\text{alt}_{\phi M,i}$ has poles in $t$ and $u$.\footnote{The correlator $\langle\phi M\phi M\rangle$ is the same function with the points relabeled, so its color orderings are $M^{\rm adj}_{\phi M}$ and $M^{\rm alt}_{\phi M}$ at permuted arguments.
It enters our discussion only through its superconformal block expansion, which gives the OPE data in the $\phi\times M$ channel.}

The gluon-exchange term, which we label SYM, is the tree-level amplitude of the super-Yang-Mills theory on the D6-branes, and only the flavor-current multiplet is exchanged in it. For $\langle\phi\phi\phi\phi\rangle$ it was computed in~\cite{Alday:2021odx}, and in our conventions it reads
\es{SYMMellin}{
M^{\rm SYM}_{\phi\phi,1}&=\frac{s+t-2}{s}-\frac1{2\sqrt\pi}\bigg[\frac{(s+2t-4)\,\Gamma(\frac12-\frac s2)}{s\,\Gamma(1-\frac s2)}+\frac{\Gamma(\frac12-\frac t2)}{\Gamma(1-\frac t2)}\bigg]\ec\\
M^{\rm SYM}_{\phi\phi,2}&=-1+\frac1{2\sqrt\pi}\bigg[\frac{\Gamma(\frac12-\frac s2)}{\Gamma(1-\frac s2)}+\frac{\Gamma(\frac12-\frac t2)}{\Gamma(1-\frac t2)}\bigg]\ec
}
with $M^{\rm SYM}_{\phi\phi,3}(s,t)=M^{\rm SYM}_{\phi\phi,1}(t,s)$.
For $\langle\phi\phi MM\rangle$ only the current $j$ is exchanged, in the $s$ channel, with coefficient $\lambda_{\phi\phi j}\lambda_{MMj}$. The Ward identity of the current gives $\lambda_{MMj}=-\lambda_{\phi\phi j}$, where the sign reflects the negative two-point function of $M$ in~\eqref{normalize-scalars}. This fixes the gluon-exchange term to be
\es{sugraMellin}{
M^{\rm SYM,adj}_{\phi M,1}=-\frac{s+t-3}{s}+\frac{(s+2t-6)\,\Gamma(\frac12-\frac s2)}{2\sqrt\pi\,s\,\Gamma(2-\frac s2)}\ec\qquad M^{\rm SYM,alt}_{\phi M,1}=1\ec
}
with all other components being zero; the alternating term is a contact term.

The $s$-channel poles of~\eqref{SYMMellin} and~\eqref{sugraMellin} are those of the superblocks~\eqref{shortblock}. We checked this by replacing each conformal block in~\eqref{shortblock} by its Mellin poles~\cite{Mack:2009mi}: with one overall coefficient, fixed by the pole of $\phi$ at $s=1$, they reproduce the residues of both amplitudes at $s=1+2m$ for $m\leq6$. The residues of the two orderings with $s$-channel poles in~\eqref{colorPP} are opposite, as required for the exchange of $\Phi$ in the adjoint representation, for which $\varepsilon_f=-1$.
This fixes the normalization of the color-ordered amplitudes: the overall factor in~\eqref{colorPP} and~\eqref{colorPM} is chosen so that the gluon-exchange terms take the form~\eqref{SYMMellin} and~\eqref{sugraMellin}.\footnote{The Ward identity of the flavor current fixes $\lambda^2_{\Phi\Phi\Phi}$ to its value for free hypermultiplets, $16/k_F$. The overall factor in~\eqref{colorPP}, combined with the coefficient $-4\pi^2$ of $K_{\mathbf3}^{\ i}g_{1,0}$ that~\eqref{SYMMellin} gives, reproduces this value.}

\subsection{Flat-space limit}
\label{sec:flat}

Following \cite{Penedones:2010ue,Alday:2022xwz}, we define the AdS amplitude $A(S,T)$ as the Borel transform of the Mellin amplitude, which for external dimensions $\Delta_k$ with $\Sigma = \sum_k \Delta_k$ reads
\es{borel}{
A(S,T)=\mathcal{B}[M]\equiv \Gamma(-p)\int\frac{d\alpha}{2\pi i}\,e^\alpha\alpha^{p}\,M\Big(\frac{\sqrt\nu}{2\alpha}S+\frac\Sigma3,\,\frac{\sqrt\nu}{2\alpha}T+\frac\Sigma3\Big)\ec\qquad p=-\frac{\Sigma-3}2\ec\\
S=-\ell_s^2(p_1+p_2)^2\ec\qquad T=-\ell_s^2(p_1+p_4)^2\ec\qquad U=-S-T\ec
}
with $\Sigma=4$ for $\langle\phi\phi\phi\phi\rangle$ and $\Sigma=6$ for $\langle\phi\phi MM\rangle$. Here $\nu = (R/\ell_s)^4$ with $R$ the AdS radius and $\ell_s$ the string length, as in the dictionary \eqref{eq:dictionary}. Applying \eqref{borel} to the color-ordered Mellin amplitudes gives the AdS amplitudes $A_{\phi\phi,i}$, $A^{\rm adj}_{\phi M,i}$ and $A^{\rm alt}_{\phi M,i}$.

At large $\nu$ the amplitudes have the expansion
\es{Aexp}{
A(S,T)=A^{(0)}(S,T)+\frac1{\sqrt\nu}A^{(1)}(S,T)+\frac1\nu A^{(2)}(S,T)+\dots\ec
}
where $A^{(0)}$ is the flat-space amplitude and $A^{(k)}$ is the $k$-th curvature correction. The gluon exchange terms \eqref{SYMMellin} and \eqref{sugraMellin} contribute
\es{sugraBorel}{
A^{\rm SYM}_{\phi\phi,1}&=\frac{S+T}{S}+\frac{2(S+2T)}{3S^2\sqrt\nu}+\frac{8(S+2T)}{3S^3\nu}+\frac{160(S+2T)}{9S^4\nu^{3/2}}+\dots\ec\qquad A^{\rm SYM}_{\phi\phi,2}=-1\ec\\
A^{\rm SYM,adj}_{\phi M,1}&=-\frac{S+T}{S}+\frac{S+2T}{S^2\sqrt\nu}+\frac{2(S+2T)}{S^3\nu}+\dots\ec\qquad A^{\rm SYM,alt}_{\phi M,1}=1\ec
}
with $A^{\rm SYM}_{\phi\phi,3}(S,T)=A^{\rm SYM}_{\phi\phi,1}(T,S)$ and all other components zero. 
The flat-space limit of the amplitude is given by the Veneziano amplitude, dressed with the factors of the gluon-exchange term
\es{flat}{
A^{(0)}_{\phi\phi,i}&=\Big\{\frac{S+T}{S},\,-1,\,\frac{S+T}{T}\Big\}_i \times \frac{\Gamma(1-S)\Gamma(1-T)}{\Gamma(1-S-T)}\ec\\
A^{(0),\rm adj}_{\phi M,1}&=-\frac{S+T}S\,\frac{\Gamma(1-S)\Gamma(1-T)}{\Gamma(1-S-T)}\ec\qquad A^{(0),\rm alt}_{\phi M,1}=\frac{\Gamma(1-T)\Gamma(1-U)}{\Gamma(1-T-U)}\ec
}
with all other components zero.

The superconformal block expansion determines the poles of the amplitudes. Indeed, as we show in Appendix~\ref{app:multiplets}, in the $s$-channel
\es{polesOPEflat}{
A_{\phi\phi,i}\big|_{S\text{-poles}}=\sum_{\mathcal O}C^{\mathcal O}\,\mathcal B\big[\mathcal G^{\mathcal O}_{\phi\phi,i}\big](S,T)\ec\\
A^{\rm adj}_{\phi M,i}\big|_{S\text{-poles}}=\sum_{\mathcal O}C^{\mathcal O}\,\mathcal B\big[\mathcal G^{\mathcal O}_{MM,i}\big](S,T)\ec}
with $\mathcal G^{\mathcal O}_{\phi\phi,i}$ and $\mathcal G^{\mathcal O}_{MM,i}$ the superblocks of the channels $\phi\phi\to\phi\phi$ and $\phi\phi\to MM$, $\mathcal B$ the Borel transform of \eqref{borel}, and $C^{\mathcal O}=-\frac{\pi^2k_F}4\lambda^2_{\Phi\Phi\mathcal O}$ is the squared OPE coefficient in the normalization of the color-ordered amplitudes. In the $t$-channel we similarly find
\es{polesOPEtflat}{
A^{\rm adj}_{\phi M,i}\big|_{T\text{-poles}}=\sum_{\mathcal O}\varepsilon_f\,C^{\mathcal O}\,\mathcal B\big[\mathcal G^{\mathcal O}_{\phi M,\sigma(i)}\big](T,U)\ec\\
A^{\rm alt}_{\phi M,i}\big|_{T\text{-poles}}=\sum_{\mathcal O}C^{\mathcal O}\,\mathcal B\big[\mathcal G^{\mathcal O}_{\phi M,\sigma(i)}\big](T,U)\ec
}
with $\mathcal G^{\mathcal O}_{\phi M,i}$ the superblocks of the channel $\phi\times M$, $\sigma=(2,3,1)$ the permutation of the $R$-structures between the two channels and $\varepsilon_f$ the flavor parity of the exchanged flavor representation.

The poles of $A$ at $S,T,U=\delta$ are thus given by the exchange of open-string states at level $\delta$, which are dual to long multiplets with dimension $\Delta\simeq\sqrt\delta\,\nu^{1/4}$.
We parametrize their OPE data as

\es{opeexp}{
C^{A,B}_{\Delta,\ell}&=\frac{4\pi^{5/2}\nu^{1/8}\delta^{5/4}}{\sin^2(\pi\tau/2)}\,f^{A,B}_{\delta,\ell}\ec\qquad
C^{C,D}_{\Delta,\ell}=\frac{4\pi^{5/2}\nu^{1/8}\delta^{5/4}}{\sin^2(\pi(\tau+1)/2)}\,f^{C,D}_{\delta,\ell}\ec\\
\tau_{X,\delta,\ell}&=\sqrt\delta\,\nu^{\frac14}+\tau^{(1)}_{X,\delta,\ell}+\nu^{-\frac14}\tau^{(2)}_{X,\delta,\ell}+\nu^{-\frac12}\tau^{(3)}_{X,\delta,\ell}+\dots\ec\\
f^X_{\delta,\ell}&=f^{(0)}_{X,\delta,\ell}+\frac{\nu^{-1/4}}{\sqrt\delta}f^{(1)}_{X,\delta,\ell}+\frac{\nu^{-1/2}}{\delta}f^{(2)}_{X,\delta,\ell}+\frac{\nu^{-3/4}}{\delta^{3/2}}f^{(3)}_{X,\delta,\ell}+\dots\ec
}
where $\tau=\Delta-\ell$ is the twist of the superconformal primary and $X\in\{A,B,C,D\}$.
The flat-space residues fix which multiplets appear at each level, as listed in Table~\ref{tab:spectrum}, so that the leading Regge trajectories are $\ell=\delta-1$ for $A$ and $D$, $\ell=\delta-\frac12$ for $B$, and $\ell=\delta-\frac32$ for $C$.
\begingroup
\renewcommand{\arraystretch}{1.4}
\begin{table}[t]
\centering
\begin{tabular}{p{.7in}p{1.8in}p{1in}}
\toprule
family & spins & condition\\ \midrule
$A$, $D$ & integer $\ell$, $0\leq \ell\leq\delta-1$ & $\delta-\ell$ odd\\
$B$ & half-integer $\ell\leq\delta-\tfrac12$ & $\delta-\ell-\tfrac12$ even\\
$C$ & half-integer $\ell\leq\delta-\tfrac32$ & $\delta-\ell-\tfrac32$ even\\
\bottomrule
\end{tabular}
\caption{The multiplets that appear at level $\delta$. The family $C$ first appears at $\delta=2$.}
\label{tab:spectrum}
\end{table}
\endgroup

The flat-space amplitude~\eqref{flat} fixes $f^{(0)}_B$ and $f^{(0)}_C$ at every level and spin, while for $A$ and $D$ it fixes only $f^{(0)}_A+3f^{(0)}_D$: the $A$ and $D$ multiplets at the same level and spin are degenerate at this order, and their superblocks, discussed in Appendix~\ref{sec:block-exp}, are proportional in the large $\Delta$ limit, $\cG^D=3\cG^A$.
We give the OPE data on the first three trajectories in Appendix~\ref{app:data}. In flat space the data are organized in $3d$ $\cN=4$ multiplets, in the sense that for all pairs $(\delta,\ell)$ 
\es{N4ratios}{
f^{(0)}_{B,\delta,\ell+\tfrac12}&=\frac{4(\ell+1)(\ell+2)}{(2\ell+1)(2\ell+3)}f^{(0)}_{A,\delta,\ell}\ec\\
f^{(0)}_{C,\delta,\ell-\tfrac12}&=\frac{4\ell(\ell+1)}{3(2\ell-1)(2\ell+1)}f^{(0)}_{A,\delta,\ell}\ec\\
f^{(0)}_D&=\frac13f^{(0)}_A\ec
}
where the last relation follows from shadow symmetry, see~\eqref{tau1f1}.
These ratios are the large-$\Delta$ limits of the relative coefficients of the four $\cN=3$ superblocks in an $\cN=4$ long superblock, given in Appendix~\ref{sec:block-exp}.
This is expected, since the flat-space theory on the D6-branes has sixteen supercharges, as many as a 3d $\mathcal{N}=4$ superconformal algebra, while the curvature corrections preserve only the twelve of the $\mathcal{N}=3$ algebra.

\subsection{Shadow symmetry}
\label{sec:ope}

The OPE data~\eqref{opeexp} are series in $\nu^{-1/4}$, but the amplitude is a series in $\nu^{-1/2}$ and is therefore invariant under $\nu^{-1/4}\to-\nu^{-1/4}$.
Since the leading dimension is $\Delta\simeq\sqrt\delta\,\nu^{1/4}$, this map flips the sign of $\Delta$, and it is natural to look for a corresponding symmetry of the superblocks.
Indeed, the quadratic Casimir of a $3d$ $\cN=3$ long multiplet depends on the dimension $\Delta$ of its superconformal primary\footnote{In general the Casimir depends on $\Delta$ through $\Delta(\Delta-d+\frac{N_Q}2)=\big(\Delta-\frac12(d-\frac{N_Q}2)\big)^2-\frac14(d-\frac{N_Q}2)^2$, where $N_Q$ is the number of Poincar\'e supercharges, and the shadow point $\frac12(d-\frac{N_Q}2)$ vanishes here.} only through $\Delta^2$, so we expect $\Delta\to-\Delta$ to map superblocks to superblocks.
We now show that this is the case, so that the contributions at odd orders in $\nu^{-1/4}$ cancel automatically once the OPE data transform accordingly. We furthermore show that this requirement fixes the OPE data at odd orders in terms of those at lower orders.

To see how the superblocks transform, we need the dependence on $\Delta'$ of the Mellin amplitude of a single conformal block $g_{\Delta',\ell'}$ of $\langle\phi\phi\phi\phi\rangle$.
This Mellin amplitude has poles at $s=\Delta'-\ell'+2m$, with $m=0,1,\dots$, whose residues are Mack polynomials~\cite{Mack:2009mi} in $t$.
Following~\cite{Caron-Huot:2022sdy}, we write the residues as functions of the position $s$ of the pole by eliminating $m=\frac{s-\Delta'+\ell'}2$, which gives
\es{Rdef}{
R_{\Delta',\ell'}(s,t)=\frac{2\,\Gamma(\ell'+\frac12)}{\sqrt\pi\,\ell'!}\,\frac{n(\Delta',\ell')\,Q_{\Delta',\ell'}(s,t)}{\Gamma\big(1-\frac s2\big)^2\,\Gamma\big(\frac{s-\Delta'+\ell'+2}2\big)\,\Gamma\big(\frac{s+\Delta'+\ell'-1}2\big)}\ec
}
where
\es{nMack}{
n(\Delta',\ell')=\frac{(\Delta'-1)_{\ell'}\,\Gamma(\Delta'+\ell')\,\Gamma(\Delta'-\frac12)}{4^{\Delta'}\,\Gamma\big(\frac{\Delta'+\ell'}2\big)^4}\ec
}
and $Q_{\Delta',\ell'}(s,t)$ is the polynomial of degree $\ell'$ in $s$ and $t$ given in~\eqref{Qmack}.
The advantage of this form is that $R_{\Delta',\ell'}/n(\Delta',\ell')$ is invariant under the shadow map $\Delta'\to3-\Delta'$ of the conformal block~\cite{Dolan:2003hv,Dolan:2011dv}: the $\Gamma$ functions in the denominator of~\eqref{Rdef} are manifestly invariant, and so is $Q_{\Delta',\ell'}$.

Summing over the conformal primaries of a superblock $X$ whose superconformal primary has dimension $\Delta$, we define
\es{rhoX}{
\rho_{X,i}(\Delta;s,t)=\sum_{O\in X}a_O\,K_{\mathbf r}^{\ i}\,R_{\Delta',\ell'}(s,t)\ec
}
which encodes the poles of $\mathcal G^X_{\phi\phi,i}$ at all $s=\Delta'-\ell'+2m$ at once.
Under $\Delta\to-\Delta$, the primary $\{\mathbf r,\Delta+k,\ell'\}$ at level $k$ becomes $\{\mathbf r,-\Delta+k,\ell'\}$, which is the shadow of the primary $\{\mathbf r,\Delta+3-k,\ell'\}$ at level $3-k$.
The map $\Delta\to-\Delta$ therefore exchanges the levels $k\leftrightarrow3-k$ of Table~\ref{tab:lists}, mapping list I onto list II and lists III and IV onto themselves.
Combining the invariance of $R_{\Delta',\ell'}/n(\Delta',\ell')$ with the coefficients of the superblocks, we find that every such pair of primaries obeys
\es{shadowcoef}{
a^X_{\mathbf r,\Delta+k,\ell'}(\Delta)\,n(\Delta+k,\ell')=\kappa_X(\Delta)\,a^{X'}_{\mathbf r,-\Delta+3-k,\ell'}(-\Delta)\,n(3-\Delta-k,\ell')\ec
}
where $X'=D,B,C,A$ for $X=A,B,C,D$, and the factor $\kappa_X$, given in Appendix~\ref{app:shadow}, is the same for all the primaries of the multiplet.
Since $\kappa_X$ is independent of $s$ and $t$, it follows that $\rho_{X,i}(\Delta;s,t)=\kappa_X(\Delta)\,\rho_{X',i}(-\Delta;s,t)$: the superblocks $B$ and $C$ are mapped to themselves, while $A$ and $D$ are exchanged.

We now turn to the constraints on the OPE data, starting with the dimensions.
We require that $\Delta^2$ is a series in $\ell_s^2/R^2=\nu^{-1/2}$ for every operator, which gives (suppressing the subscripts $\delta,\ell$ of \eqref{opeexp})
\es{tauodd}{
\tau^{(1)}_X=-\ell\ec\qquad \tau^{(3)}_X=\tau^{(5)}_X=0\ed
}
For $B$ and $C$, which are mapped to themselves, this follows directly from the shadow relation.
For $A$ and $D$, which are exchanged, the shadow relation only constrains pairs of an $A$ and a $D$ multiplet, and we combine~\eqref{tauodd} with constraints from the bootstrap in Section~\ref{sec:second}.

The OPE coefficients are constrained by the same invariance of $R_{\Delta',\ell'}/n(\Delta',\ell')$.
For $B$ and $C$, invariance of the amplitude requires $\nu^{-1/8}f_X\,n(\Delta+\frac32,\ell'_X)$ to be a series in $\nu^{-1/2}$ at large $\Delta$, where $\{\mathbf1,\Delta+\frac32,\ell'_X\}$ is the reference primary of Table~\ref{tab:types}, with $\ell'_B=\ell+\frac32$ and $\ell'_C=\ell+\frac12$, and the factor $\nu^{-1/8}$ compensates the growth of $n$.
This fixes the odd orders of $f_X$ separately for each multiplet.
For $A$ and $D$ the constraint again relates pairs: for an $A$ and a $D$ multiplet of the same dimension, which are degenerate in flat space, we require that $\nu^{-1/8}f_D\,a_D\,n(\Delta+3,\ell)$ is obtained from $\nu^{-1/8}f_A\,n(\Delta,\ell)$ by $\nu^{-1/4}\to-\nu^{-1/4}$.
Here $a_D$ is the coefficient of the primary $\{\mathbf1,\Delta+3,\ell\}$ in the superblock $D$, which under $\Delta\to-\Delta$ becomes the shadow of the primary $\{\mathbf1,\Delta,\ell\}$ that normalizes $A$.
Writing $f^{(1)}_X=c_Xf^{(0)}_X$ and imposing these conditions order by order, we find
\es{tau1f1}{
f^{(0)}_A=3f^{(0)}_D\ec\qquad c_A+c_D=-\frac14\ec\qquad c_B=c_C=-\frac58\ec
}
and, for $B$ and $C$,
\es{f3rel}{
f^{(3)}_X=c_X\big(f^{(2)}_X-f^{(0)}_X\hat\tau^{(2)}_X\big)+p_X(\ell)\,f^{(0)}_X\ec \qquad \hat\tau^{(k)}_X\equiv\delta^{(k-1)/2}\tau^{(k)}_X\ec
}
with $p_B=-\frac{\ell^2}2-2\ell-\frac{937}{512}$ and $p_C=-\frac{\ell^2}2-\ell-\frac{169}{512}$.
For $A$ and $D$ the shadow relations alone are weaker, but together with the bootstrap of Section~\ref{sec:second} they fix $f^{(3)}$ to the same form, with $p_A=\ell^2+\ell-\frac{75}{512}$ and $p_D=\frac{249}{512}$ at the value $c_D=-\frac{11}8$ found there.
The ancillary file contains these relations as well as those for $f^{(5)}$.
The channels of $\langle\phi\phi MM\rangle$ give the same relations and no new ones.

The same argument applies to the AdS string amplitudes studied previously: the Virasoro-Shapiro amplitude on $\mathrm{AdS}_5\times S^5$ from $\cN=4$ SYM~\cite{Alday:2023mvu}, the Veneziano amplitude on $\mathrm{AdS}_5\times S^3$ from the $4d$ $\cN=2$ $D_4$ theory~\cite{Alday:2024yax,Alday:2024ksp}, and the Virasoro-Shapiro amplitude on $\mathrm{AdS}_4\times\CP^3$ from ABJM theory~\cite{Chester:2024esn}.
In each of these cases every multiplet is its own shadow image, and the shadow relations give $\tau^{(1)}=\frac12(d-\frac{N_Q}2)-\ell$ and $\tau^{(3)}=0$ and fix $f^{(1)}$ and $f^{(3)}$ in terms of the even orders, reproducing for every superblock the relations found in~\cite{Alday:2023mvu,Alday:2024yax,Alday:2024ksp,Chester:2024esn}.

\section{Worldsheet bootstrap}
\label{sec:AdS}

At each order in $1/\sqrt\nu$ the block expansion gives the poles of $A^{(k)}$ in terms of OPE data, and the worldsheet ansatz gives $A^{(k)}$ as an integral.
Matching the two, together with the gluon-exchange term and the shadow relations of Section~\ref{sec:ope}, determines the integrand and the OPE data up to a few parameters. 

After introducing the ansatz in Section~\ref{sec:ansatz}, we fix both correlators at first and second order in Sections~\ref{sec:first} and \ref{sec:second} respectively and give their high- and low-energy expansions.

\subsection{Worldsheet ansatz}
\label{sec:ansatz}

We assume that each curvature correction is a worldsheet integral of the same form as the flat amplitude.
For $\langle\phi\phi\phi\phi\rangle$ we write
\es{wsint}{
A_{\phi\phi,i}(S,T)&=\int_0^1dz\,z^{-S-1}(1-z)^{-T-1}G_{\phi\phi,i}(S,T,z)\ec
}
with $G=\sum_k\nu^{-k/2}G^{(k)}$. The crossing relation~\eqref{crossPP} requires $G_{\phi\phi,2}(S,T,z)=G_{\phi\phi,2}(T,S,1-z)$, and it determines $G_{\phi\phi,3}(S,T,z)=G_{\phi\phi,1}(T,S,1-z)$.
For $\langle\phi\phi MM\rangle$ we write
\es{wsMM}{
A^{\rm adj}_{\phi M,i}(S,T)&=\int_0^1dz\,z^{-S-1}(1-z)^{-T-1}G^{\rm adj}_{\phi M,i}(S,T,z)\ec\\
A^{\rm alt}_{\phi M,i}(S,T)&=\int_0^1dz\,z^{-T-1}(1-z)^{-U-1}G^{\rm alt}_{\phi M,i}(T,U,z)\ec
}
and the crossing relation~\eqref{crossalt} requires $G^{\rm alt}_{\phi M,1}(T,U,z)=G^{\rm alt}_{\phi M,1}(U,T,1-z)$ and $G^{\rm alt}_{\phi M,3}(T,U,z)=G^{\rm alt}_{\phi M,2}(U,T,1-z)$ (and gives no relation among the $G^{\rm adj}_{\phi M,i}$).
At order $\nu^0$ the integrands cannot depend on $z$, and the flat amplitudes~\eqref{flat} give
\es{G0}{
G^{(0)}_{\phi\phi,1}=-T\ec\qquad G^{(0)}_{\phi\phi,2}=\frac{ST}{S+T}\ec\qquad G^{(0),\rm adj}_{\phi M}=(T,0,0)\ec\qquad G^{(0),\rm alt}_{\phi M,1}(T,U)=-\frac{TU}{T+U}\ec
}
with $G^{(0),\rm alt}_{\phi M,2}=0$.

The integrands are built from multiple polylogarithms. For a word $w$ in the letters $\{0,1\}$, whose length $|w|$ is its weight, we define $L_w(z)$ by
\es{Ldef}{
\partial_zL_{aw}(z)=\frac{L_w(z)}{z-a}\ec\qquad L_{\emptyset}(z)=1\ec\qquad L_{0^p}(z)=\frac{\log^pz}{p!}\ec
}
for $a\in\{0,1\}$, where $0^p$ is the word of $p$ zeros, with $L_w(0)=0$ for all other words, so that, for example, $L_1(z)=\log(1-z)$.
As argued in~\cite{Alday:2023jdk,Alday:2024ksp}, the integrands of the curvature corrections should only involve the single-valued multiple polylogarithms $\cL_w(z)$ of~\cite{Brown:2004ugm}.
These are the unique combinations of $L_u(z)\overline{L_v(z)}$ with zeta values that are single-valued on $\mathbb C\setminus\{0,1\}$ and obey the same differential equation as $L_w$,
\es{SVLdef}{
\partial_z\cL_{aw}(z)=\frac{\cL_w(z)}{z-a}\ec\qquad \cL_{\emptyset}(z)=1\ec\qquad \cL_{0^p}(z)=\frac{\log^p|z|^2}{p!}\ec
}
with $\cL_w(0)=0$ for all other words.
We evaluate them on the real line, $\bar z=z\in(0,1)$, generate them up to weight nine with PolyLogTools~\cite{Duhr:2019tlz}, and give their expressions in terms of $L_w(z)$ in the ancillary file.

We expand the integrands in the combinations $\cL^\pm_w(z)\equiv\cL_w(z)\pm\cL_w(1-z)$ and their products with single-valued zeta values, which are symmetric and antisymmetric under $z\to1-z$.
These functions are not independent, since for instance $\cL_1(z)=\cL_0(1-z)$, so that $\cL^+_1=\cL^+_0$, and we denote by $\cT_n$ a basis of the functions of total weight $n$ formed from them, including the constant $1\in\cT_0$, and by $\cT^s_n$ and $\cT^a_n$ its symmetric and antisymmetric elements. Our ansatz is
\es{ansatz}{
G^{(k)}_{\phi\phi,1}&=\sum_{n=0}^{3k}\sum_{\tau\in\cT_n}\frac{P_\tau(S,T)}{(S+T)^k}\,\tau(z)\ec\qquad
G^{(k)}_{\phi\phi,2}=\sum_{n=0}^{3k}\sum_{\tau\in\cT_n}\frac{P_\tau(S,T)}{(S+T)^{k+1}}\,\tau(z)\ec\\
G^{(k),\rm adj}_{\phi M,i}&=\sum_{n=0}^{3k}\sum_{\tau\in\cT_n}\frac{P^{(i)}_\tau(S,T)}{(S+T)^k}\,\tau(z)\ec\qquad
G^{(k),\rm alt}_{\phi M,1}=\sum_{n=0}^{3k}\sum_{\tau\in\cT_n}\frac{P_\tau(T,U)}{(T+U)^{k+1}}\,\tau(z)\ec\\
G^{(k),\rm alt}_{\phi M,2}&=\sum_{n=0}^{3k}\sum_{\tau\in\cT_n}\frac{P_\tau(T,U)}{(T+U)^{k+1}}\,\tau(z)\ec
}
where each $P_\tau$ is an independent homogeneous polynomial with unknown rational coefficients, of degree $n+1$ in $G_{\phi\phi,1}$ and $G^{\rm adj}_{\phi M,i}$ and of degree $n+2$ in the other three components.
In $G_{\phi\phi,2}$ and $G^{\rm alt}_{\phi M,1}$, $P_\tau$ is symmetric under the exchange of its arguments for $\tau\in\cT^s_n$ and antisymmetric for $\tau\in\cT^a_n$, so that the crossing relations hold by construction.
The coefficient of every function of weight $n$ in $G^{(k)}$ then has degree $1+n-k$, and for $k=0$ the ansatz includes the integrands~\eqref{G0}.
The denominators allow poles at $U=0$ for $A_{\phi\phi}$ and $A^{\rm adj}_{\phi M}$ and at $S=0$ for $A^{\rm alt}_{\phi M}$, the channels without string states. For $\langle\phi\phi\phi\phi\rangle$ the ansatz has $90$ and $926$ coefficients at $k=1,2$, and for $\langle\phi\phi MM\rangle$ it has $268$ and $2772$.
For the Veneziano integrals no non-zero integrand of the form~\eqref{ansatz} integrates to zero, so every coefficient that the bootstrap leaves free is physical.

\subsection{First curvature correction}
\label{sec:first}

For $\langle\phi\phi\phi\phi\rangle$, matching the poles at $\delta=1,\dots,6$ and the gluon-exchange term~\eqref{sugraBorel} fixes all but one of the 90 coefficients of~\eqref{ansatz}, and determines the OPE data that enter at this order.
The remaining coefficient is tied to the number $c_D$ of~\eqref{tau1f1}, so this order does not fix $c_D$.
The next order fixes it to $c_D=-\frac{11}8$ if the leading trajectories are non-degenerate (see Section~\ref{sec:second}), and the localization constraint of Section~\ref{sec:localization} gives the same value without this assumption. With this value the integrands are
\es{G1sol}{
G^{(1)}_{\phi\phi,1}={}&-\frac{T(S^2+T^2)}{4}\big(\cL^+_{000}-\cL^+_{001}\big)+\frac{T(S+T)^2}{4}\big(\cL^+_{010}-4\zeta_3\big)\\
&-\frac{T(S-T)(S+T)}{4}\big(\cL^-_{000}-\cL^-_{001}-\cL^-_{010}\big)-\frac{18S^3-4S^2T-41ST^2-31T^3}{48(S+T)}\,\cL^+_{00}\\
&-\frac{T(59S^2+97ST+50T^2)}{48(S+T)}\,\cL^+_{01}-\frac{18S^2-22ST+31T^2}{48}\,\cL^-_{00}\\
&+\frac{38S-7T}{48}\,\cL^+_0+\frac{38S^2+15ST+7T^2}{48(S+T)}\,\cL^-_0-\frac{10S+7T}{12(S+T)}\ec\\
G^{(1)}_{\phi\phi,2}={}&\frac{ST(S^2+T^2)}{4(S+T)}\big(\cL^+_{000}-\cL^+_{001}\big)-\frac{ST(S+T)}{4}\big(\cL^+_{010}-4\zeta_3\big)\\
&+\frac{ST(S-T)}{4}\big(\cL^-_{000}-\cL^-_{001}-\cL^-_{010}\big)+\frac{ST(59S^2+142ST+59T^2)}{48(S+T)^2}\,\cL^+_{01}\\
&+\frac{18S^4+5S^3T-50S^2T^2+5ST^3+18T^4}{48(S+T)^2}\,\cL^+_{00}+\frac{(S-T)(18S^2+5ST+18T^2)}{48(S+T)}\,\cL^-_{00}\\
&-\frac{19S^2+33ST+19T^2}{24(S+T)}\,\cL^+_0-\frac{(S-T)(19S^2+63ST+19T^2)}{24(S+T)^2}\,\cL^-_0\\
&+\frac{5(S^2+3ST+T^2)}{6(S+T)^2}\ed
}
We also checked that enlarging the first-order ansatz to the multivalued polylogarithms $L_w$, and to coefficients with poles at $S=0$ and $T=0$, gives no new solutions.
The weight-3 contribution is universal, in the sense that comparing it with the Veneziano integrand in AdS${}_5$, $G^{(1)}_{4d}$, of~\cite{Alday:2024ksp} we find
\es{univ1}{
G^{(1)}_{\phi\phi,i}\big|_{w=3}=G^{(0)}_{\phi\phi,i}\,G^{(1)}_{4d}\big|_{w=3}\ed
}

For $\langle\phi\phi MM\rangle$ we match three sets of poles: those of $A^{\rm adj}_{\phi M}$ at $S=\delta$, in the channel $\phi\phi\to MM$, and those of $A^{\rm adj}_{\phi M}$ and $A^{\rm alt}_{\phi M}$ at $T=\delta$, in the channel $\phi M \to \phi M$.
In the latter the poles of $A^{\rm adj}_{\phi M}$ carry the sign $\varepsilon_f$ of the exchanged flavor representation (see~\eqref{polesOPEtflat}). With the spectrum of Table~\ref{tab:spectrum}, this sign is $\varepsilon_f=(-1)^{\delta+1}$ for every family, which is also the worldsheet parity of the open-string states at level $\delta$.
Indeed, the flat residues~\eqref{flat} at $T=\delta$ satisfy $\mathrm{Res}\,A^{(0),\rm adj}_{\phi M,1}/\mathrm{Res}\,A^{(0),\rm alt}_{\phi M,1}=(-1)^{\delta+1}$.
Matching the massive poles between the superconformal block expansion and the worldsheet ansatz then gives
\es{GA1sol}{
G^{(1),\rm adj}_{\phi M,1}={}&-G^{(1)}_{\phi\phi,1}\big|_{w=3}+\frac{2S^3-4S^2T-23ST^2-13T^3}{16(S+T)}\cL^+_{00}\\
&+\frac{T(17S^2+43ST+22T^2)}{16(S+T)}\cL^+_{01}+\frac{2S^2-6ST+13T^2}{16}\cL^-_{00}+\frac{T-6S}{16}\cL^+_0\\
&-\frac{(2S+T)(3S+17T)}{16(S+T)}\cL^-_0-\frac{2S-T}{4(S+T)}\ec\\
G^{(1),\rm adj}_{\phi M,2}={}&-\frac{2S^3+3S^2T+ST^2+2T^3}{16(S+T)}\cL^+_{00}-\frac{ST(3S+5T)}{16(S+T)}\cL^+_{01}\\
&-\frac{2S^2+ST-2T^2}{16}\cL^-_{00}+\frac{3(S+T)}8\cL^+_0+\frac{3S^2+2ST-3T^2}{8(S+T)}\cL^-_0-\frac12\ec\\
G^{(1),\rm adj}_{\phi M,3}={}&\frac{S^3+3S^2T+2T^3}{16(S+T)}\cL^+_{00}+\frac{ST(S+5T)}{16(S+T)}\cL^+_{01}+\frac{S^2+2ST-2T^2}{16}\cL^-_{00}\\
&-\frac{S+6T}{16}\cL^+_0-\frac{S^2+9ST-6T^2}{16(S+T)}\cL^-_0-\frac{S-2T}{4(S+T)}\ec
}
and
\es{GB1sol}{
G^{(1),\rm alt}_{\phi M,1}={}&-G^{(1)}_{\phi\phi,2}\big|_{w=3}(T,U)-\frac{2T^4-9T^3U-30T^2U^2-9TU^3+2U^4}{16(T+U)^2}\cL^+_{00}\\
&-\frac{TU(17T^2+42TU+17U^2)}{16(T+U)^2}\cL^+_{01}-\frac{(T-U)(2T^2-9TU+2U^2)}{16(T+U)}\cL^-_{00}\\
&+\frac{3T^2-5TU+3U^2}{8(T+U)}\cL^+_0+\frac{(T-U)(3T^2+17TU+3U^2)}{8(T+U)^2}\cL^-_0+\frac{T^2-9TU+U^2}{2(T+U)^2}\ec\\
G^{(1),\rm alt}_{\phi M,2}={}&-\frac{T^3-T^2U-2U^3}{16(T+U)}\cL^+_{00}-\frac{TU(T-3U)}{16(T+U)}\cL^+_{01}-\frac{T^2-2TU+2U^2}{16}\cL^-_{00}\\
&+\frac{T-6U}{16}\cL^+_0+\frac{T^2-3TU+6U^2}{16(T+U)}\cL^-_0+\frac{T+2U}{4(T+U)}\ed
}
The top weight is therefore universal here too, and the components that vanish in flat space have weight at most two.
The $\langle \phi \phi MM\rangle$ amplitude independently reproduces the same constraints on the OPE data that we obtained from $\langle\phi\phi\phi\phi\rangle$.
	
\subsection{Second curvature correction}
\label{sec:second}

At second order the ansatz~\eqref{ansatz} for $\langle \phi\phi\phi\phi\rangle$ has weight at most six and 926 coefficients, and
matching the massive poles with the gluon-exchange term fixes it up to 9 coefficients, one of which is the parameter $c_D$ that appeared in Section~\ref{sec:first}.
The weight-six part is completely fixed and is again universal: it is related to the $\mathrm{AdS}_5$ result of~\cite{Alday:2024ksp} by
\es{univ2}{
G^{(2)}_{\phi\phi,i}\big|_{w=6}=G^{(0)}_{\phi\phi,i}\,G^{(2)}_{4d}\big|_{w=6}\ed
}

We can fix seven of the nine coefficients by assuming that each family has a single multiplet at each level on its leading trajectory, as for the closed-string amplitudes~\cite{Alday:2023mvu,Chester:2024esn} and for open strings on AdS$_5\times S^3$~\cite{Alday:2024ksp}. On the leading trajectories the bootstrap then gives $\tau_A^{(3)} = -\tau_D^{(3)}$, with a value proportional to $c_D+\tfrac{11}{8}$. The shadow condition~\eqref{tauodd} then fixes $c_D$ to
\es{cDvalue}{
c_D=-\frac{11}{8}
}
(which, from \eqref{tau1f1}, implies $c_A=\tfrac98$). We are left with a single free coefficient, $x$, and $G^{(2)}_{\phi\phi}$ is a linear function of $x$, which we give in the ancillary file.
In the basis $\cT_n$ that we use there, $x$ is the coefficient of $(S^2T^4-S^4T^2)\,\cL^-_{1001}/(S+T)^3$ in $G^{(2)}_{\phi\phi,2}$.
The localization constraint of Section~\ref{sec:SolvLoc} gives the value \eqref{cDvalue} independently.

The twist corrections on the leading trajectories coming from the second AdS curvature correction are
\es{tau4}{
\hat\tau^{(4)}_{A}=\hat\tau^{(4)}_{D}&=-\frac{\delta^2(357\delta^2-292\delta+127)}{544}+\Omega(\delta)\ec\\
\hat\tau^{(4)}_{B}&=\frac{-1428\delta^4+624\delta^3+988\delta^2+136\delta-17}{2176}+\Omega(\delta)\ec\\
\hat\tau^{(4)}_{C}&=\frac{-1428\delta^4+1712\delta^3+36\delta^2+612\delta-153}{2176}+\Omega(\delta)\ec\\
\Omega(\delta)&=-\frac{\delta^2(19\delta-11)}{17}\,x-2\delta^3\zeta_3\,x-\frac32\delta^3\zeta_3\ed
}
We give the rest of the OPE data in Appendix~\ref{app:data} and in the ancillary file. These are the lowest-order OPE data that depend on $x$. In Section~\ref{sec:compare}, we conjecture that $x=\tfrac{5}{16}$.

Combining \eqref{tau4} with the lower-order corrections, we find that the dimensions of the unique operators on the leading trajectories are
\es{introDelta}{
&\Delta_{A,\ell}=\Delta_{D,\ell}
=\sqrt{\ell+1}\,\nu^{1/4}
+\frac{(\ell+1)(3\ell+1\textcolor{blue}{-1})}
{4\sqrt{\ell+1}\,\nu^{1/4}}
-\frac{1}{(\ell+1)^{3/2}\nu^{3/4}}
\Bigg[\frac{(\ell+1)^2(21\ell^2+26\ell-3)}{32}
\\
&\qquad
\textcolor{blue}{+\frac{152x-5}{136}(\ell+1)^3}
\textcolor{blue}{+\frac{263-352x}{544}(\ell+1)^2}
\textcolor{blue}{+\left(\frac32+2x\right)(\ell+1)^3\zeta_3}
\Bigg]
+O(\nu^{-5/4})\ec
\\
&\Delta_{B,\ell}
=\sqrt{\ell+\frac12}\,\nu^{1/4}
+\frac{(\ell+\frac12)(6\ell+1\textcolor{blue}{-2})+1}
{8\sqrt{\ell+\frac12}\,\nu^{1/4}}
-\frac{1}{(\ell+\frac12)^{\frac32}\nu^{\frac34}}
\Bigg[\frac{336\ell^4\!+\!544\ell^3\!+\!200\ell^2\!-\!56\ell\!-\!27}{512}
\\
&\qquad
\textcolor{blue}{+\frac{152x-5}{136}(\ell+\tfrac12)^3}
\textcolor{blue}{-\frac{4+11x}{17}(\ell+\tfrac12)^2-\frac{\ell+\frac12}{32}}
\textcolor{blue}{+\left(\frac32+2x\right)(\ell+\frac12)^3\zeta_3}
\Bigg]
+O(\nu^{-5/4})\ec
\\
&\Delta_{C,\ell}
=\sqrt{\ell+\frac32}\,\nu^{1/4}
\!+\!\frac{(\ell+\frac32)(6\ell\!+\!3\textcolor{blue}{-2})\!+\!3}
{8\sqrt{\ell+\frac32}\,\nu^{1/4}}
\!-\!\frac{1}{(\ell+\frac32)^{\frac32}\nu^{\frac34}}
\Bigg[\frac{3(112\ell^4\!+\!544\ell^3\!+\!760\ell^2\!+\!72\ell\!-\!321)}{512}
\\
&\qquad
\textcolor{blue}{+\frac{152x-5}{136}(\ell+\tfrac32)^3}
\textcolor{blue}{+\frac{69-44x}{68}(\ell+\tfrac32)^2}
\textcolor{blue}{+\left(\frac32+2x\right)(\ell+\frac32)^3\zeta_3}
\Bigg]
+O(\nu^{-5/4})\,,
}
where $\Delta_{A,\ell} = \Delta_{D,\ell}$ because the spectrum is not sensitive to parity in the limit considered here. The black terms are those given by the classical string solution of \cite{Alday:2024yax} (see \eqref{Eclass}) while blue denotes quantum corrections. The first quantum correction, $-\frac{\sqrt{\ell + J_1}}{4}\nu^{-1/4}$ with $J_1 = 1,\tfrac12,\tfrac32$ for $A/D$, $B$, and $C$ respectively, is the same for all four families.

For $\langle\phi\phi MM\rangle$ the ansatz has 2772 coefficients.
We impose the usual bootstrap conditions (the matching of the massive poles, the gluon-exchange term and the non-degeneracy of the leading trajectories), together with the condition that the OPE data are compatible with the results obtained from $\langle\phi\phi\phi\phi\rangle$.
This fixes the amplitude up to the same coefficient $x$, and we give $G^{(2),\rm adj}_{\phi M}$ and $G^{(2),\rm alt}_{\phi M}$ in the ancillary file.
The top weight is universal again, $G^{(2),\rm adj}_{\phi M,1}|_{w=6}=-G^{(2)}_{\phi\phi,1}|_{w=6}$ and $G^{(2),\rm alt}_{\phi M,1}|_{w=6}=-G^{(2)}_{\phi\phi,2}|_{w=6}$, while the components that vanish in flat space have weight at most five.

The mixed correlator determines more of the OPE data than $\langle\phi\phi\phi\phi\rangle$; in particular, it fixes $f^{(4)}$ and $\langle f^{(0)}(\hat\tau^{(2)})^2\rangle$ of $A$, $B$ and $C$ away from the leading trajectories.
The brackets $\langle f^{(0)}(\hat\tau^{(2)})^2\rangle$ give the variance of the dimensions of degenerate operators, which we use in Section~\ref{sec:var}.
The mixed correlator does not replace the non-degeneracy assumption, however: without it, the two correlators with agreeing shared data still leave seven free directions, as many as $\langle\phi\phi\phi\phi\rangle$ alone with the shadow relations.
Finally, the $\langle\phi\phi\phi\phi\rangle$ amplitude is expected to satisfy the monodromy relations of open strings in AdS~\cite{Alday:2025cxr}.
In Appendix~\ref{sec:mono} we show that, at every order in $1/\sqrt\nu$, these relations follow from the matching of the massive poles, so they give no additional constraint.

\subsection{High-energy limit}
\label{sec:highE}

The universal top weight of~\eqref{univ1} and~\eqref{univ2} controls the open-string amplitudes at high energies, at large $S$ and $T$ with a fixed ratio $S/T$, where they can be compared directly with the closed-string amplitude. In this limit the integral~\eqref{wsint} is dominated by the saddle point of $z^{-S}(1-z)^{-T}$ at $z_0=S/(S+T)$.
The flat amplitude then falls off as $e^{-\mathcal E^{(0)}}$, with the exponent
\es{E0}{
\mathcal E^{(0)}=S\log\frac{S}{S+T}+T\log\frac{T}{S+T}\ec
}
and the curvature corrections shift this exponent,
\es{Ehigh}{
A_{\phi\phi,i}\sim e^{-\mathcal E^{(0)}-\frac{1}{\sqrt\nu}\mathcal E^{(1)}_i+\dots}\ec\qquad
\mathcal E^{(1)}_i=-\frac{G^{(1)}_{\phi\phi,i}(S,T,z_0)}{G^{(0)}_{\phi\phi,i}(S,T)}\ed
}
Here we keep only the terms of degree two in $S$ and $T$, which dominate at high energies.
These terms come only from the functions of weight three, so~\eqref{univ1} implies that the first correction to the exponent, $\mathcal E^{(1)}_i$, is the same for the three $R$-structures.
It is half the closed-string value on $\mathrm{AdS}_4\times\CP^3$~\cite{Chester:2024esn}, as expected from the doubling of an open string into a closed one~\cite{Gross:1987kza,Gross:1989ge}.
The same holds for the components of $\langle\phi\phi MM\rangle$ that do not vanish in flat space, whose top weight is that of $\langle\phi\phi\phi\phi\rangle$ up to a sign.

\subsection{Low-energy expansion}
\label{sec:lowE}

At large $\nu$ the Mellin amplitude is the gluon-exchange term plus polynomials, which describe the contact interactions of the higher-derivative corrections, and we can read off their coefficients from the low-energy expansion of the amplitudes of Section~\ref{sec:AdS}. In Appendix~\ref{app:contact} we impose that the polynomial contact terms are compatible with the superconformal block expansion, and we find that, up to degree six, this allows 32 polynomials $M^{[d;j]}_{\phi\phi}$ for $\langle\phi\phi\phi\phi\rangle$ and 36 for $\langle\phi\phi MM\rangle$; here $d$ is the degree and $j$ indexes the polynomials of each degree.
We identify the 32 polynomials of $\langle\phi\phi\phi\phi\rangle$ with the four-point vertices of the D6-brane theory.
Every $M^{[d;j]}_{\phi\phi}$ has a partner $M^{[d;j]}_{\phi M}$ of the same degree, with which it forms a joint solution of the two correlators, and four polynomials of $\langle\phi\phi MM\rangle$ have no partner.
We then write
\es{Mexp}{
M_{\phi\phi,i}(s,t)=M^{\rm SYM}_{\phi\phi,i}(s,t)+\sum_{n\ge2}\nu^{-\frac n2}\sum_{d\leq n}\sum_j\alpha^{(n-d)}_{\phi\phi,[d;j]}\,M^{[d;j]}_{\phi\phi,i}(s,t)\ec
}
and similarly for the mixed correlator with coefficients $\alpha_{\phi M}$.
The Borel transform of a polynomial of degree $d$ is of order $\nu^{d/2}$ plus lower powers of $\nu$, so it first contributes to $A^{(n-d)}$, which fixes its coefficient $\alpha^{(n-d)}$.
Up to the order at which $x$ first appears, the expansion reads
\es{Mexp2}{
M_{\phi\phi,i}={}&M_{\phi\phi,i}^{\rm SYM}+\frac1\nu\Big[\alpha^{(1)}_{\phi\phi,[1;1]}M^{[1;1]}_{\phi\phi,i}+\sum_{j=1}^{2}\alpha^{(0)}_{\phi\phi,[2;j]}M^{[2;j]}_{\phi\phi,i}\Big]\\
&+\frac1{\nu^{3/2}}\Big[\alpha^{(2)}_{\phi\phi,[1;1]}M^{[1;1]}_{\phi\phi,i}+\sum_{j=1}^{3}\alpha^{(1)}_{\phi\phi,[2;j]}M^{[2;j]}_{\phi\phi,i}+\sum_{j=1}^{3}\alpha^{(0)}_{\phi\phi,[3;j]}M^{[3;j]}_{\phi\phi,i}\Big]\\
&+\frac1{\nu^{2}}\Big[\alpha^{(3)}_{\phi\phi,[1;1]}M^{[1;1]}_{\phi\phi,i}+\sum_{j=1}^{3}\alpha^{(2)}_{\phi\phi,[2;j]}M^{[2;j]}_{\phi\phi,i}\\
&\qquad+\sum_{j=1}^{5}\alpha^{(1)}_{\phi\phi,[3;j]}M^{[3;j]}_{\phi\phi,i}+\sum_{j=1}^{5}\alpha^{(0)}_{\phi\phi,[4;j]}M^{[4;j]}_{\phi\phi,i}\Big]+O(\nu^{-\frac52})\ec
}
where we omit the terms that vanish at each order.

At order $\nu^{-1}$ the polynomials are the two $F^4$ vertices, $[2;1]$ and $[2;2]$, and the four-scalar component of the vertex $F\phi(D\phi)^2$, $[1;1]$, which vanishes in flat space (see Appendix~\ref{app:contact}).
The flat amplitude gives $\alpha^{(0)}_{\phi\phi,[2;1]}=\alpha^{(0)}_{\phi\phi,[2;2]}=\frac{\pi^2}{4}$, and the first two curvature corrections give
\es{alpha12}{
&\alpha^{(1)}_{\phi\phi,[1;1]}=-\pi^2\ec\qquad \alpha^{(1)}_{\phi\phi,[2;1]}=-\frac{243}{8}\zeta_3\ec\qquad \alpha^{(1)}_{\phi\phi,[2;2]}=-\frac{105}{8}\zeta_3\ec\qquad \alpha^{(1)}_{\phi\phi,[2;3]}=-\frac94\zeta_3\ec\\
&\alpha^{(2)}_{\phi\phi,[1;1]}=51\zeta_3\ec\qquad \alpha^{(2)}_{\phi\phi,[2;1]}=\Big(\frac{32495}{3264}+\frac{x}{17}\Big)\pi^4\ec\\
&\alpha^{(2)}_{\phi\phi,[2;2]}=\Big(\frac{34771}{16320}+\frac{x}{17}\Big)\pi^4\ec\qquad \alpha^{(2)}_{\phi\phi,[2;3]}=-\frac{101}{480}\pi^4\ec
}
and Table~\ref{tab:wilson} collects all the coefficients that we determine.

For the mixed correlator we find that every partner coefficient equals that of $\langle\phi\phi\phi\phi\rangle$,
\es{alphajoint}{
\alpha^{(k)}_{\phi M,[d;j]}=\alpha^{(k)}_{\phi\phi,[d;j]}\ec
}
for $\alpha^{(0)}$ up to degree six, $\alpha^{(1)}$ up to degree five and $\alpha^{(2)}$ up to degree four, which are the coefficients that we extracted.
This is expected, since the contact terms of the two correlators come from the same supersymmetric interactions, and it is a nontrivial check of the two bootstrap computations.

\section{Integrated constraint from localization}
\label{sec:localization}

The $S^3$ free energy of the theory with real masses for the flavor symmetry can be computed exactly with supersymmetric localization~\cite{Pestun:2007rz,Kapustin:2010xq,Nosaka:2015iiw,Kapustin:2009kz}, and its fourth derivative with respect to the masses is an integral of the four-point functions of Section~\ref{sec:Flav-Corre}.
In this section we use it both to fix the parameter $c_D$ of the first curvature correction independently of the non-degeneracy assumption of Section~\ref{sec:second}, and as a consistency check on our amplitudes.

We write the integral constraint in Section~\ref{sec:IntCor} and compute the free energy in Section~\ref{sec:LocRes}. At quartic order in the masses the free energy has no term at the order of tree-level open strings, so the integrated tree-level correlators must vanish at every order in $1/\sqrt\nu$.
In Section~\ref{sec:SolvLoc} we show that this condition fixes $c_D = -\tfrac{11}{8}$ at order $1/\nu$, and that our amplitudes then satisfy it through order $\nu^{-2}$ for any value of $x$.

\subsection{Integrated correlators}
\label{sec:IntCor}

Let us first write the fourth mass derivative of the free energy as an integral of the correlators of Section~\ref{sec:Flav-Corre}.
We give real masses to the $N_f$ fundamental hypermultiplets of the first gauge group, which transform under the $SU(N_f)$ of Section~\ref{sec:Corr}, and collect the masses in the traceless matrix $m=m_aT^a$, with $m_a$ non-zero only along the Cartan generators, normalized as $\Tr(T^aT^b)=\frac12\delta^{ab}$.
We write $F(m)=-\log Z(m)$ for the free energy on the unit sphere.

In $\cN=2$ language, a real mass is the scalar $\sigma$ of a background vector multiplet coupled to the flavor current. On the unit sphere, supersymmetry requires that we also turn on its auxiliary field, $D=i\sigma$~\cite{Closset:2012vg}.
For each Cartan generator the background therefore couples to the two scalars of the current multiplet, the moment map $J^a$ with $\Delta=1$ through $D$, and the scalar $K^a$ with $\Delta=2$ through $\sigma$.
Their two-point functions are
\es{JKnorm}{
\langle J^a(x)J^b(0)\rangle=\frac{k_F\,\delta^{ab}}{16\pi^2x^2}\ec\qquad\langle K^a(x)K^b(0)\rangle=\frac{k_F\,\delta^{ab}}{8\pi^2x^4}\ec
}
which defines the flavor central charge $k_F$ in the normalization of~\cite{Closset:2012vg}, where a free chiral multiplet of charge one has $k_F=1$.
In terms of the operators of~\eqref{normalize-scalars}, $J^a=\frac{\sqrt{k_F}}{4\pi}\phi^a$ and $K^a=\frac{i\sqrt{k_F}}{2\sqrt2\,\pi}M^a$, where the factor $i$ compensates the negative two-point function of $M$.

For hypermultiplets, the supersymmetric mass term on $S^3$ also contains terms of order $m^2$, which in the free theory couple $m_am_b$ to the bilinears $q^\dagger T^aT^bq$ of the hypermultiplet scalars~\cite{Binder:2018yvd}.
In a superconformal theory such a term must multiply a scalar of dimension one in the $\mathbf1$ or the $\mathbf5$ of $SO(3)_R$, the representations in the symmetric product of two masses along the same direction.
Unitarity excludes the $\mathbf5$, and an $R$-singlet scalar with $\Delta=1$ is the superconformal primary of a multiplet that contains an additional supersymmetry current~\cite{Cordova:2016emh}.
Free hypermultiplets have $\cN=4$ supersymmetry and contain such an operator, but our theory has only $\cN=3$, so there are no terms of order $m^2$, and the mass derivatives of $F$ are given by the correlators of the linear coupling alone.

The masses couple to $\int_{S^3}m_a\mathcal O^a$, with $\mathcal O^a=K^a+iJ^a$, that is
\es{Odef}{
\mathcal O^a=\frac{i\sqrt{k_F}}{4\pi}\big(\phi^a+\sqrt2\,M^a\big)\ec
}
where $\phi^a$ and $M^a$ are the components of the $SO(3)_R$ triplets along a fixed direction.
By~\eqref{JKnorm}, the operators $J^a$ and $K^a$ each contribute $\frac{\pi^2k_F}4$ to ${\rm Re}\,\partial^2_{m_a}F|_{m=0}=\frac{\pi^2k_F}2$, while the imaginary part of $\partial^2_{m_a}F$ is a contact term.
The free energy at the fourth order in the masses is given by the integrated connected four-point function,
\es{d4F}{
-F|_{O(m^4)}\equiv-m_am_bm_cm_d\,\frac{\partial^4F}{\partial m_a\partial m_b\partial m_c\partial m_d}\bigg|_{m=0}=\bigg\langle\Big(\int_{S^3}m_a\mathcal O^a\Big)^4\bigg\rangle_c\ed}
Equivalently, the derivatives with respect to the Cartan masses\footnote{We consider the Cartan generators $T^1=\frac12\,{\rm diag}(1,-1,0,0,\dots,0)$ and $T^3=\frac1{2\sqrt6}\,{\rm diag}(1,1,1,-3,0,\dots,0)$.} are
\es{}{-\partial_{m_1}^4F=\bigg\langle\Big(\int_{S^3}\mathcal O^1\Big)^4\bigg\rangle_c\ec&\qquad
-\partial_{m_1}^2\partial_{m_3}^2F=\bigg\langle\Big(\int_{S^3}\mathcal O^1\Big)^2\Big(\int_{S^3}\mathcal O^3\Big)^2\bigg\rangle_c\ec\\
&\partial_{m_3}^4F=\frac43\,\partial_{m_1}^4F-\partial_{m_1}^2\partial_{m_3}^2F\ed}
Each term in the fourth power is an integral over $(S^3)^4$ of a four-point function, and the terms with an odd number of $M$'s vanish by parity.
For scalars of dimensions $\Delta$ and $\Delta'$ with $\langle O_\Delta O_\Delta O_{\Delta'}O_{\Delta'}\rangle=G(U,V)/(x_{12}^{2\Delta}x_{34}^{2\Delta'})$ on $\mathbb R^3$, this integral reduces to one over the cross ratios~\cite{Binder:2018yvd},
\es{sphereInt}{
\int_{(S^3)^4}\langle O_\Delta O_\Delta O_{\Delta'}O_{\Delta'}\rangle=\frac{c_{\Delta\Delta'}}{4}\int_E dU\,dV\,\frac{\bar D_{3-\Delta,3-\Delta,3-\Delta',3-\Delta'}(U,V)}{U^{\Delta}}\,G(U,V)\ec
}
with $c_{11}=192\pi^6$, $c_{12}=32\pi^6$ and $c_{22}=16\pi^6$.
Here $\bar D$ are the functions of~\cite{Dolan:2000ut}, and the integral runs over the euclidean domain $U=|z|^2$ and $V=|1-z|^2$ for some complex $z$, or equivalently $(1-U-V)^2\leq 4 UV$.
The measure on $(S^3)^4$ is invariant under permutations of the points, so all orderings of the operators contribute equally.
Inserting~\eqref{Odef} and~\eqref{sphereInt} in~\eqref{d4F} gives
\es{IC}{
\int_E dU\,dV\,\bigg[\frac{3\bar D_{2222}}{U}\,G_{\phi\phi}+\frac{6\bar D_{2211}}{U}\,G_{\phi M}+\frac{\bar D_{1111}}{U^2}\,G_{MM}\bigg]=-\frac{16\,F|_{O(m^4)}}{\pi^2k_F^2}\ec
}
where $G_{\phi\phi}=m_am_bm_cm_d\sum_iG^{abcd}_{\phi\phi,i}$ is the connected part of the first correlator in~\eqref{corre-R-structeres} with all $\beta^i=1$, as appropriate for operators polarized along the same direction.
We define $G_{\phi M}$ and $G_{MM}$ in the same way from $\langle\phi\phi MM\rangle$ and from $\langle M^{a,A}M^{b,B}M^{c,C}M^{d,D}\rangle=\beta^iG^{abcd}_{MM,i}(U,V)/(x_{12}^4x_{34}^4)$.
The superconformal Ward identities fix $\langle MMMM\rangle$ in terms of the other two correlators.
Each $G_{MM,i}$ is obtained by acting with a fourth-order differential operator on the $G_{\phi\phi,j}$ and with a second-order one on the $G_{\phi M,j}$, at the six crossing images of $(U,V)$, so that we can write the localization constraint as
\es{}{
&\int_E dU\,dV\,\bigg[\frac{3\bar D_{2222}}{U}\,G_{\phi\phi}+\frac{6\bar D_{2211}}{U}\,G_{\phi M}\\
&\qquad+\frac{\bar D_{1111}}{U^2}\sum_{\pi}\sum_{i,j}\Big(\mathcal D^{(4)}_{\pi,ij}\,G_{\phi\phi,j}+\mathcal D^{(2)}_{\pi,ij}\,G_{\phi M,j}\Big)\big(\pi(U,V)\big)\bigg]=-\frac{16\,F|_{O(m^4)}}{\pi^2k_F^2}\ec\\
&\qquad G_{\phi\phi,j}=m_am_bm_cm_d\,G^{abcd}_{\phi\phi,j}\ec\qquad G_{\phi M,j}=m_am_bm_cm_d\,G^{abcd}_{\phi M,j}\ec
}
We derive the explicit Ward identities using SCWIGEE~\cite{SCWIGEE} and give them in the ancillary file.

\subsection{Localization results}
\label{sec:LocRes}

We now compute $F(m)$ for the $U(N)_k\times U(N)_{-k}$ ABJM theory with $N_f$ fundamental hypermultiplets coupled to each gauge group~\cite{Hohenegger:2009as,Gaiotto:2009tk,Hikida:2009tp,Ammon:2009wc}.
Its partition function localizes to the matrix integral~\cite{Kapustin:2009kz}
\es{Zmm}{
Z=\frac1{(N!)^2}\int d^N\sigma\,d^N\tilde\sigma\,\frac{e^{i\pi k\sum_i(\sigma_i^2-\tilde\sigma_i^2)}\prod_{i<j}4\sinh^2\pi(\sigma_i-\sigma_j)\,4\sinh^2\pi(\tilde\sigma_i-\tilde\sigma_j)}{\prod_{i,j}4\cosh^2\pi(\sigma_i-\tilde\sigma_j)\,\prod_i\det\big[2\cosh\pi(\sigma_i+m)\big]\big(2\cosh\pi\tilde\sigma_i\big)^{N_f}}\ec
}
where $\sigma_i$ and $\tilde\sigma_i$ are the eigenvalues of the two gauge groups and the determinant is over the flavor indices.
Following~\cite{Marino:2011eh}, we write $Z$ as the partition function of an ideal Fermi gas, whose grand potential is a cubic polynomial in the chemical potential $\mu$ up to corrections exponentially small in $\mu$.
We show in Appendix~\ref{app:FermiGas} that, to quartic order in the masses, exactly in $k$ and $N_f$ and to all orders in $1/N$,
\es{Zairy}{
Z(N,m)=e^{A(m)}\,C^{-\frac13}\,{\rm Ai}\Big[C^{-\frac13}\big(N-B+\Tr m^2\big)\Big]\ec
}
with
\es{CBA}{
C&=\frac{2(k+N_f)}{\pi^2(k+2N_f)^2}\ec\qquad B=\frac k{24}-\frac{N_f}8+\frac k{3(k+2N_f)^2}\ec\\
A(m)&=A_0+\Big[\frac{i\pi k}4+\frac{N_f}2\Big(1+\frac{\pi^2}4\Big)\Big]\Tr m^2+\frac{\pi^2}4\big(\Tr m^2\big)^2+\frac{\pi^2N_f(16-\pi^2)}{48}\Tr m^4+O(m^6)\ed
}
At $m=0$ this reproduces the result of~\cite{Marino:2011eh}.
The constant $A_0$ is not known, but it is not needed for the mass derivatives.

From~\eqref{Zairy}, the free energy is
\es{Fm}{
F(N,m)={}&F_0(N+\Tr m^2)-\Big[\frac{i\pi k}4+\frac{N_f}2\Big(1+\frac{\pi^2}4\Big)\Big]\Tr m^2\\
&-\frac{\pi^2}4\big(\Tr m^2\big)^2-\frac{\pi^2N_f(16-\pi^2)}{48}\Tr m^4+O(m^6)\ec
}
where $F_0(N)=F(N,0)$.
It gives $k_F=\frac2{\pi^2}\big[F_0'(N)-\frac{N_f}2\big(1+\frac{\pi^2}4\big)\big]$, and in the type IIA limit $k\to\infty$ at fixed $\lambda=N/k$ we find
\es{tauIIA}{
k_F=\frac{\sqrt2}{\pi}\,k\,\hat\lambda^{\frac12}+O(k^0)\ec\qquad F_0''(N)=\frac{\pi}{2\sqrt2\,\hat\lambda^{\frac12}}+O(k^{-1})\ec\qquad\hat\lambda=\lambda-\frac1{24}\ed
}
With~\eqref{Fm}, the right-hand side of~\eqref{IC} is
\es{ICrhs}{
-\frac{16\,F|_{O(m^4)}}{\pi^2k_F^2}=\frac{8N_f(16-\pi^2)}{k_F^2}\,\Tr m^4+\frac{96\big(\pi^2-2F_0''(N)\big)}{\pi^2k_F^2}\,\big(\Tr m^2\big)^2\ec
}
or in terms of the Cartan derivatives
\es{}{-\frac{16\,\partial_{m_1}^4F}{\pi^2k_F^2}=\frac{N_f(16-\pi^2)}{k_F^2}+\frac{24\big(\pi^2-2F_0''\big)}{\pi^2k_F^2}\ec\\
-\frac{16\,\partial_{m_1}^2\partial_{m_3}^2F}{\pi^2k_F^2}=\frac{N_f(16-\pi^2)}{6k_F^2}+\frac{8\big(\pi^2-2F_0''\big)}{\pi^2k_F^2}\ec\\
-\frac{16\,\partial_{m_3}^4F}{\pi^2k_F^2}=\frac{7N_f(16-\pi^2)}{6k_F^2}+\frac{24\big(\pi^2-2F_0''\big)}{\pi^2k_F^2}\ed}
This is of order $1/k_F^2$, whereas the tree-level correlators are of order $1/k_F$. The reason is that the terms of $F$ at the order of tree-level open strings come from first order in the potential $\Psi$ that the masses create for the eigenvalues, that is, from worldsheets with one boundary. As shown in Appendix~\ref{app:FermiGas}, at this order the masses only shift $N\to N+\Tr m^2$ and add $\frac{i\pi k}4\Tr m^2$ to $A(m)$, so they reach the quartic terms only through $F_0''(N)=O(k^0)$.
The tree-level correlators must therefore integrate to zero in~\eqref{IC} for every $\lambda$, and hence at every order in $1/\sqrt\nu$.
The first non-zero contributions are at one loop, and the single-trace term of~\eqref{ICrhs}, which does not depend on $\lambda$ at fixed $k_F$, is a prediction for the one-loop amplitude.

\subsection{Imposing the constraints}
\label{sec:SolvLoc}

We now show that our tree-level correlators integrate to zero in~\eqref{IC} through order $\nu^{-2}$.
In the planar limit they are single trace, and for commuting masses every color ordering comes with the same factor $\Tr m^4$.
The left-hand side of~\eqref{IC} then involves only the sums over color orderings
\es{ordsum}{
\sum_i\big[M_{\phi\phi,i}(s,t)+M_{\phi\phi,i}(t,u)+M_{\phi\phi,i}(u,s)\big]\ec\quad
\sum_i\big[M^{\rm adj}_{\phi M,i}(s,t)+M^{\rm adj}_{\phi M,i}(s,u)+M^{\rm alt}_{\phi M,i}(s,t)\big]\ec
}
from which $G_{MM}$ follows through the Ward identities.
The Mellin amplitudes consist of the gluon-exchange term, which is exact in $\nu$, and of polynomial contact terms, which start at order $1/\nu$.
The gluon-exchange term does not contribute, since its color factors $f^{abe}f^{cde}$ vanish for commuting masses.\footnote{In Mellin space the sums~\eqref{ordsum} of the gluon-exchange amplitudes vanish identically, and the terms that cancel have poles in the same channel; the cancellation therefore also holds in position space.}
We integrate the contact terms by writing them in position space in terms of $\bar D$ functions, and each gives a rational multiple of $\pi^2$.

At order $1/\nu$ the contact terms are the two $F^4$ vertices, whose coefficients are fixed by the flat-space amplitude, and a term of degree one, which vanishes in flat space and whose coefficient follows from $A^{(1)}$.
Their sums~\eqref{ordsum} do not vanish, so the constraint~\eqref{IC} is non-trivial at this order.
The coefficient of the degree-one term is linear in $c_D$, so this condition fixes $c_D=-\frac{11}8$, in agreement with the value found in Section~\ref{sec:second} from the non-degeneracy of the leading trajectories, but without using that assumption in this case.
At order $\nu^{-3/2}$ the sums~\eqref{ordsum} of the contact terms vanish identically, so the constraint is satisfied trivially.

At order $\nu^{-2}$ the contact terms depend on $x$, and their coefficients, which we fix from the bootstrap, are listed in Table~\ref{tab:wilson}. The $x$-dependent part is $\frac{4\pi^2x}{17}$ times the contact terms of order $1/\nu$, which integrate to zero, so the constraint cannot fix $x$.
The remaining terms also integrate to zero, giving a non-trivial check of the bootstrap up to this order.
We leave the one-loop test of~\eqref{ICrhs} for future work, and in Section~\ref{sec:compare} we propose a value of $x$ from a comparison of open- and closed-string OPE data.

\section{Comparison of open and closed string scattering}
\label{sec:compare}
In this section we compare the Regge trajectories of our open strings with the closed-string results from ABJM theory~\cite{Chester:2024esn}, with the aim of determining the coefficient $x$ of Section~\ref{sec:second}. After pairing open- and closed-string trajectories in Section~\ref{sec:loops}, we propose in Section~\ref{sec:var} a criterion that compares the variance of the dimensions of degenerate operators on paired subleading trajectories at the massless level $\delta = 0$. We test the criterion on AdS$_5$, where the second curvature correction to the open-string amplitude on AdS$_5\times S^3$ was likewise determined up to one coefficient, $c^{(2)}$ \cite{Alday:2024ksp}, which localization fixed to $c^{(2)} = 0$; our criterion reproduces this value. Applied to AdS$_4$, it gives $x=\tfrac{5}{16}$, and in Section~\ref{sec:xconseq} we discuss the consequences of this value.

\subsection{Paired leading trajectories}
\label{sec:loops}

We first pair the leading Regge trajectories of closed and open strings using the superconformal Casimir. As we will see, on paired trajectories the dimension of a closed string differs from twice that of an open string by a classical term proportional to $d-2$, the number of AdS directions transverse to the plane of rotation, and we conjecture that the one-loop term at the next order is also proportional to $d-2$.

We compare the open and closed strings in both $\mathrm{AdS}_4$ and $\mathrm{AdS}_5$. The closed strings are described by $\cN=4$ SYM, with $d=4$ and $N_Q=16$ Poincar\'e supercharges, and by ABJM theory, with $d=3$ and $N_Q=12$, and the open strings by the $4d$ $\cN=2$ theory, with $d=4$ and $N_Q=8$, and by the flavored ABJM theory, with $d=3$ and $N_Q=6$. In each case we will use the dimension shifted by the shadow point of Section~\ref{sec:ope}, $\tilde\Delta=\Delta-\frac12(d-\frac{N_Q}2)$. For both open strings the shadow point vanishes and $\tilde\Delta=\Delta$, while for the closed strings $\tilde\Delta=\Delta+2$ in $\mathrm{AdS}_5$ and $\tilde\Delta=\Delta+\frac32$ in $\mathrm{AdS}_4$.

For an operator at level $\delta$, $\tilde\Delta$ has the expansion
\es{Dtilde}{
\tilde\Delta=a_0\frac{\sqrt\delta}{\epsilon}+\tau^{(2)}\epsilon+\tau^{(4)}\epsilon^3+O(\epsilon^5)\ec
}
where $a_0=2$ for closed and $a_0=1$ for open strings, and $\epsilon=\nu^{-1/4}$ in $\mathrm{AdS}_4$ and $\epsilon=\lambda^{-1/4}$ in $\mathrm{AdS}_5$.\footnote{For $\cN=4$ SYM and the $4d$ $\cN=2$ theory the data are those of~\cite{Alday:2023mvu} and~\cite{Alday:2024ksp}, for ABJM theory those of~\cite{Chester:2024esn}, and for our open string~\eqref{q2data1} and~\eqref{tau4}. For the $4d$ $\cN=2$ amplitude we use the localization value $c^{(2)}=0$ unless stated otherwise.}
In all four theories the long multiplets that contribute to the massive poles have an $R$-singlet superconformal primary of dimension $\Delta$ and spin $\ell$.
Their quadratic Casimir is
\es{varcas}{
\mathcal C=\Delta\Big(\Delta-d+\frac{N_Q}2\Big)+\ell(\ell+d-2)=\tilde\Delta^2-\frac14\Big(d-\frac{N_Q}2\Big)^2+\ell(\ell+d-2)\ec
}
and~\eqref{Dtilde} gives
\es{varC1}{
\frac{\mathcal C}{a_0}=\frac{a_0\,\delta}{\epsilon^2}+C^{(1)}+O(\epsilon^2)\ec\qquad
C^{(1)}=2\hat\tau^{(2)}+\frac{\ell(\ell+d-2)-\frac14(d-\frac{N_Q}2)^2}{a_0}\ec
}
with $\hat\tau^{(2)}=\sqrt\delta\,\tau^{(2)}$.
The leading term is $R^2/\ell_s^2$ times the total oscillator level of the flat-space string, so dividing by $a_0$ normalizes $\mathcal C$ such that a closed string counts as two open strings.

We label the leading trajectories of ABJM theory as in~\cite{Chester:2024esn}: $(\text{odd})_+$ has $\ell=2\delta-1$, and $(\text{even})_\pm$ have $\ell=2\delta-2$.
On the leading trajectories the first-order Casimir of a closed string is exactly twice that of an open string,
\es{varlead}{
C^{(1)}_{\cN=4}&=2C^{(1)}_{\cN=2}=5\delta^2-3\delta\ec\\
C^{(1)}_{(\text{odd})_+}&=2C^{(1)}_{B}=5\delta^2-2\delta\ec\qquad
C^{(1)}_{(\text{even})_+}=2C^{(1)}_{A}=5\delta^2-5\delta\ec
}
which fixes the pairs that we compare: $(\text{odd})_+$ with $B$ and $(\text{even})_+$ with $A$ in $\mathrm{AdS}_4$, and $\ell=2\delta-2$ with $\ell=\delta-1$ in $\mathrm{AdS}_5$.
The trajectory $(\text{even})_-$ has $C^{(1)}=5\delta^2-5\delta+\frac32$, which is not twice the value on any open-string trajectory, and we do not use it. Similarly, the open-string trajectory $C$ has $2C_C^{(1)} = 5\delta^2 - 8\delta + 3$, which matches no closed-string trajectory, so we do not use it either.

\subsection{Degenerate operators and the value of $x$}
\label{sec:var}

Away from the leading trajectories several operators share the same family, level and spin, and the second curvature correction determines the variance of their first-order dimensions as an affine function of $x$.
We now compare these variances between closed and open strings at the point $\delta=0$ of their continuation in $\delta$.
The means of paired closed and open strings agree there, and we ask that their variances agree as well.

We label the Regge trajectories by $n=1,2,\dots$, with $n=1$ the leading one and the spin falling by two at each step.
For the operators of one family $X$ at level $\delta$ on the trajectory $n$ we take the $f^{(0)}$-weighted mean and variance of $C^{(1)}$ in~\eqref{varC1},
\es{varV}{
\bar C_{X,n}=\frac{\langle f^{(0)}C^{(1)}\rangle}{\langle f^{(0)}\rangle}\ec\qquad
V_{X,n}=\frac{\langle f^{(0)}(C^{(1)})^2\rangle}{\langle f^{(0)}\rangle}-\bar C_{X,n}^2
=4\,\bigg[\frac{\langle f^{(0)}(\hat\tau^{(2)})^2\rangle}{\langle f^{(0)}\rangle}-\bigg(\frac{\langle f^{(0)}\hat\tau^{(2)}\rangle}{\langle f^{(0)}\rangle}\bigg)^2\bigg]\ed
}
At the physical levels $V\ge0$, and $V=0$ on the leading trajectories by the non-degeneracy assumption.
For our open string $\langle f^{(0)}(\hat\tau^{(2)})^2\rangle$ depends linearly on $x$ while the mean is fixed.
On a fixed trajectory $\bar C_{X,n}$ and $V_{X,n}$ are rational functions of $\delta$, which we continue to $\delta=0$.

On the leading trajectories $\delta=0$ is the point where the trajectories reach the multiplets of the conserved currents.
There each of the six trajectories of~\eqref{varlead} sits at the unitarity bound of long multiplets at a negative spin and has $\mathcal C=0$, which is the value of the Casimir of the flavor-current multiplet and of the stress-tensor multiplet.
This is the AdS counterpart of the flat-space statement that the leading Regge trajectory contains the massless gluon, or graviton, at $m^2=0$.
On the subleading trajectories $\delta=0$ corresponds to no operator, but the means agree there between paired closed and open strings, as shown in Table~\ref{tab:delta0means}.
\begin{table}[t]
\centering
\renewcommand{\arraystretch}{1.3}
\begin{tabular}{c|cc|cc|cc}
\toprule
$n$ & $(\text{odd})_+$ & $B$ & $(\text{even})_+$ & $A$ & $\cN=4$ & 4d $\cN=2$\\ \midrule
$1$ & $0$ & $0$ & $0$ & $0$ & $0$ & $0$\\
$2$ & $4$ & $4$ & $7$ & $7$ & $5$ & $5$\\
$3$ & $12$ & $12$ & $18$ & $18$ & $14$ & $14$\\
\bottomrule
\end{tabular}
\caption{The mean $\bar C_{X,n}(0)$ of the first-order coefficient~\eqref{varC1} at $\delta=0$ on the first three trajectories, for the closed strings of ABJM theory and $\cN=4$ SYM and the paired open strings. It depends neither on $x$ nor on $c^{(2)}$.}
\label{tab:delta0means}
\end{table}

In $\mathrm{AdS}_5$ the variances on the first subleading trajectories also agree at $\delta=0$, exactly at the localization value $c^{(2)}=0$.
The second-order data of~\cite{Alday:2024ksp} give $V_{\cN=2,n}(0)=-4(n-1)^2c^{(2)}$ on the trajectories $n=2,\dots,5$, while for $\cN=4$ SYM the brackets of~\cite{Julius:2024ewf} give $V_{\cN=4,2}(0)=0$.
The condition $V_{\rm closed}(0)=V_{\rm open}(0)$ on the first subleading trajectories is therefore equivalent to $c^{(2)}=0$.

In $\mathrm{AdS}_4$ the second-order data of~\cite{Chester:2024esn} give $V_{(\text{odd})_+,2}(0)=0$ and $V_{(\text{even})_+,2}(0)=-4$ on the first subleading trajectories, and our mixed correlator gives
\es{varVD6}{
V_{A,2}&=\frac{4(2\delta-3)\big[224\delta^2+585\delta+198+4x(103\delta-12)(\delta+3)\big]}{51(\delta+3)^2}\ec\\
V_{B,2}&=V_{A,2}+\frac{4(2\delta-3)(\delta-3)}{3(\delta+3)}\ec
}
so that $V_{A,2}(0)=\frac{64x-88}{17}$ and $V_{B,2}(0)=\frac{64x-20}{17}$.
The two conditions
\es{varcond}{
V_{B,2}(0)=V_{(\text{odd})_+,2}(0)\ec\qquad V_{A,2}(0)=V_{(\text{even})_+,2}(0)
}
are both solved by $x=\frac5{16}$.
Since the same criterion reproduces the localization value of $c^{(2)}$ in $\mathrm{AdS}_5$, we conjecture that $x=\frac5{16}$.
On the second subleading trajectories our data give $V_{X,3}(0)=4V_{X,2}(0)$ for $X=A,B$, i.e., the same ratio $(n-1)^2$ as in $\mathrm{AdS}_5$.
The conjecture therefore predicts $V_{(\text{odd})_+,3}(0)=0$ and $V_{(\text{even})_+,3}(0)=-16$ for ABJM theory.

\subsection{Consequences of $x=\frac5{16}$}
\label{sec:xconseq}

We split the dimensions into the contribution of the classical string and its quantum corrections, $\Delta=\Delta_{\rm cl}+\Delta_{\text{1-loop}}+\dots$, where the $L$-loop term is suppressed by $\epsilon^{2L}$ relative to $\Delta_{\rm cl}$ at fixed $\ell\,\epsilon^2$.
The classical term is given by the folded glued string solution of~\cite{Alday:2024yax}, which for open strings in AdS$_4$ gives
\es{Eclass}{
\Delta_{\rm cl}={}&\sqrt{\ell+J_1}\,\epsilon^{-1}\bigg[1+\epsilon^2\left(\frac{3\ell}{4}+\frac{J_1}{4}+\frac{J_2^2}{2(\ell+J_1)}\right)
\\
&+\epsilon^4\left(\frac{3J_1^2}{32}-\frac{J_2^4}{8(\ell+J_1)^2}+\frac{J_1J_2^2}{4(\ell+J_1)}-\frac{13J_1\ell}{16}+\frac{5J_2^2}{8}-\frac{21\ell^2}{32}\right)+O(\epsilon^6)\bigg]\ec
}
with $(J_1,J_2^2)=(1,0)$, $(\frac12,\frac14)$ and $(\frac32,\frac34)$ for $A$, $B$, and $C$ respectively, and $\epsilon=\nu^{-1/4}$ as in~\eqref{Dtilde}.

Comparing with the curvature expansion \eqref{Dtilde}, we find that the terms $\delta^{k+1/2}\epsilon^{2k-1}$ are entirely classical, and the $L$-loop energy first contributes to $\delta^{k+1/2-L}\epsilon^{2k-1}$. So we can expand $\tilde\Delta_{\rm c}-2\tilde\Delta_{\rm o}$ up to one-loop and find, with $\ell_{\rm c}=2\ell_{\rm o}$,
\es{diff1}{
\tilde\Delta_{\rm c}-2\tilde\Delta_{\rm o}=\epsilon\big(\tfrac{d-2}2\sqrt\delta+O(\delta^{-1/2})\big)+\epsilon^3 \big(\xi \delta^{3/2}+O(\delta^{1/2})\big)+O(\epsilon^5)\ed
}
The terms $\delta^{k+1/2}\epsilon^{2k-1}$ that only receive classical contributions automatically cancel, while at order $\epsilon \sqrt\delta$ we find that the difference is entirely due to the classical contributions from \eqref{Eclass}.\footnote{We find that the one-loop part of this term is $-\frac12$ for closed and $-\frac14$ for open strings on all trajectories.}

At order $\epsilon^3$ the coefficient $\xi$ is the same for the two pairs in $\mathrm{AdS}_4$, and the bootstrap gives
\es{diff3}{
\xi_{\mathrm{AdS}_4}=\frac{29}{68}+\frac{38}{17}\,x+\Big(\frac34+4x\Big)\zeta_3\ec\qquad
\xi_{\mathrm{AdS}_5}=\frac94+4\zeta_3-\frac{19+34\zeta_3}{8}\,c^{(2)}\ed
}
The classical strings contribute $-\frac{d-2}2$ to $\xi$ and the rest of $\xi$ is the one-loop contribution.
The conjecture of Section~\ref{sec:var} implies that the one-loop part is also proportional to $d-2$; indeed we find, for general $x$ and $c^{(2)}$ 
\es{varident}{
\xi_{\mathrm{AdS}_5}-2\xi_{\mathrm{AdS}_4}=\frac{19+34\zeta_3}{32}\Big[V_{\cN=2,2}(0)-2\,V_{B,2}(0)\Big]\ec
}
The mismatch on paired leading trajectories is then
\es{diffx}{
\tilde\Delta_{\rm c}-2\tilde\Delta_{\rm o}=(d-2)\Big[\frac12\sqrt\delta\,\epsilon+\Big(\frac98+2\zeta_3\Big)\delta^{3/2}\epsilon^3\Big]+\dots\ec
}
where the dots stand for lower powers of $\delta$ at each order and for terms of order $\epsilon^5$.

With the value $x=\frac5{16}$ we also find that all the denominators containing a factor of 17 simplify to only powers of 2 and 3.\footnote{This happens whenever $x\equiv 12\, (\text{mod }17)$.}
At $x=\frac5{16}$ the twists~\eqref{tau4} on the leading trajectories become
\es{tau4x}{
\hat\tau^{(4)}_{A}=\hat\tau^{(4)}_{D}&=-\frac{\delta^2(21\delta^2-6\delta+1)}{32}-\frac{17}8\delta^3\zeta_3\ec\\
\hat\tau^{(4)}_{B}&=\frac{-84\delta^4-8\delta^3+84\delta^2+8\delta-1}{128}-\frac{17}8\delta^3\zeta_3\ec\\
\hat\tau^{(4)}_{C}&=\frac{-84\delta^4+56\delta^3+28\delta^2+36\delta-9}{128}-\frac{17}8\delta^3\zeta_3\ed
}

\section{Conclusion}\label{sec:conclusion}

Scattering amplitudes in AdS are among the few handles we have on string theory in a curved background with Ramond-Ramond flux beyond the supergravity limit. For open strings, this handle is weakest: there is no quantum spectral curve for open-string states, so the worldsheet bootstrap has to be supplemented by other physical input. Flavored ABJM theory provides a second, structurally different example after the 4d $\mathcal N=2$ $\grUSp(2N)$ theory dual to open strings on AdS$_5\times S^3$. Its flavor multiplet is only $\tfrac13$-BPS, so two independent correlators have to be bootstrapped together, and the massive string states sit in four families of long multiplets. We found that the worldsheet bootstrap, combined with the non-degeneracy of the leading Regge trajectories, shadow symmetry, supersymmetric localization, and a conjectural comparison with closed strings, determines the AdS Veneziano amplitudes to second order in the curvature expansion.

In more detail, we considered correlators of the 3d $\mathcal{N}=3$ flavor multiplet in $U(N)_k\times U(N)_{-k}$ ABJM coupled to a set of $N_f$ fundamental hypermultiplets for each factor of the gauge group. These correlators are dual to type IIA open-string scattering on D6-branes wrapping AdS$_4\times\mathbb{RP}^3$. We first derived the superblock expansion of this correlator, which contains four families of long multiplets, two of which are exchanged by the shadow symmetry of the superconformal Casimir. We then applied the flat-space limit formula to this block expansion and combined it with a worldsheet ansatz for the amplitude in terms of single valued multiple polylogarithms restricted to the real line, which fixed the first two AdS curvature corrections up to two parameters. The first, $c_D$, we fixed in two independent ways: from the shadow symmetry together with the non-degeneracy of leading Regge trajectories, and from an integral constraint that we derived from mass derivatives of the sphere free energy. The second, $x$, is not fixed by localization; we conjectured the value $x=\tfrac{5}{16}$ by comparing the spectrum of open-string states with the closed-string spectrum in AdS$_4\times \mathbb{CP}^3$~\cite{Chester:2024esn}. The low-energy expansion of our amplitudes satisfies the localization constraint through order $D^4F^4$ for any value of $x$, which is a strong check on our results. This value of $x$ also implies that the leading correction to the doubling relations on the leading Regge trajectories in AdS$_4$ and AdS$_5$ are related in a simple way, in fact we find that they are proportional to $d-2$ in AdS$_{d+1}$. 

Looking ahead, it would be nice to make our arguments for $x$ more rigorous. For instance, we could compute the one-loop correction to the CFT data directly from the classical string solution, as was done for closed string states in AdS$_5\times S^5$ \cite{Roiban:2011fe,Gromov:2011de} and AdS$_4\times\mathbb{CP}^3$ \cite{Forini:2012bb,Beccaria:2012qd,Gromov:2014eha}. More generally, we would like to better understand the relation between open and closed string scattering in AdS, perhaps via an analogue of the KLT relations \cite{Kawai:1985xq}. While a relation between the mathematical building blocks of these amplitudes has been observed \cite{Alday:2025bjp,Nocchi:2026yms}, no relation between actual physical amplitudes has been found yet.
 
In this paper, after including every available constraint, we were able to fix up to the second AdS correction to the correlator. Curiously, all AdS Virasoro-Shapiro or AdS Veneziano amplitudes so far have also been fixed only up to second order \cite{Alday:2023mvu,Chester:2024esn,Alday:2024yax,Alday:2024ksp}, with the exception of AdS$_3\times S^3\times M_4$ that is only known up to first order \cite{Chester:2024wnb}. It would be nice to understand why this is the case, and look for other principles that might allow one to fix further corrections, and perhaps eventually finite curvature. Perhaps the aforementioned KLT relation could help accomplish this. Another new source of constraints is string field theory, which has so far only been used to check the first AdS curvature correction for closed string states in AdS$_3\times S^3\times M_4$, AdS$_5 \times S^5$, and AdS$_4\times \mathbb{CP}^3$ \cite{Cho:2018nfn,Alday:2026jkn,Cho:2025coy,Cho:2026kue}, but can likely be pushed to higher order and generalized to open string states. It is possible the pure spinor approach might also be able to provide data, as the formalism has recently been shown to be able to compute OPE coefficients of protected states in AdS$_5\times S^5$ \cite{Alday:2026xfe}.

Finally, the integral constraint from mass derivatives of the sphere free energy that we derived in this work is non-perturbative, so it should have applications beyond checking the low energy expansion in this work. For instance, these constraints can be combined with the numerical conformal bootstrap to constrain CFT data for finite values of $N$ and $N_f$, as was done previously for 3d $\mathcal{N}=8$ \cite{Chester:2024bij} and $\mathcal{N}=6$ \cite{Binder:2020ckj} ABJM, as well as 4d $\mathcal{N}=4$ \cite{Chester:2021aun,Chester:2023ehi} and $\mathcal{N}=2$ \cite{Chester:2022sqb} gauge theories. 

\section*{Acknowledgments} 

We thank Silviu Pufu and Daniel Jafferis for useful discussions. SMC is supported by the Royal Society under the grant URF\textbackslash R1\textbackslash 221310 and the UK Engineering and Physical Sciences Research Council grant number EP/Z000106/1. The work of DRP is supported by STFC DTP research studentship grant ST/Y509231/1. 

\appendix \addtocontents{toc}{\protect\setcounter{tocdepth}{1}}

\section{Block expansion}
\label{sec:block-exp}

In this appendix we derive the long superblocks of the correlators in the channels of Table~\ref{tab:channels}, find all the short and semishort multiplets that can be exchanged together with their superblocks, and use the results to fix the superblocks for selected multiplets in $\cN=2$ theories.
We follow Section~2 of~\cite{Binder:2020ckj}: the quadratic Casimir of the superconformal algebra acts on a pair of operators of the four-point function, and the resulting equation is combined with superconformal Ward identities.

\subsection{Long multiplets and the Casimir equation}
\label{app:multiplets}

We decompose each correlator in its $(12)(34)$ channel.
For the $R$-symmetry,
\es{Rproj}{
\beta^iG_i=\frac13\beta^1\,\mathcal G_{\mathbf1}+\frac12(\beta^3-\beta^2)\,\mathcal G_{\mathbf3}+\Big(\frac12(\beta^2+\beta^3)-\frac13\beta^1\Big)\mathcal G_{\mathbf5}\ec
}
that is $G_i=\sum_{\mathbf r}K_{\mathbf r}^{\ i}\,\mathcal G_{\mathbf r}$.
Each $\mathcal G_{\mathbf r}$ is a sum of conformal blocks $g_{\Delta',\ell'}(U,V)$ over conformal primaries $O=\{\mathbf r,\Delta',\ell'\}$, with coefficients $a_O$ in $\langle\phi\phi\phi\phi\rangle$, $b_O$ in $\langle\phi\phi MM\rangle$ and $c_O$ in $\langle\phi M\phi M\rangle$.
We normalize the blocks as $g_{\Delta',\ell'}=r^{\Delta'}P_{\ell'}(\eta)+O(r^{\Delta'+1})$ in the radial coordinates $U=16r^2/(1+r^2+2r\eta)^2$ and $V=(1+r^2-2r\eta)^2/(1+r^2+2r\eta)^2$.
For the flavor symmetry, each correlator is decomposed into the projectors $P_R^{ab,cd}$ onto the representations $R\subset\mathbf{adj}\otimes\mathbf{adj}$, and the only information that enters is the flavor parity $\varepsilon_f=\pm1$ of $R$, defined by $P_R^{ab,dc}=\varepsilon_fP_R^{ab,cd}$.
Similarly, $\varepsilon_R=1$ for the $R$-symmetry representations $\mathbf1$ and $\mathbf5$, and $\varepsilon_R=-1$ for $\mathbf3$.
\begin{table}[t]
\centering
\begin{tabular}{lccc}
\toprule
correlator & $(12)(34)$ & $(13)(24)$ & $(14)(23)$\\ \midrule
$\langle\phi\phi\phi\phi\rangle$ & $\phi\phi\to\phi\phi$ & $\phi\phi\to\phi\phi$ & $\phi\phi\to\phi\phi$\\
$\langle\phi\phi MM\rangle$ & $\phi\phi\to MM$ & $\phi M\to\phi M$ & $\phi M\to\phi M$\\
$\langle\phi M\phi M\rangle$ & $\phi M\to\phi M$ & $\phi\phi\to MM$ & $\phi M\to\phi M$\\
\bottomrule
\end{tabular}
\caption{The OPE channels of the correlators.}
\label{tab:channels}
\end{table}

The long multiplets in $\phi\times\phi$ have an $R$-singlet superconformal primary of dimension $\Delta$ and spin $\ell$.
Each multiplet contains twelve bosonic conformal primaries, and two of them have the same parity if and only if $\Delta'-\Delta''\equiv\ell'-\ell''$ mod 2.
This splits them into the four lists of Table~\ref{tab:lists}.
The pairs $\phi\phi$ and $MM$ are parity even and $\phi M$ is parity odd, so if $\phi\times\phi$ contains the primaries of one list, then $M\times M$ contains the same list and $\phi\times M$ its partner.
Which list appears in $\phi\times\phi$ depends on the parity of the multiplet, which gives the four families of multiplets of Table~\ref{tab:types}.
Bose symmetry of $\phi\times\phi$ requires $\varepsilon_R (-1)^{\ell'}\varepsilon_f=1$ for every exchanged primary, which removes the triplet marked in Table~\ref{tab:lists} and fixes $\varepsilon_f$ as in Table~\ref{tab:types}.
We find that the marked triplet is absent from $\phi\times M$ as well, so each of the three OPEs sees five primaries of each multiplet.
\begin{table}[t]
\centering
\small
\begin{tabular}{ccp{11.2cm}}
\toprule
list & $\ell$ & conformal primaries $\{\mathbf r,\Delta',\ell'\}$\\ \midrule
I & integer & $\{\mathbf1,\Delta,\ell\}$, $\{\mathbf3,\Delta+1,\ell\pm1\}$, $\{\mathbf1,\Delta+2,\ell\}$, $\{\mathbf5,\Delta+2,\ell\}$, $\{\mathbf3,\Delta+2,\ell\}^\times$\\
II & integer & $\{\mathbf1,\Delta+1,\ell\}$, $\{\mathbf5,\Delta+1,\ell\}$, $\{\mathbf3,\Delta+2,\ell\pm1\}$, $\{\mathbf1,\Delta+3,\ell\}$, $\{\mathbf3,\Delta+1,\ell\}^\times$\\
III & half-integer & $\{\mathbf1,\Delta+\frac32,\ell+\frac32\}$, $\{\mathbf1,\Delta+\frac32,\ell-\frac12\}$, $\{\mathbf3,\Delta+\frac12,\ell+\frac12\}$, $\{\mathbf3,\Delta+\frac52,\ell+\frac12\}$, $\{\mathbf5,\Delta+\frac32,\ell-\frac12\}$, $\{\mathbf3,\Delta+\frac32,\ell-\frac12\}^\times$\\
IV & half-integer & $\{\mathbf1,\Delta+\frac32,\ell+\frac12\}$, $\{\mathbf1,\Delta+\frac32,\ell-\frac32\}$, $\{\mathbf3,\Delta+\frac12,\ell-\frac12\}$, $\{\mathbf3,\Delta+\frac52,\ell-\frac12\}$, $\{\mathbf5,\Delta+\frac32,\ell+\frac12\}$, $\{\mathbf3,\Delta+\frac32,\ell+\frac12\}^\times$\\
\bottomrule
\end{tabular}
\caption{The twelve bosonic conformal primaries of a long multiplet with superconformal primary of dimension $\Delta$ and spin $\ell$, split by parity. In each list, the triplet marked $\times$ has the opposite value of $\varepsilon_R(-1)^{\ell'}$ to the other five and does not contribute to the superblocks.}
\label{tab:lists}
\end{table}
\begin{table}[t]
\centering
\begin{tabular}{cccccc}
\toprule
multiplet & $\ell$ & $\phi\times\phi$, $M\times M$ & $\phi\times M$ & $\varepsilon_f$ & reference primary\\ \midrule
$A$ & integer & I & II & $(-1)^\ell$ & $\{\mathbf1,\Delta,\ell\}$\\
$D$ & integer & II & I & $(-1)^\ell$ & $\{\mathbf1,\Delta+1,\ell\}$\\
$B$ & half-integer & III & IV & $(-1)^{\ell+3/2}$ & $\{\mathbf1,\Delta+\frac32,\ell+\frac32\}$\\
$C$ & half-integer & IV & III & $(-1)^{\ell-3/2}$ & $\{\mathbf1,\Delta+\frac32,\ell+\frac12\}$\\
\bottomrule
\end{tabular}
\caption{The four families of long multiplets: the lists of Table~\ref{tab:lists} that appear in each OPE, the flavor parity $\varepsilon_f$ required by Bose symmetry, and the primary whose coefficient we set to one.}
\label{tab:types}
\end{table}

The quadratic Casimir of the superconformal algebra is $C_S=C_C+\cN D-\frac12C_R+\frac i2Q_{\alpha I}S^\alpha_I$~\cite{Binder:2020ckj}, with $C_C$ and $C_R$ the conformal and $R$-symmetry Casimirs and $D$ the dilatation generator.
On a multiplet whose superconformal primary has quantum numbers $(\Delta,\ell,\mathbf r)$ it takes the value $\lambda_C(\Delta,\ell)+3\Delta-\frac12\lambda_R(\mathbf r)$, with $\lambda_C(\Delta,\ell)=\Delta(\Delta-3)+\ell(\ell+1)$ and $\lambda_R(\mathbf1,\mathbf3,\mathbf5)=0,2,6$.
We act with $C_S$ on the operators $X_3$ and $Y_4$ of $\langle X_1Y_2X_3Y_4\rangle$ and project onto one multiplet $\mathcal O$.
The single-particle Casimirs give constants, and the two-particle term gives
\es{casimir}{
\frac i2\Big[\big\langle X_1Y_2(Q_{\alpha I}X_3)(S^\alpha_IY_4)\big\rangle-\big\langle X_1Y_2(S^\alpha_IX_3)(Q_{\alpha I}Y_4)\big\rangle\Big]_{\mathcal O}=\sum_{O\in\mathcal O}\alpha_O\,e_O\,K_{\mathbf r}\,g_{\Delta',\ell'}\ec
}
where $e_O$ is the coefficient of the primary $O$, that is $a_O$, $b_O$ or $c_O$, and
\es{alphaO}{
\alpha_O=\Delta^2+\ell(\ell+1)-\Delta'(\Delta'-3)-\ell'(\ell'+1)+\frac12\lambda_R(\mathbf r)-6\ed
}
The single-particle constants are the same for $\phi$ and $M$, because $\lambda_C(1,0)=\lambda_C(2,0)$, so~\eqref{alphaO} holds for the three pairs $(\phi,\phi)$, $(M,M)$ and $(\phi,M)$.
Supplementing \eqref{casimir} with the superconformal Ward identities of $\langle\phi\phi\phi\chi\rangle$, $\langle\phi\phi\phi\lambda\rangle$, $\langle\phi\phi M\chi\rangle$ and $\langle\phi\phi M\lambda\rangle$, which we generated with \texttt{SCWIGEE}~\cite{SCWIGEE}, fixes the superblocks whose explicit coefficients we give in the ancillary file.

We find that, since $\phi$ and $M$ are each other's shadows, the coefficients in the superblocks of $\langle\phi \phi \phi \phi\rangle$ and $\langle\phi \phi MM\rangle$ are related by the shadow factor 
\es{bOaO}{
\frac{b_O}{a_O}=-(-1)^{2\ell}\,\frac12(\Delta'-\ell'-2)(\Delta'+\ell'-1)\,.
}

As a check of our results, we can see that the superblock for the 4-point correlator of the moment map operator in $\cN=4$ theories can be decomposed as a sum of our blocks.
Let $\cG^{\cN=4}_{\Delta,\ell}$ be the superblock of~\cite{Chang:2017xmr,Bobev:2017jhk}.\footnote{With our normalization of the conformal blocks, the coefficient of $g_{\Delta+n,\ell+m}$ in $\cG^{\cN=4}_{\Delta,\ell}$ is $4^nf^0_{n,m}$, $\frac23\times 4^n f^1_{n,m}$ and $2\times 4^nf^2_{n,m}$ for $\mathbf r=\mathbf1,\mathbf3,\mathbf5$, where $f^R_{n,m}$ are the coefficients in Section~4.3 of~\cite{Bobev:2017jhk}.} We find
\es{redN4toN3}{
\cG^{\cN=4}_{\Delta,\ell}=\cG^{A}_{\Delta,\ell}+\omega_B\,\cG^{B}_{\Delta+\frac12,\ell+\frac12}+\omega_C\,\cG^{C}_{\Delta+\frac12,\ell-\frac12}+\omega_D\,\cG^{D}_{\Delta+1,\ell}\ec
}
with
\es{omegaN4}{
\omega_B&=\frac{4(\ell+1)(\ell+2)(\Delta+\ell)(\Delta+\ell+2)}{(2\ell+1)(2\ell+3)(\Delta+\ell+1)(\Delta+\ell+3)}\ec\\
\omega_C&=\frac{4\ell(\ell+1)(\Delta-\ell-1)(\Delta+\ell)}{3(2\ell-1)(2\ell+1)(\Delta-\ell)(\Delta+\ell+1)}\ec\\
\omega_D&=\frac{4\Delta(\Delta+1)(\Delta-\ell-1)(\Delta+\ell)}{3(2\Delta+1)(2\Delta+3)(\Delta-\ell)(\Delta+\ell+1)}\ed
}
Here $\cG^X_{\Delta,\ell}$ is the superblock of $\langle\phi\phi\phi\phi\rangle$ of type $X$ with superconformal primary $(\Delta,\ell)$, normalized as in Table~\ref{tab:types}.

Combining the normalization of the bosonic blocks and of the $R$-symmetry structures with reflection positivity, we find that, for canonically normalized fields, the block of a conformal primary $O$ in the channel $(12)(34)$ of $\langle X_1Y_2X_3Y_4\rangle$ is multiplied by $\varepsilon_R(-1)^{\ell'}\lambda^2_{XYO}$ and by the projectors $K_{\mathbf r}$ and $P_R^{ab,cd}$.
Bose symmetry of $\phi\times\phi$ fixes $\varepsilon_R(-1)^{\ell'}=\varepsilon_f$, so each multiplet $\mathcal O$ enters with $\varepsilon_f\lambda^2_{\Phi\Phi\mathcal O}$ times its superblock, normalized to one on the reference primary of Table~\ref{tab:types}.
In the planar limit the projectors appear through $\Tr(\{T^a,T^b\}\{T^c,T^d\})$ for $\varepsilon_f=1$ and $-\Tr([T^a,T^b][T^c,T^d])$ for $\varepsilon_f=-1$, which are positive and contain $\Tr(T^aT^bT^cT^d)$ and its reflection with coefficient $\varepsilon_f$, and $\Tr(T^aT^bT^dT^c)$ and its reflection with coefficient one.
Combining the two signs we find the $s$-channel expansion
\es{polesOPE}{
A_{\phi\phi,i}\big|_{S\text{-poles}}&=-\frac{\pi^2k_F}4\sum_{\mathcal O}\big(\varepsilon_f\lambda^2_{\Phi\Phi\mathcal O}\big)\,\varepsilon_f\sum_{O\in\mathcal O}a_O\,K_{\mathbf r}^{\ i}\,\mathcal B\big[g^{(1111)}_{\Delta',\ell'}\big](S,T)\\
&=\sum_{\mathcal O}C^{\mathcal O}\,\mathcal B\big[\mathcal G^{\mathcal O}_{\phi\phi,i}\big](S,T)\ec\\
A^{\rm adj}_{\phi M,i}\big|_{S\text{-poles}}&=-\frac{\pi^2k_F}4\sum_{\mathcal O}\big(\varepsilon_f\lambda^2_{\Phi\Phi\mathcal O}\big)\,\varepsilon_f\sum_{O\in\mathcal O}b_O\,K_{\mathbf r}^{\ i}\,\mathcal B\big[g^{(1122)}_{\Delta',\ell'}\big](S,T)\\
&=\sum_{\mathcal O}C^{\mathcal O}\,\mathcal B\big[\mathcal G^{\mathcal O}_{MM,i}\big](S,T)\ec}
with $\mathcal G^{\mathcal O}_{\phi\phi,i}$ and $\mathcal G^{\mathcal O}_{MM,i}$ the superblocks of the channels $\phi\phi\to\phi\phi$ and $\phi\phi\to MM$, $\mathcal B$ the Borel transform, and $C^{\mathcal O}$ the coefficient $C^X_{\Delta,\ell}$ of~\eqref{opeexp}.

For the $t$-channel expansion of $\langle\phi\phi MM\rangle$, we consider the block expansion of $\langle\phi M \phi M\rangle$ and we find
\es{polesOPEt}{
A^{\rm adj}_{\phi M,i}\big|_{T\text{-poles}}&=-\frac{\pi^2k_F}4\sum_{\mathcal O}\big(\varepsilon_f\lambda^2_{\Phi\Phi\mathcal O}\big)\cdot1\sum_{O\in\mathcal O}c_O\,K_{\mathbf r}^{\ \sigma(i)}\,\mathcal B\big[g^{(1212)}_{\Delta',\ell'}\big](T,U)\\
&=\sum_{\mathcal O}\varepsilon_f\,C^{\mathcal O}\,\mathcal B\big[\mathcal G^{\mathcal O}_{\phi M,\sigma(i)}\big](T,U)\ec\\
A^{\rm alt}_{\phi M,i}\big|_{T\text{-poles}}&=-\frac{\pi^2k_F}4\sum_{\mathcal O}\big(\varepsilon_f\lambda^2_{\Phi\Phi\mathcal O}\big)\,\varepsilon_f\sum_{O\in\mathcal O}c_O\,K_{\mathbf r}^{\ \sigma(i)}\,\mathcal B\big[g^{(1212)}_{\Delta',\ell'}\big](T,U)\\
&=\sum_{\mathcal O}C^{\mathcal O}\,\mathcal B\big[\mathcal G^{\mathcal O}_{\phi M,\sigma(i)}\big](T,U)\ec
}
with $\mathcal G^{\mathcal O}_{\phi M,i}$ the superblocks of the channel $\phi\times M$ and $\sigma=(2,3,1)$ the permutation of the $R$-structures between the two channels.

\subsection{Shadow map of the superblocks}
\label{app:shadow}

In this appendix we give the explicit expressions behind the shadow relations of Section~\ref{sec:ope}.
The polynomial $Q_{\Delta',\ell'}(s,t)$ in the residues~\eqref{Rdef} is
\es{Qmack}{
Q_{\Delta',\ell'}(s,t)&=-\sum_{q=0}^{\ell'}\sum_{k=0}^{\ell'-q}\Big(\frac{\Delta'-\ell'-s}2\Big)_q\,\mu^{q,k}_{\Delta',\ell'}\Big(1-\frac t2\Big)_k\ec\\
\mu^{q,k}_{\Delta',\ell'}&=\frac{\ell'!\,(h+k+q)_{\ell'-k-q}}{k!\,(\ell'-k-q)!\,(\ell'-q+\frac12)_q}\sum_{p=0}^q\frac{(-1)^{k+p}\,(h+k+q-p)_{\ell'-k-q}}{p!\,(q-p)!}\\
&\quad\times\frac{\big(h-\frac12\big)_{q-p}^2\,(\bar h-p)_p^2}{(2h-1)_{q-p}\,(\Delta'+k+q-p-1)_{\ell'-k-q+p}}\ec
}
where $h=\frac{\Delta'-\ell'}2$ and $\bar h=\frac{\Delta'+\ell'}2$.
The factors $\kappa_X$ in~\eqref{shadowcoef} follow from the coefficients $a_O$ of the superblocks; for instance,
\es{kappaB}{
\kappa_B(\Delta)=\frac{\Gamma(\frac12-\Delta)\,\Gamma(1+\Delta)}{\Gamma(1-\Delta)\,\Gamma(\frac12+\Delta)}\,
\frac{\Gamma\big(\frac{3-\Delta+\ell}2\big)^2\,\Gamma\big(\frac{2+\Delta+\ell}2\big)\,\Gamma\big(\frac{4+\Delta+\ell}2\big)}{\Gamma\big(\frac{2-\Delta+\ell}2\big)\,\Gamma\big(\frac{4-\Delta+\ell}2\big)\,\Gamma\big(\frac{3+\Delta+\ell}2\big)^2}\ec
}
and in general $\kappa_B(\Delta)\kappa_B(-\Delta)=\kappa_C(\Delta)\kappa_C(-\Delta)=\kappa_A(\Delta)\kappa_D(-\Delta)=1$, as required for the shadow map to be an involution.

\subsection{Short and semishort multiplets}
\label{app:short}

We now find all the multiplets that can appear in $\phi\times\phi$, together with their superblocks.
We label the unitary multiplets as in~\cite{Cordova:2016emh}, by their type and by the superconformal primary $[2\ell]^{(R)}_\Delta$ of spin $\ell$, dimension $\Delta$ and $SO(3)_R$ Dynkin label $R$, with $R=0,2,4$ for the $\mathbf1$, $\mathbf3$ and $\mathbf5$.
Long multiplets $L$ have $\Delta>\ell+\frac R2+1$.
The semishort multiplets $A_1$, with $\ell\geq\frac12$, and $A_2$, with $\ell=0$, have $\Delta=\ell+\frac R2+1$, and the short multiplets $B_1$ have $\ell=0$ and $\Delta=\frac R2$.
In this notation the flavor-current multiplet is $\Phi=B_1[0]^{(2)}_1$ and the stress tensor multiplet is $A_1[1]^{(0)}_{3/2}$.

The conformal primaries exchanged in $\phi\times\phi$ are in the $\mathbf1$, $\mathbf3$ or $\mathbf5$.
The products of supercharges that generate a multiplet from its superconformal primary have $SO(3)_R$ spin at most two, so a multiplet contains such conformal primaries only if $R\leq8$.
For each of these multiplets we obtain the conformal primaries with the Racah-Speiser algorithm~\cite{Cordova:2016emh}, and we split the bosonic ones in the $\mathbf1$, $\mathbf3$ and $\mathbf5$ into two sets of opposite parity, as in Table~\ref{tab:lists}.
On each set we then solve the Casimir equation~\eqref{casimir} with the Ward identities, as for the long multiplets.
For a superconformal primary in the representation $\mathbf r_0$ the constant $\alpha_O$ of~\eqref{alphaO} contains the additional term $-\frac12\lambda_R(\mathbf r_0)$.
We did this for the multiplets $B_1$ and $A_2$, for $A_1$ with $\ell\leq5$ and for $L$ with $\ell\leq4$ at a generic value of $\Delta$.
The results are summarized in Table~\ref{tab:allowed}.
Besides the long multiplets with an $R$-singlet superconformal primary, the equation has a solution only for the short multiplets $B_1[0]^{(2)}_1$ and $B_1[0]^{(4)}_2$ and for the semishort multiplets with $R=0$ and $R=2$.\footnote{The equation also has a solution for the long multiplet with $\ell=\frac32$ and a superconformal primary in the $\mathbf5$. This multiplet has the same Casimir eigenvalue as the long multiplet with the same $\Delta$, $\ell=\frac12$ and an $R$-singlet superconformal primary, and it contains the conformal primaries of the superblock $B$ of the latter, which is the solution that we find. It is not a superblock of the former. Its quintet $\{\mathbf5,\Delta+\frac32,0\}$ is the product of three supercharges that is symmetric in the spinor indices acting on the superconformal primary, and it is not annihilated by the supercharges $Q^+_\alpha$ of highest $R$-symmetry weight. A quintet in $\phi\times\phi$ must instead be annihilated by them, since its component of highest weight appears in the OPE of two components of $\phi$ of highest weight, which $Q^+_\alpha$ annihilates.}
For each of them the solution is unique, so the multiplet has one superblock.
Its conformal primaries have the parity $\cP=+$ of Table~\ref{tab:superblocks}, and Bose symmetry fixes $\varepsilon_f$ as in Table~\ref{tab:shortblocks}.
\begin{table}[t]
\centering
{\renewcommand{\arraystretch}{1.2}
\begin{tabular}{lcccc}
\toprule
multiplet & $SO(3)_R$ & $\Delta$ & $\ell$ & in $\phi\times\phi$\\ \midrule
$B_1[0]^{(2)}$ & $\mathbf3$ & $1$ & $0$ & yes\\
$B_1[0]^{(4)}$ & $\mathbf5$ & $2$ & $0$ & yes\\ \midrule
$A_2[0]^{(0)}$ & $\mathbf1$ & $1$ & $0$ & yes\\
$A_2[0]^{(2)}$ & $\mathbf3$ & $2$ & $0$ & yes\\
$A_2[0]^{(4)}$ & $\mathbf5$ & $3$ & $0$ & no\\ \midrule
$A_1[2\ell]^{(0)}$ & $\mathbf1$ & $\ell+1$ & $\geq\frac12$ & yes\\
$A_1[2\ell]^{(2)}$ & $\mathbf3$ & $\ell+2$ & $\geq\frac12$ & yes\\
$A_1[2\ell]^{(4)}$ & $\mathbf5$ & $\ell+3$ & $\geq\frac12$ & no\\ \midrule
$L[2\ell]^{(0)}$ & $\mathbf1$ & $>\ell+1$ & $\geq0$ & yes\\
$L[2\ell]^{(2)}$ & $\mathbf3$ & $>\ell+2$ & $\geq0$ & no\\
$L[2\ell]^{(4)}$ & $\mathbf5$ & $>\ell+3$ & $\geq0$ & no\\ \midrule
$B_1$, $A_2$, $A_1$, $L$ & $\mathbf7$, $\mathbf9$ &  &  & no\\
\bottomrule
\end{tabular}}
\caption{The multiplets that contain conformal primaries in the $\mathbf1$, $\mathbf3$ or $\mathbf5$ of $SO(3)_R$, with the $SO(3)_R$ representation, the dimension $\Delta$ and the spin $\ell$ of their superconformal primary. The spin $\ell$ can be integer or half-integer. The last column records whether the superconformal Casimir equation has a solution, that is, whether the multiplet can appear in $\phi\times\phi$. The identity representation, not listed here, also appears in $\phi\times\phi$.}
\label{tab:allowed}
\end{table}
\begin{table}[t]
\centering
{\renewcommand{\arraystretch}{1.3}
\begin{tabular}{p{1.9in}p{1.3in}ccp{1.3in}}
\toprule
superblock & normalization & $\cP$ & $\varepsilon_f$ & long superblock\\ \midrule
$B_1[0]^{(2)}_1=\Phi$ & $a_{\mathbf3,1,0}=1$ & $+$ & $-1$ & $\frac32\,\cG^B_{\frac12,-\frac12}$\\
$B_1[0]^{(4)}_2$ & $a_{\mathbf5,2,0}=1$ & $+$ & $+1$ & $\lim_{\Delta\to1}\frac{\Delta-1}6\,\cG^D_{\Delta,0}$\\
$A_2[0]^{(0)}_1$ & $a_{\mathbf1,1,0}=1$ & $+$ & $+1$ & $\cG^A_{1,0}$\\
$A_1[2\ell]^{(0)}_{\ell+1}$, integer $\ell$ & $a_{\mathbf1,\ell+1,\ell}=1$ & $+$ & $(-1)^\ell$ & $\cG^A_{\ell+1,\ell}$\\
$A_1[2\ell]^{(0)}_{\ell+1}$, half-integer $\ell$ & $a_{\mathbf1,\ell+\frac52,\ell+\frac32}=1$ & $+$ & $(-1)^{\ell+\frac32}$ & $\cG^B_{\ell+1,\ell}$\\
$A_2[0]^{(2)}_2$ & $a_{\mathbf1,3,1}=1$ & $+$ & $-1$ & $\cG^C_{\frac32,\frac12}$\\
$A_1[2\ell]^{(2)}_{\ell+2}$, integer $\ell$ & $a_{\mathbf1,\ell+3,\ell+1}=1$ & $+$ & $(-1)^{\ell+1}$ & $\cG^C_{\ell+\frac32,\ell+\frac12}$\\
$A_1[2\ell]^{(2)}_{\ell+2}$, half-integer $\ell$ & $a_{\mathbf1,\ell+\frac52,\ell+\frac12}=1$ & $+$ & $(-1)^{\ell+\frac12}$ & $\cG^D_{\ell+\frac32,\ell+\frac12}$\\
\bottomrule
\end{tabular}}
\caption{The superblocks of the short and semishort multiplets of $\phi\times\phi$, with their normalizations, the parity $\cP$ and the symmetry $\varepsilon_f$ as in Table~\ref{tab:superblocks}. The last column gives each superblock in terms of the long superblocks at the unitarity bound, in the normalization of Table~\ref{tab:types}.}
\label{tab:shortblocks}
\end{table}

All these superblocks are limits of the long ones.
At the unitarity bound a long multiplet with an $R$-singlet superconformal primary decomposes as~\cite{Cordova:2016emh}
\es{recombination}{
L[2\ell]^{(0)}_{\Delta}\ \xrightarrow{\ \Delta\to\ell+1\ }\ A_1[2\ell]^{(0)}_{\ell+1}\oplus A_1[2\ell-1]^{(2)}_{\ell+\frac32}\ec
}
where for $\ell=\frac12$ the second multiplet is $A_2[0]^{(2)}_2$, and for $\ell=0$ the two multiplets are $A_2[0]^{(0)}_1$ and $B_1[0]^{(4)}_2$.
A long multiplet has two superblocks, $A$ and $D$ for integer $\ell$ and $B$ and $C$ for half-integer $\ell$.
At the unitarity bound, $A$ and $B$ become the superblock of the first multiplet in~\eqref{recombination}, and $D$ and $C$ that of the second, as in the last column of Table~\ref{tab:shortblocks}.
The superblock $D$ with $\ell=0$ has a pole at $\Delta=1$, whose residue is the superblock of $B_1[0]^{(4)}_2$, and the superblock~\eqref{shortblock} of $\Phi$ is the superblock $B$ at the unitarity bound continued to $\ell=-\frac12$.
For example,
\es{shortexplicit}{
\cG^{A_1[2\ell]^{(0)}}_{\phi\phi,i}&=K_{\mathbf1}^{\ i}\,g_{\ell+1,\ell}+\frac23\,K_{\mathbf3}^{\ i}\,g_{\ell+2,\ell+1}\qquad&&\text{for integer $\ell$}\ec\\
\cG^{A_1[2\ell]^{(0)}}_{\phi\phi,i}&=K_{\mathbf1}^{\ i}\,g_{\ell+\frac52,\ell+\frac32}+\frac23\,K_{\mathbf3}^{\ i}\,g_{\ell+\frac32,\ell+\frac12}\qquad&&\text{for half-integer $\ell$}\ec\\
\cG^{B_1[0]^{(4)}}_{\phi\phi,i}&=K_{\mathbf5}^{\ i}\,g_{2,0}+\frac49\,K_{\mathbf3}^{\ i}\,g_{3,1}+\frac8{45}\,K_{\mathbf1}^{\ i}\,g_{4,0}\ec
}
where the first line with $\ell=0$ is the superblock of $A_2[0]^{(0)}_1$.
The second line with $\ell=\frac12$ is the superblock of the stress tensor multiplet, which contains the stress tensor and the $R$-symmetry current.
The multiplets $A_1[2\ell]^{(0)}_{\ell+1}$ with $\ell\geq1$ contain conserved currents of spin larger than two, and $A_2[0]^{(0)}_1$ contains additional supersymmetry currents~\cite{Cordova:2016emh}, so they are absent in an interacting theory with only $\cN=3$ supersymmetry.
We checked the last column of Table~\ref{tab:shortblocks} against the solutions of the Casimir equation for $B_1$, $A_2$ and for $A_1$ with $\ell\leq5$.

The same holds in the other two channels, where we solved the Casimir equation for the same multiplets.
In $\phi\phi\to MM$, the relation~\eqref{bOaO} holds for every superblock of Table~\ref{tab:shortblocks} with $(-1)^{2\ell}$ replaced by $(-1)^{2\ell}\varepsilon_R(\mathbf r_0)$, where $\ell$ is the spin and $\mathbf r_0$ the $SO(3)_R$ representation of the superconformal primary.
For $\Phi$ this gives~\eqref{shortblock}.
In $\phi\times M$, the superblocks $A$ and $B$ vanish at the unitarity bound, so $\Phi$ and the semishort multiplets with $R=0$ do not appear.
The superblocks of $B_1[0]^{(4)}_2$ and of the semishort multiplets with $R=2$ are the limits of the superblocks $D$ and $C$ of $\phi\times M$ given in Table~\ref{tab:shortblocks}.\footnote{In this limit the coefficients $c_O$ of the conformal primaries that reach their unitarity bound, $\Delta'\to\ell'+1$, vanish linearly. Their conformal blocks have unequal external dimensions and a pole there, $g^{(1212)}_{\Delta',\ell'}\to-\frac{2\ell'}{2\ell'+1}\,g^{(1212)}_{\ell'+2,\ell'-1}/(\Delta'-\ell'-1)$. The product is the conformal block of a primary $\{\mathbf r,\ell'+2,\ell'-1\}$, which belongs to the semishort multiplet but not to the long one.}
The coefficients of all these superblocks are given in the ancillary file.

\subsection{Consequences for $\cN=2$ blocks}
\label{app:blocksN2}
From the superblocks of $\langle \phi \phi \phi\phi\rangle$ we can fix the superblocks for some correlators in $3d$ $\mathcal{N}=2$ theories.
Writing the moment map operator $\phi$ as a vector of the $SO(3)_R$ $R$-symmetry
\es{}{
    \phi^A=\begin{pmatrix}
        \phi^1\\ \phi^2\\ \phi^3 
    \end{pmatrix}\,,
}
after the reduction $\mathcal{N}=3 \to \mathcal{N}=2$ we can define the chiral and current multiplets of $\cN=2$ as
\es{}{
    \varphi=\frac{\phi^1+i\phi^2}{\sqrt{2}},\quad \bar\varphi=\frac{\phi^1-i\phi^2}{\sqrt{2}},\quad J=\phi^3\,.
}
Let us write the correlator $\langle \phi \phi \phi \phi \rangle$ as a vector in the space of $R$-symmetry structures $\{ \delta^{AB}\delta^{CD}, \delta^{AC}\delta^{BD}, \delta^{AD}\delta^{BC}\}$, so that we can write the following correlators as vector contractions
\es{}{
    \langle \varphi \bar\varphi \varphi \bar\varphi\rangle=\langle \phi \phi \phi \phi \rangle \cdot (1,0,1)\ec\\
    \langle J J J J\rangle=\langle \phi \phi \phi \phi \rangle \cdot (1,1,1)\ec\\
    \langle J J \varphi \bar\varphi\rangle=\langle \phi \phi \phi \phi \rangle \cdot (1,0,0)\,.
}
Using that $\bar Q \varphi=0$, we see that the correlators $\langle \varphi \bar\varphi \varphi \bar\varphi\rangle$ and $\langle J J \varphi \bar\varphi\rangle$ are closed under the action of the superconformal Casimir on points 3 and 4, and we therefore expect that they have a superblock expansion by themselves.
In contrast, the superconformal Casimir acting on $\langle J J J J\rangle$ generates the correlator $\langle J J \varphi \bar\varphi\rangle$, so that the constraints of supersymmetry are only non-trivial when considering the vector of correlators
\es{vector}{
    \begin{pmatrix}
        \langle J J J J\rangle \\
        \langle J J \varphi \bar\varphi\rangle
    \end{pmatrix}\,.
    }
Let us recall the blocks for the chiral correlator~\cite{Bobev:2015jxa}, in our normalization of the conformal blocks,
\es{}{
    G^{\varphi\bar\varphi\varphi\bar\varphi}_{\Delta,\ell}=g_{\Delta ,\ell}\!+\!\tfrac{4 \Delta ^2 (\Delta -\ell-1) (\Delta +\ell) }{(2 \Delta -1) (2 \Delta +1) (\Delta-\ell ) (\Delta +\ell+1)}g_{\Delta +2,\ell}\!+\!\tfrac{2 \ell (\Delta -\ell-1) }{(2 \ell+1) (\Delta -\ell)}g_{\Delta +1,\ell-1}\!+\!\tfrac{2 (\ell+1) (\Delta +\ell)}{(2 \ell+1) (\Delta +\ell+1)}g_{\Delta +1,\ell+1}\ec
}
and we can check that the four $\cN=3$ blocks reduce to this superblock, in particular
\es{}{
\cG^A\cdot (1,0,1)=\frac{1}{3} G^{\varphi\bar\varphi\varphi\bar\varphi}_{\Delta,\ell}\ec}
\es{}{\cG^B\cdot (1,0,1)=\frac{2 (\ell+1) (\Delta +\ell+2)}{3 (2 \ell+3) (\Delta +\ell+1)} G^{\varphi\bar\varphi\varphi\bar\varphi}_{\Delta+\frac{1}{2},\ell+\frac{1}{2}}\ec
}
\es{}{\cG^C\cdot (1,0,1)=\frac{2 \ell (\Delta +\ell+1)}{(2 \ell+3) (\Delta +\ell)} G^{\varphi\bar\varphi\varphi\bar\varphi}_{\Delta+\frac{1}{2},\ell-\frac{1}{2}}\ec
}
\es{}{\cG^D\cdot (1,0,1)=\frac{\Delta }{\Delta -1} G^{\varphi\bar\varphi\varphi\bar\varphi}_{\Delta+1,\ell}\ed
}
For the correlators in the vector~\eqref{vector}, we write the contributions of the four blocks $A$, $B$, $C$ and $D$ in terms of the vector superblocks
\es{}{
    G^\text{even,1}_{\Delta,\ell}=\begin{pmatrix}
        g_{\Delta ,\ell}+\frac{4 \Delta  (3 \Delta -1) (-\Delta +\ell+1) (\Delta +\ell)}{(2 \Delta -1)
   (2 \Delta +1) (\ell-\Delta ) (\Delta +\ell+1)}g_{\Delta +2,\ell}\\
   g_{\Delta ,\ell}-\frac{4 (\Delta -1) \Delta  (-\Delta +\ell+1) (\Delta +\ell) }{(2 \Delta -1)
   (2 \Delta +1) (\ell-\Delta ) (\Delta +\ell+1)}g_{\Delta +2,\ell}
    \end{pmatrix}\ec
}
\es{}{
    G^\text{even,2}_{\Delta,\ell}=\begin{pmatrix}g_{\Delta ,\ell}+
\frac{4 \Delta ^2 (\Delta -\ell-1) (\Delta +\ell)}{(2 \Delta -1) (2 \Delta +1) (\Delta
   -\ell) (\Delta +\ell+1)}g_{\Delta +2,\ell}\\
   0
    \end{pmatrix}\ec
}
\es{}{
    G^\text{odd,1}_{\Delta,\ell}=\begin{pmatrix} g_{\Delta ,\ell+1}+ \frac{(3 \ell+1) (-\Delta +\ell+2) (\Delta +\ell)}{(\ell+1) (-\Delta +\ell+1) (\Delta
   +\ell-1)}g_{\Delta ,\ell-1}\\
   g_{\Delta ,\ell+1}-\frac{(-\Delta +\ell+2) (\Delta +\ell) }{(-\Delta +\ell+1) (\Delta +\ell-1)}g_{\Delta ,\ell-1}
    \end{pmatrix}\ec
}

\es{}{
    G^\text{odd,2}_{\Delta,\ell}=\begin{pmatrix} g_{\Delta
   ,\ell+1}+\frac{\ell (-\Delta +\ell+2) (\Delta +\ell)}{(\ell+1) (-\Delta +\ell+1) (\Delta +\ell-1)}g_{\Delta ,\ell-1}\\
 0   \end{pmatrix}\ec
}
and we have
\es{}{
    \begin{pmatrix}
        \langle J J J J\rangle \\
        \langle J J \varphi \bar\varphi\rangle
     \end{pmatrix}|_A=\frac{1}{3} G^\text{even,1}_{\Delta,\ell}\ec
}
\es{}{
    \begin{pmatrix}
        \langle J J J J\rangle \\
        \langle J J \varphi \bar\varphi\rangle
     \end{pmatrix}|_D=\frac{-\Delta-1}{\Delta-1} G^\text{even,1}_{\Delta+1,\ell}+\frac{2(1+2\Delta)}{\Delta-1} G^\text{even,2}_{\Delta+1,\ell}\ec
}

\es{}{
    \begin{pmatrix}
        \langle J J J J\rangle \\
        \langle J J \varphi \bar\varphi\rangle
     \end{pmatrix}|_B=\frac{1}{3} G^\text{odd,1}_{\Delta+\tfrac{3}{2},\ell+\tfrac{1}{2}}\ec
}
\es{}{
    \begin{pmatrix}
        \langle J J J J\rangle \\
        \langle J J \varphi \bar\varphi\rangle
     \end{pmatrix}|_C=-\frac{2\ell-1}{2\ell+3} G^\text{odd,1}_{\Delta+\tfrac{3}{2},\ell-\tfrac{1}{2}}+\frac{8\ell}{2\ell+3} G^\text{odd,2}_{\Delta+\tfrac{3}{2},\ell-\tfrac{1}{2}}\,.
}
As advertised, the mixed correlator $\langle J J \varphi \bar\varphi\rangle$ has an ordinary superblock expansion, since the blocks $G^{\dots,2}$ do not contribute to it, while the correlator of the current multiplet is constrained by supersymmetry only if we consider it together with the mixed one.

\section{Monodromy relations}
\label{sec:mono}

In this appendix we show that the monodromy relations of open strings in AdS~\cite{Alday:2025cxr} follow from the matching of the massive poles, at every order in $1/\sqrt\nu$.
In particular, the amplitudes of Section~\ref{sec:AdS} satisfy them.

Let us begin by discussing the relations.
Color-ordered open-string amplitudes in flat space satisfy linear relations with phases, which follow from deforming the contour of the worldsheet integral from $(0,1)$ to the rest of the real line.
The phases come from the continuation of $z^{-S-1}(1-z)^{-T-1}$ to $z<0$ and to $z>1$.
In AdS the integrand also contains powers of $\log z$ and $\log(1-z)$, which the continuation shifts by $\pm i\pi$, and the relations were generalized to this case in~\cite{Alday:2025cxr}.
For our amplitude the color orderings that enter the contour argument also permute the three $R$-structures.
Using~\eqref{crossPP} to write all the orderings in terms of $A_{\phi\phi,i}$, we find
\es{monorel}{
&e^{\mp i\pi(S-K_0)}A_{\phi\phi,1}(S,U)+A_{\phi\phi,1}(S,T)+e^{\pm i\pi(T-K_0)}A_{\phi\phi,2}(T,U)=0\ec\\
&e^{\mp i\pi(S-K_0)}A_{\phi\phi,3}(S,U)+A_{\phi\phi,2}(S,T)+e^{\pm i\pi(T-K_0)}A_{\phi\phi,3}(T,U)=0\ec\\
&e^{\mp i\pi(S-K_0)}A_{\phi\phi,2}(S,U)+A_{\phi\phi,3}(S,T)+e^{\pm i\pi(T-K_0)}A_{\phi\phi,1}(T,U)=0\ec
}
for both choices of the signs.\footnote{Our $S$, $T$ and $U$ are minus the variables of~\cite{Alday:2025cxr}, where the phases read $e^{\pm i\pi(S+K_0)}$ and $e^{\mp i\pi(T+K_0)}$.}
The operator $K_0$ acts on the integrand of the amplitude to its right.
It removes a trailing zero from the word of a polylogarithm, $K_0L_{w0}=L_w$, and it gives zero on the words that do not end in zero.
At order $\nu^0$ the integrands do not depend on $z$, and~\eqref{monorel} reduce to the relations of flat space.

These relations are equivalent to a condition on the poles.
The relations~\eqref{monorel} hold if and only if, for every integer $\delta\geq1$, the combinations
\es{monopoles}{
A_{\phi\phi,1}(S,T)+(-1)^\delta A_{\phi\phi,1}(S,U)\ec\qquad A_{\phi\phi,2}(S,T)+(-1)^\delta A_{\phi\phi,3}(S,U)
}
have no pole at $S=\delta$.
In this case they have no pole at $S=0$ either.

Let us first show that the matching of the massive poles imposes this condition.
A multiplet $\mathcal O$ contributes to the poles of $A_{\phi\phi,i}(S,T)$ through the Borel transform of its superblock, as in~\eqref{polesOPE}.
Exchanging the first two operators of the correlator exchanges $t$ with $u$ and $\beta^2$ with $\beta^3$, and multiplies the contribution of each conformal primary by $\varepsilon_R(-1)^{\ell'}$.
By Bose symmetry this sign is the flavor parity $\varepsilon_f$ of the multiplet (see Appendix~\ref{app:multiplets}).
Since the Borel transform~\eqref{borel} maps $t\leftrightarrow u$ to $T\leftrightarrow U$, we find
\es{blockBose}{
\mathcal B\big[\mathcal G^{\mathcal O}_{\phi\phi,1}\big](S,U)=\varepsilon_f\,\mathcal B\big[\mathcal G^{\mathcal O}_{\phi\phi,1}\big](S,T)\ec\qquad
\mathcal B\big[\mathcal G^{\mathcal O}_{\phi\phi,3}\big](S,U)=\varepsilon_f\,\mathcal B\big[\mathcal G^{\mathcal O}_{\phi\phi,2}\big](S,T)\ec
}
at every order in $1/\sqrt\nu$.
A multiplet exchanged at level $\delta$ then contributes to the poles of~\eqref{monopoles} with the factor $1+(-1)^\delta\varepsilon_f$.
The combinations~\eqref{monopoles} therefore have no pole at $S=\delta$ if every multiplet exchanged at level $\delta$ has $\varepsilon_f=(-1)^{\delta+1}$, the worldsheet parity of the open-string states at this level.
This is the case for the multiplets of Table~\ref{tab:spectrum}, whose flavor parity is given in Table~\ref{tab:types}.
The same holds at $\delta=0$, where the pole of the gluon-exchange term is due to the flavor-current multiplet, with $\varepsilon_f=-1$.
The matching of the massive poles at all levels therefore implies the monodromy relations at every order in $1/\sqrt\nu$.
As a result, the monodromy relations are not a useful addition to the bootstrap inputs.

Let us now prove the equivalence between \eqref{monopoles} and the monodromy relations.
We first show that the monodromy relations imply the condition on the poles.
A pole of the integral~\eqref{wsint} at $S=\delta$ comes from the terms $z^\delta\log^pz$ in the expansion of $(1-z)^{-T-1}G_{\phi\phi,i}$ at small $z$, since $\int_0^1dz\,z^{\delta-S-1}\log^pz=-p!/(S-\delta)^{p+1}$.
The shift $\log z\to\log z\pm i\pi$ multiplies these poles by $e^{\pm i\pi(S-\delta)}$, up to terms that are regular at $S=\delta$, so that $e^{\mp i\pi(S-K_0)}$ multiplies them by $(-1)^\delta$.
For $\delta\geq1$ the last term of each relation is regular at $S=\delta$, and the poles of the first two relations are those of~\eqref{monopoles}.\footnote{At $S=0$ the last term can have a pole from the denominators of the ansatz~\eqref{ansatz}.}
The third relation gives the second combination again, with $T$ and $U$ exchanged, and by~\eqref{crossPP} the poles at $T=\delta$ give the same conditions.

For the converse we deform the contour of $A_{\phi\phi,i}(S,T)$ as in flat space, which gives $A_{\phi\phi,i}(S,T)=e^{\mp i\pi S}I_-+e^{\pm i\pi T}I_+$, where $I_-$ and $I_+$ are the contributions of $z<0$ and of $z>1$.
Mapped to the interval $(0,1)$, $I_-$ and $I_+$ are integrals of the same type as~\eqref{wsint}, in the variables $(S,U)$ and $(T,U)$ respectively.
By this we mean the measure of~\eqref{wsint} times a finite combination of polylogarithms, with coefficients that are rational in the Mandelstam variables.\footnote{The change of variables also gives a factor of $1-z$, which plays no role in the argument.}
The left-hand side of each relation is then $e^{\mp i\pi S}D_1+e^{\pm i\pi T}D_2$.
Here $D_1$ is the sum of $I_-$ and of the first term of the relation without its phase $e^{\mp i\pi S}$, and $D_2$ is the sum of $I_+$ and of the last term without its phase $e^{\pm i\pi T}$.
Assume now that the combinations~\eqref{monopoles} have no pole at $S=\delta$ for every $\delta\geq1$.
By the argument above, the left-hand side of each relation then has no pole at $S=\delta$, and neither does $D_1$, since $D_2$ is regular there.
Similarly, $D_2$ has no pole at $T=\delta$.

Finally, an integral of this type in the variables $(S,U)$ vanishes if it has finitely many poles in $S$ at fixed $U$.
Indeed, it is bounded by a power of $|S|$ on the circles $|S|=N+\frac12$ with integer $N$, so with finitely many poles it is a rational function of $S$.
At large negative $S$, however, its expansion contains only terms of the form $(-S)^{U-n}\log^m(-S)$ with integer $n$ and $m$.
For generic $U$ this is not the expansion of a rational function, unless the integral vanishes.
Since $D_1$ and $D_2$ are left with finitely many poles, they vanish, and the relations hold.
The poles of $D_1$ at $S=0$ are those of the combinations~\eqref{monopoles} with $\delta=0$, which are therefore absent as well.

As a check of this equivalence, we imposed the relations~\eqref{monorel} and the condition \eqref{monopoles} on the poles separately on the ansatz~\eqref{ansatz}.
Both leave the same space of integrands, with 21 of the 90 coefficients free at first order and 224 of the 926 at second order.

\section{Mass dependence of the free energy}
\label{app:FermiGas}

In this appendix we derive the mass dependence of~\eqref{Zairy} and~\eqref{CBA}.
We only summarize the steps that follow standard methods.

After the Cauchy determinant formula, $Z$ is the canonical partition function of $N$ free fermions with the one-particle density matrix~\cite{Marino:2011eh}
\es{rhoFG}{
\hat\rho=V_1(\hat x)\,K(\hat P)\,V_2(\hat x)\,K(\hat Q)\ec\qquad\hat x=\frac{\hat Q-\hat P}k\ec\qquad[\hat Q,\hat P]=i\hbar\ec\quad\hbar=\frac k{2\pi}\ec
}
where $K(p)=1/(2\cosh\pi p)$, $V_1(x)=\det[2\cosh\pi(x+m)]^{-1}$ and $V_2(x)=(2\cosh\pi x)^{-N_f}$, and $\hat x$ plays the role of the eigenvalues $\sigma_i$ of the first gauge group.
The grand potential $J(\mu)=\Tr\log(1+e^\mu\hat\rho)$ equals $\frac C3\mu^3+B\mu+A$ up to corrections exponentially small in $\mu$, which gives the Airy function~\eqref{Zairy}.
The coefficients $C$ and $B$ follow from the volume enclosed by the Fermi surface at large energy, together with the first Wigner--Kirkwood correction.
This is exact even though $\hat\rho$ depends on $k$ not only through $\hbar$ but also through $\hat x$~\cite{Marino:2011eh,Kallen:2014lsa}, and also in the presence of masses~\cite{Chester:2023qwo}.
Here the masses move the kinks of $V_1$ along $Q-P$, which reduces the enclosed volume by $k\Tr m^2$ and gives $B\to B-\Tr m^2$, while $C$ does not depend on the masses.

The constant $A$ instead receives contributions at all orders in $\hbar$.
The standard method, applied to theories with fundamental matter in~\cite{Mezei:2013gqa} and extended to masses and to $n$-body operators in~\cite{Chester:2020jay,Chester:2023qwo}, computes $J(\mu)$ in the Wigner--Kirkwood expansion in powers of $\hbar$~\cite{Marino:2011eh}.
In earlier work $A$ was obtained by truncating this expansion at some finite order and conjecturing a closed form~\cite{Nosaka:2015iiw,Chester:2023qwo,Kubo:2025dot}.
We cannot determine the mass dependence of $A$ with this approach since the masses enter through $V_1((Q-P)/k)$ and each derivative of $V_1$ brings a factor $1/k$ that is compensated by the accompanying power of $\hbar=k/2\pi$.
The Wigner--Kirkwood expansion of the mass terms is therefore not an expansion in any small parameter, and it cannot be truncated.

The mass dependence of $A$ instead follows from two properties of the Fermi gas near its Fermi surface, which we argue by power counting and check numerically.
The first is an exact formula for the expectation value of one-body operators $\sum_ig(\sigma_i)$ with $g$ decaying at infinity, which extends the analysis of Wilson loops in~\cite{Klemm:2012ii} from exponentials to general $g$.
The second is that their connected correlators are Gaussian, which is the standard bosonization of chiral fermions~\cite{vonDelft:1998pk,Delacretaz:2022ocm} applied to the Fermi surface of this gas.
Earlier work computed such two-point functions only order by order in $\hbar$, and partly numerically~\cite{Chester:2020jay,Hatsuda:2021oxa}.

Expanding in the masses, $V_1\!=\!(2\cosh\pi x)^{-N_f}e^{-\Psi}$ with $\Psi\!=\!\frac12\Tr m^2L^{(2)}+\nobreak{\frac1{24}\Tr m^4 L^{(4)}+\dots}$ and $L(x)=\log2\cosh\pi x$, where we omit the odd terms: the linear one vanishes since $\Tr m=0$, and the others do not contribute to quartic order since $F$ is even in $m$.
The terms of $\Psi$ are even functions of $\hat x$ that decay at infinity, so they are supported near the diagonal $Q=P$ of phase space, which meets the Fermi surface at two points.
Near these points $K(\hat P)$ and $K(\hat Q)$ are exponentials up to corrections of order $e^{-\mu}$, and
\es{rhoLocal}{
\hat\rho=e^{-\frac{i\pi k}4}\,V_1(\hat x)\,V_2\big(\hat x\pm\tfrac i2\big)\,e^{\mp\pi(\hat Q+\hat P)}\ec
}
where the upper (lower) signs refer to the point with positive (negative) $Q$ and $P$.
The phase comes from the Baker--Campbell--Hausdorff formula, and the shift of the argument of $V_2$ from moving $K(\hat P)$ through it.
We treat $V_1$ and $V_2$ as perturbations of the free fermions with one-particle Hamiltonian $\pm\pi(Q+P)$, for which the phase shifts the chemical potential to $\mu-\frac{i\pi k}4$, as in the analysis of Wilson loops in~\cite{Klemm:2012ii}.

The first property is then that, for any even function $g$ that decays at infinity,
\es{onebody}{
\Big\langle\sum_ig(\sigma_i)\Big\rangle=\Big(\frac\mu\pi-\frac{ik}4\Big)\int d\sigma\,g(\sigma)
}
in the grand canonical ensemble, exactly in $k$ and up to corrections exponentially small in $\mu$.
The same result follows from the exact 1/6-BPS Wilson loop $\langle\sum_ie^{2\pi n\sigma_i}\rangle$~\cite{Klemm:2012ii,Okuyama:2016deu,Boldis:2025yll}, by writing $g$ as a superposition of exponentials and keeping the pole at $n=0$.
At first order in $\Psi$, \eqref{onebody} with $\int L^{(2)}=2\pi$ and $\int L^{(4)}=0$ changes $J$ by $-\mu\Tr m^2+\frac{i\pi k}4\Tr m^2$, which reproduces the shift of $B$ and gives the term $\frac{i\pi k}4\Tr m^2$ of $A(m)$.

The second property is that near the two points the fermions are chiral, with a linear dispersion and unit temperature, so their connected correlators are those of a free chiral boson.
With $g(x)=\int d\omega\,\hat g(\omega)e^{i\omega x}$, each Fourier mode of an insertion on the first node changes the energy at the two points by $\pm\omega$, and
\es{twobody}{
\Big\langle\sum_ig_1(\sigma_i)\sum_jg_2(\sigma_j)\Big\rangle_c=\int d\omega\,\hat g_1(\omega)\hat g_2(-\omega)\,\omega\coth\frac\omega2\ec
}
again exactly in $k$ and up to exponentially small corrections, while all higher connected correlators vanish.
An insertion on the second node sits at the position of $V_2$ in $\hat\rho$, so the shift $\hat x\pm\frac i2$ multiplies $\hat g(\omega)$ by $e^{\mp\omega/2}$ at the two points, which replaces $\omega\coth\frac\omega2$ by $\omega/\sinh\frac\omega2$ when the two insertions are on different nodes.
The expansion of $J$ in the flavor potentials therefore stops at second order.
Its mass-dependent terms are $-\langle\sum\Psi\rangle$, $\frac12\langle(\sum\Psi)^2\rangle_c$, and the cross terms between $\Psi$ and the potentials $N_fL$ of the massless flavors on the two nodes.
Since $L$ grows linearly, its Fourier transform is singular at $\omega=0$, and we use its finite part.
For insertions on the same node and on different nodes, respectively, \eqref{twobody} gives
\es{cumulants}{
\Big\langle\sum L\sum L^{(2)}\Big\rangle_c&=1\,,\ \frac{\pi^2}4\ec\\
\Big\langle\sum L^{(2)}\sum L^{(2)}\Big\rangle_c=\Big\langle\sum L\sum L^{(4)}\Big\rangle_c&=2\pi^2\,,\ 2\pi^2\Big(3-\frac{\pi^2}4\Big)\ec
}
from which the remaining terms of $A(m)$ in~\eqref{CBA} follow.

Finally, we note that the terms of $A(m)$ linear in $N_f$ coincide with those found in~\cite{Chester:2023qwo,Kubo:2025dot} for the $\mathcal N=4$ $U(N)$ theory with one adjoint and $N_f$ fundamental hypermultiplets.

\section{Polynomial Mellin amplitudes}
\label{app:contact}

In this appendix we determine the polynomial Mellin amplitudes that are consistent with the superconformal block expansion, and identify them with the flat-space vertices of the D6-brane theory.
Up to degree six there are 32 polynomials for $\langle\phi\phi\phi\phi\rangle$ and 36 for $\langle\phi\phi MM\rangle$.
Table~\ref{tab:wilson} collects the coefficients that we determine.

\subsection{Flat-space vertices}

A polynomial Mellin amplitude corresponds to a contact interaction in AdS, so we start by discussing which vertices are allowed by $\cN=3$ supersymmetry.
To classify the four-point vertices allowed by twelve supercharges, we use the on-shell superfields of four-dimensional $\cN=3$ super-Yang--Mills theory, $\Phi=g^++\eta^I\lambda^+_I+\frac12\eta^I\eta^J\epsilon_{IJK}\phi^K+\eta^3\chi^-$ and its conjugate $\Psi=\chi^++\eta^I\bar\phi_I+\frac12\eta\eta\epsilon\lambda^-+\eta^3g^-$.

Supersymmetry and little-group scaling fix every four-point superamplitude to be $\delta^6(Q)$ times a helicity prefactor times a function $f(s,t)$, and for a local vertex $f$ is a polynomial.
Since $\Psi$ is Grassmann odd, only three types exist: the adjacent pattern $A(\Phi_1\Phi_2\Psi_3\Psi_4)=\delta^6(Q)[12]^2/\langle34\rangle f_{\rm adj}(s,t)$, the alternating pattern $A(\Phi_1\Psi_2\Phi_3\Psi_4)=\delta^6(Q)[13]^2/\langle24\rangle f_{\rm alt}(s,t)$, and $A(\Phi\Phi\Phi\Phi)=\delta^6(Q)[12]^2/\langle34\rangle^2f_3(s,t)$ with its conjugate.
Crossing leaves $f_{\rm adj}$ unconstrained and forces $f_{\rm alt}$ and $f_3$ to be symmetric.

The first two are the vertices $D^{2k}\Tr(F^+F^+F^-F^-)$ and $D^{2k}\Tr(F^+F^-F^+F^-)$, with $k$ the degree of $f$, corresponding to a Mellin polynomial of degree $k+2$.
The third type has no four-gluon and no four-scalar component in flat space.
Its only bosonic component is $g^+\phi\phi\phi$, that is the vertex $\epsilon_{ABC}F^{\mu\nu}\phi^AD_\mu\phi^BD_\nu\phi^C$ dressed with $D^{2k}$, which we write $D^{2k}F\phi(D\phi)^2$.
It has $2k+3$ derivatives, resulting in a polynomial for the Mellin amplitude of degree $k+1$.
For $f_{\rm adj}=s^at^b$ and $f_{\rm alt}=p(s,t)$ the four-scalar amplitudes of the moment map in the basis of the three $R$-structures are, in flat-space variables with $s+t+u=0$,
\es{flatvertex}{
&\Big\{-\frac12t(s+t)s^bt^a,\ \frac12st\,(s^at^b+s^bt^a),\ -\frac12s(s+t)s^at^b\Big\}\ec\\
&\Big\{-\frac12t(s+t)p,\ 0,\ -\frac12s(s+t)p\Big\}\ed
}
The supersymmetric four-scalar structures are therefore exactly the triplets \es{}{\{tu\,g(s,t),\allowbreak\,st\,h(s,t),\allowbreak\,su\,g(t,s)\}\ec} with $g$ arbitrary and $h$ symmetric.
Setting $f_{\rm adj}=f_{\rm alt}=1$ gives the structure $\{tu,\allowbreak st,\allowbreak su\}$ of the sixteen-supercharge vertex $t_8\Tr F^4$, which is the coefficient of $\zeta_2$ in the flat amplitude~\eqref{flat}.
Table~\ref{tab:vertices} lists the first few vertices by the degree of the corresponding Mellin polynomial.
\begin{table}[t]
\centering
\footnotesize
\setlength{\tabcolsep}{4pt}
\begin{tabular}{cllll}
\toprule
Mellin degree & $f_{\rm adj}$ & $f_{\rm alt}$ & $f_3$ & vertex\\ \midrule
$1$ & -- & -- & $1$ & $F\phi(D\phi)^2$\\
$2$ & $1$ & $1$ & -- & $F^4$\\
$2$ & -- & -- & $s+t$ & $D^2F\phi(D\phi)^2$\\
$3$ & $s,\,t$ & $s+t$ & -- & $D^2F^4$\\
$3$ & -- & -- & $s^2+t^2,\ st$ & $D^4F\phi(D\phi)^2$\\
$4$ & $s^2,\,st,\,t^2$ & $s^2+t^2,\ st$ & -- & $D^4F^4$\\
$4$ & -- & -- & $s^3+t^3,\ st(s+t)$ & $D^6F\phi(D\phi)^2$\\
$5$ & $s^3,\,s^2t,\,st^2,\,t^3$ & $s^3+t^3,\ st(s+t)$ & -- & $D^6F^4$\\
$5$ & -- & -- & $s^4+t^4,\ st(s^2+t^2),\ s^2t^2$ & $D^8F\phi(D\phi)^2$\\
$6$ & 5 monomials & 3 monomials & -- & $D^8F^4$\\
$6$ & -- & -- & 3 monomials & $D^{10}F\phi(D\phi)^2$\\
\bottomrule
\end{tabular}
\caption{Independent four-point super-vertices of the flat D6-brane theory by Mellin degree.}
\label{tab:vertices}
\end{table}

The vertices of type $D^{2k}F\phi(D\phi)^2$ do not contribute to the four-scalar amplitude in flat space, but in AdS they acquire a four-scalar component suppressed by one power of $\ell_s/R$ relative to their other components.
Their coefficients in the Mellin amplitude are therefore fixed by the bootstrap one order later in the curvature expansion than those of the vertices $D^{2k}F^4$ of similar degree.
As a check of this, we find that the bootstrap of the third correction $A^{(3)}_{\phi\phi}$, which does not determine $A^{(3)}$ itself, fixes the coefficients $\alpha^{(3)}$ of all the vertices of type $F\phi(D\phi)^2$ in Table~\ref{tab:wilson}, in particular
\es{alpha3}{
\alpha^{(3)}_{\phi\phi,[1;1]}=-\frac{173+4x}{17}\,\pi^4\ec
}
which enters the localization constraint at order $\nu^{-2}$ in Section~\ref{sec:SolvLoc}.
The unfixed directions contribute to the coefficients $\alpha^{(3)}$ of the vertices $D^{2k}F^4$, of which only three combinations are fixed,
\es{alpha3F4}{
\big(\alpha^{(3)}_{\phi\phi,[2;1]}-\alpha^{(3)}_{\phi\phi,[2;2]}\big)\big|_{\pi^2\zeta_3}&=-\frac{3615}2\ec\\
\big(\alpha^{(3)}_{\phi\phi,[2;1]}+\tfrac12\alpha^{(3)}_{\phi\phi,[2;2]}\big)\big|_{\zeta_5}&=-\frac{89493327}{4352}-\frac{40779}{136}\,x\ec\\
\big(\alpha^{(3)}_{\phi\phi,[3;1]}-\tfrac12\alpha^{(3)}_{\phi\phi,[3;2]}-\tfrac12\alpha^{(3)}_{\phi\phi,[3;3]}\big)\big|_{\zeta_3^2}&=-\frac{463134}{17}-\frac{705}{34}\,x\ed
}
\subsection{The polynomials of $\langle\phi\phi\phi\phi\rangle$}

Following Appendix~A of~\cite{Chester:2024esn} we impose that the $\log U$ part of the correlator can be reconstructed as a sum of contributions coming from the long blocks of Appendix~\ref{sec:block-exp}.
The $\log U$ contributions come from double poles that sit at the double-trace twists of each channel, $s=2,4,\dots$ in $\phi\times\phi$, $s=4,6,\dots$ in $\phi\phi\to MM$ and $s=3,5,\dots$ in $\phi\times M$.

For $\langle\phi\phi\phi\phi\rangle$ we take $M_{\phi\phi,1}$ a general polynomial of degree $6$, $M_{\phi\phi,2}$ a symmetric one and $M_{\phi\phi,3}(s,t)=M_{\phi\phi,1}(t,s)$.
The conditions give 12 constraints, which leave 32 independent polynomials.
Eleven of the constraints say that the twist-two double-trace operators in the $R$-symmetry representation $\mathbf5$ have no anomalous dimension: they read $M_{\phi\phi,2}(2,t)+M_{\phi\phi,3}(2,t)=0$ and $M_{\phi\phi,1}(s,2-s)+M_{\phi\phi,1}(2-s,s)=0$.

Every $D^{2k}F^4$ vertex is the leading term of exactly one polynomial in the space above, 24 in total.
The eight remaining directions have flat limits that are not of the supersymmetric form.
They are four-scalar components of vertices of type $F\phi(D\phi)^2$, that are suppressed by $\ell_s/R$ relative to the other components of the same vertex.
The list below gives our choice of basis, that we denote by $M^{[d;j]}_{\phi\phi,i}$ with $M_{\phi\phi,3}(s,t)=M_{\phi\phi,1}(t,s)$.

{\small
\begin{itemize}\setlength{\itemsep}{1pt}
\item[{$[1;1]$}] $f_3=1$, $F\phi(D\phi)^2$: $M_1=1-s$, $M_2=s+t-3$.
\item[{$[2;1]$}] $f_{\rm adj}=1$, $\Tr(F^+F^+F^-F^-)$: $M_1=-2s+4t-st-t^2$, $M_2=2(st-2)$.
\item[{$[2;2]$}] $f_{\rm alt}=1$, $\Tr(F^+F^-F^+F^-)$: $M_1=-2s+4t-st-t^2$, $M_2=4(s+t-3)$.
\item[{$[2;3]$}] $f_3=s+t$, $D^2F\phi(D\phi)^2$: $M_1=10s-6s^2-5st+t^2$, $M_2=-14s+6s^2-14t+7st+6t^2$.
\item[{$[3;1]$}] $f_{\rm adj}=s$, $D^2F^4$: $M_1=-6s^2+16t^2-5st^2-5t^3$, $M_2=-4s-4s^2-4t+2st+5s^2t-4t^2+5st^2$.
\item[{$[3;2]$}] $f_{\rm adj}=t$, $D^2F^4$: $M_1=-2s^2+10st-5s^2t+2t^2-5st^2$, $M_2=-8s+2s^2-8t-6st+5s^2t+2t^2+5st^2$.
\item[{$[3;3]$}] $f_{\rm alt}=s+t$, $D^2F^4$: $M_1=-(s+t)(8s-18t+5st+5t^2)$, $M_2=2(s+t)(9s+9t-26)$.
\item[{$[3;4]$}] $f_3\in\{s^2+t^2,st\}$, $D^4F\phi(D\phi)^2$: $M_1=14s^2-8s^3-4s^2t-3st^2+t^3$, $M_2=2(-9s^2+4s^3-3st+3s^2t-9t^2+3st^2+4t^3)$.
\item[{$[3;5]$}] $f_3\in\{s^2+t^2,st\}$, $D^4F\phi(D\phi)^2$: $M_1=-(s-t)^3$, $M_2=(s-t)^2(s+t-4)$.
\item[{$[4;1]$}] $f_{\rm adj}=s^2$, $D^4F^4$: $M_1=-s^3+3t^3-st^3-t^4$, $M_2=-s^3+s^3t-t^3+st^3$.
\item[{$[4;2]$}] $f_{\rm adj}=st$, $D^4F^4$: $M_1=-st(s-3t+st+t^2)$, $M_2=st(2st-s-t)$.
\item[{$[4;3]$}] $f_{\rm adj}=t^2$, $D^4F^4$: $M_1=-s^2t(s+t-2)$, $M_2=st(s^2+t^2-4)$.
\item[{$[4;4]$}] $f_{\rm alt}=s^2+t^2$, $D^4F^4$: $M_1=s^3-4s^2t-s^3t+6st^2-s^2t^2+t^3-st^3-t^4$, $M_2=s^3-20st+6s^2t+6st^2+t^3$.
\item[{$[4;5]$}] $f_{\rm alt}=st$, $D^4F^4$: $M_1=-st(s-3t+st+t^2)$, $M_2=st(3s+3t-8)$.
\item[{$[4;6]$}] $f_3$-type, $D^6F\phi(D\phi)^2$: $M_1=-(s-t)(s+t)(15s^2-31st+15t^2)$, $M_2=(s+t-4)(s+t)(15s^2-31st+15t^2)$.
\item[{$[5;1]$}] $f_{\rm adj}=s^3$, $D^6F^4$: $M_1=-15s^4+s^3t-st^3+45t^4-15st^4-15t^5$, $M_2=-15s^4+4s^2t-s^3t+15s^4t+4st^2-2s^2t^2-st^3-15t^4+15st^4$.
\item[{$[5;2]$}] $f_{\rm adj}=s^2t$, $D^6F^4$: $M_1=-st(2s^2-8t^2+3st^2+3t^3)$, $M_2=st(4s-4s^2+4t-2st+3s^2t-4t^2+3st^2)$.
\item[{$[5;3]$}] $f_{\rm adj}=st^2$, $D^6F^4$: $M_1=-s^2t^2(s+t-2)$, $M_2=s^2t^2(s+t-2)$.
\item[{$[5;4]$}] $f_{\rm adj}=t^3$, $D^6F^4$: $M_1=-st(-32s^2+15s^3+15s^2t+2t^2)$, $M_2=st(-52s-2s^2+15s^3-52t+26st-2t^2+15t^3)$.
\item[{$[5;5]$}] $f_{\rm alt}=s^3+t^3$, $D^6F^4$: $M_1=-(s+t)(-15s^3+44s^2t+15s^3t-44st^2-15t^3+15t^4)$, $M_2=(s+t)(15s^3-176st+44s^2t+44st^2+15t^3)$.
\item[{$[5;6]$}] $f_{\rm alt}=st(s+t)$, $D^6F^4$: $M_1=-st(s+t)(2s-8t+3st+3t^2)$, $M_2=4st(s+t)(2s+2t-5)$.
\item[{$[5;7]$}] $f_3$-type, $D^8F\phi(D\phi)^2$: $M_1=-(s-t)(42s^4-13s^3t-89s^2t^2-13st^3+42t^4)$, $M_2=(s+t-4)(42s^4-13s^3t-89s^2t^2-13st^3+42t^4)$.
\item[{$[5;8]$}] $f_3$-type, $D^8F\phi(D\phi)^2$: $M_1=st(s-t)(5s^2-11st+5t^2)$, $M_2=-st(s+t-4)(5s^2-11st+5t^2)$.
\item[{$[6;1]$}] $f_{\rm adj}=s^4$, $D^8F^4$: $M_1=-s^5+3t^5-st^5-t^6$, $M_2=-s^5+s^5t-t^5+st^5$.
\item[{$[6;2]$}] $f_{\rm adj}=s^3t$, $D^8F^4$: $M_1=-st(5s^3-6s^2t+6st^2-15t^3+5st^3+5t^4)$, $M_2=st(-5s^3+24st-6s^2t+5s^3t-6st^2-5t^3+5st^3)$.
\item[{$[6;3]$}] $f_{\rm adj}=s^2t^2$, $D^8F^4$: $M_1=-s^2t^3(s+t-2)$, $M_2=2s^2t^2(2-s-t+st)$.
\item[{$[6;4]$}] $f_{\rm adj}=st^3$, $D^8F^4$: $M_1=-s^2t^2(-12s+5s^2+2t+5st)$, $M_2=s^2t^2(-12-2s+5s^2-2t+5t^2)$.
\item[{$[6;5]$}] $f_{\rm adj}=t^4$, $D^8F^4$: $M_1=-st(-15s^3+5s^4+16s^2t+5s^3t-16st^2+5t^3)$, $M_2=st(-5s^3+5s^4-64st+16s^2t+16st^2-5t^3+5t^4)$.
\item[{$[6;6]$}] $f_{\rm alt}=s^4+t^4$, $D^8F^4$: $M_1=5s^5+5s^4t-5s^5t-44s^3t^2-5s^4t^2+44s^2t^3+5st^4+5t^5-5st^5-5t^6$, $M_2=5s^5+5s^4t-176s^2t^2+44s^3t^2+44s^2t^3+5st^4+5t^5$.
\item[{$[6;7]$}] $f_{\rm alt}=st(s^2+t^2)$, $D^8F^4$: $M_1=-st(-5s^3+14s^2t+5s^3t-24st^2+5s^2t^2-5t^3+5st^3+5t^4)$, $M_2=st(5s^3-76st+24s^2t+24st^2+5t^3)$.
\item[{$[6;8]$}] $f_{\rm alt}=s^2t^2$, $D^8F^4$: $M_1=-s^2t^3(s+t-2)$, $M_2=2s^2t^2(s+t-2)$.
\item[{$[6;9]$}] $f_3$-type, $D^{10}F\phi(D\phi)^2$: $M_1=-(s-t)(s+t)(21s^4-21s^3t-29s^2t^2-21st^3+21t^4)$, $M_2=(s+t-4)(s+t)(21s^4-21s^3t-29s^2t^2-21st^3+21t^4)$.
\end{itemize}}
\noindent

\subsection{The polynomials of $\langle\phi\phi MM\rangle$}

For $\langle\phi\phi MM\rangle$ we take $M^{\rm adj}_{\phi M,1}$, $M^{\rm adj}_{\phi M,2}$, $M^{\rm adj}_{\phi M,3}$ and $M^{\rm alt}_{\phi M,2}$ general and $M^{\rm alt}_{\phi M,1}$ symmetric under $t\leftrightarrow u$, of degree at most six.
Each supermultiplet contributes with the same OPE coefficient to both $\langle\phi\phi \phi \phi\rangle$ and $\langle\phi\phi MM\rangle$, so we can consider the supersymmetry constraints on the joint system of the two correlators.
The joint system has 36 solutions and projecting on $\langle\phi\phi \phi\phi\rangle$ we can identify for each $M^{[d;j]}_{\phi\phi}$ a partner $M^{[d;j]}_{\phi M}$.
Four polynomials of $\langle\phi\phi MM\rangle$, $M^{[4;7]}_{\phi M}$, $M^{[5;9]}_{\phi M}$, $M^{[6;10]}_{\phi M}$ and $M^{[6;11]}_{\phi M}$, have no partner.
They account for the vertices of type $F\phi(D\phi)^2$ that do not contribute to $\langle\phi\phi\phi\phi\rangle$: up to degree six, eight of the twelve such vertices of Table~\ref{tab:vertices} appear in $\langle\phi\phi\phi\phi\rangle$, and the other four only in $\langle\phi\phi MM\rangle$.
Up to degree three the partners are unique.
From degree four on we can add to a partner any polynomial without a partner of the same or lower degree.
We fix this freedom by removing monomials from $M^{\rm adj}_{\phi M,2}$, which vanishes in flat space.
In the order $(M^{\rm adj}_{\phi M,1},M^{\rm adj}_{\phi M,2},M^{\rm adj}_{\phi M,3};\,M^{\rm alt}_{\phi M,1},M^{\rm alt}_{\phi M,2})$, with $u=6-s-t$, the polynomials up to degree four are

{\footnotesize\raggedright\relpenalty=10000
\begin{itemize}\setlength{\itemsep}{1pt}
\item[{$[1;1]$}] $-3s+5$, $3(s+t-4)$, $-3(t-2)$; $-3s+5$, $3(s+t-4)$.
\item[{$[2;1]$}] $5st+5t^2-15s-30t+49$, $4(s+t-4)$, $-5s^2-5st+29s+6t-30$; $-2(5tu+9s-39)$, $-5st+7s+6t-6$.
\item[{$[2;2]$}] $5st+5t^2-15s-30t+49$, $4(s+t-4)$, $5s^2+5st-29s-14t+46$; $-4(3s-5)$, $5st+s+2t-26$.
\item[{$[2;3]$}] $-30s^2-35st-5t^2+141s+66t-149$, $2(15s^2+30st+15t^2-98s-98t+157)$, $2(10s^2-5st-15t^2-37s+48t+13)$; $30s^2+25tu-129s+19$, $-2(15s^2+5st-103s-36t+198)$.
\item[{$[3;1]$}] $35st^2+35t^3-30s^2-40st-235t^2+81s+381t-269$, $35s^2t-35st^2-45s^2-20st+10t^2+39s+164t-206$, $-35s^3-35s^2t+215s^2+50st+60t^2-294s-224t+316$; $35stu+15s^2-170tu-309s+994$, $-35st^2+60s^2+150st+70t^2-519s-388t+974$.
\item[{$[3;2]$}] $35s^2t+35st^2-45s^2-300st-30t^2+297s+252t-158$, $-35s^2t+35st^2+45s^2+20st-10t^2-7s-132t+78$, $-35s^2t-35st^2+25s^2+260st+10t^2-193s-148t+42$; $35stu+45s^2-70tu-333s+478$, $35s^2t+35st^2-45s^2-300st-70t^2+377s+484t-622$.
\item[{$[3;3]$}] $35s^2t+70st^2+35t^3-75s^2-340st-265t^2+378s+633t-427$, $32(s+t-4)$, $35s^3+70s^2t+35st^2-260s^2-330st-70t^2+603s+348t-382$; $2(45s^2-246s+296)$, $-35s^2t-15s^2+130st+218s-24t-568$.
\item[{$[3;4]$}] $-56s^3-84s^2t-91st^2-7t^3+330s^2+464st+95t^2-721s-249t+217$, $56s^3+133s^2t+91st^2+56t^3-435s^2-548st-410t^2+889s+1012t-882$, $42s^3+49s^2t+7st^2-56t^3-249s^2-290st+214t^2+579s-64t-102$; $-2(28s^3+7stu-276s^2-101tu+704s-143)$, $56s^3+49s^2t+91st^2+56t^3-687s^2-602st-518t^2+2851s+1888t-4266$.
\item[{$[3;5]$}] $-7s^3+63s^2t+7st^2-7t^3-27s^2-278st+25t^2+175s+227t-133$, $7s^3-63s^2t-7st^2+7t^3+27s^2+278st-25t^2-175s-227t+133$, $-7s^3-49s^2t+7st^2-7t^3+101s^2+186st+25t^2-289s-253t+283$; $-7s^3+84stu+132s^2-64tu-596s+272$, $7s^3+98s^2t+140st^2+56t^3-162s^2-896st-616t^2+1052s+2168t-2152$.
\item[{$[4;1]$}] $\tfrac{1}{5}(45s^3t+45s^2t^2+45st^3+45t^4-50s^3-420s^2t-195st^2-345t^3+255s^2+1075st+925t^2-349s-1875t+658)$, $-\tfrac{1}{5}(45s^2t^2+45st^3+45s^3-300s^2t-195st^2+35t^3+15s^2+915st-345t^2-29s+185t-707)$, $-\tfrac{1}{5}(45s^4+90s^3t+45s^2t^2-345s^3-540s^2t-150st^2-125t^3+895s^2+1180st+675t^2-1054s-1735t+913)$; $-\tfrac{1}{5}(90s^2tu-90t^2u^2-15s^3-555stu-75s^2+2000tu+1899s-7078)$, $-\tfrac{1}{5}(45s^3t+45s^2t^2+45st^3+110s^3-45s^2t+180st^2+160t^3-1560s^2-2315st-2040t^2+7586s+7880t-12672)$.
\item[{$[4;2]$}] $9s^2t^2+9st^3-3s^2t-60st^2-4t^3+6s^2+29st+20t^2-42s+52t+12$, $-31s^2t-5st^2+27s^2+118st+4t^2-65s-96t+12$, $-9s^3t-9s^2t^2-s^3+47s^2t+31st^2+14s^2-66st-20t^2-37s+36$; $-18t^2u^2+stu-9s^2+208tu+183s-894$, $9s^2t^2+9st^3+35s^2t+12st^2+32t^3-24s^2-391st-360t^2+322s+1288t-1040$.
\item[{$[4;3]$}] $\tfrac{2}{5}(5s^3-60s^2t-25st^2+220st+10t^2+37s-100t-174)$, $\tfrac{1}{5}(45s^2t^2+45st^3-10s^3-50s^2t-275st^2-20t^3+165s^2+295st+100t^2-609s-20t+468)$, $\tfrac{1}{5}(45s^3t-45st^3-5s^3-170s^2t+125st^2+20t^3-90s^2+65st+20t^2+311s-180t-52)$; $\tfrac{2}{5}(45t^2u^2+5s^3+5stu-600tu-563s+2771)$, $-\tfrac{1}{5}(45s^2t^2+45st^3+10s^3+160s^2t+115st^2+230t^3-165s^2-1985st-2330t^2+1689s+7490t-5998)$.
\item[{$[4;4]$}] $9s^3t+9s^2t^2+9st^3+9t^4+6s^3-234s^2t-63st^2-55t^3+105s^2+859st+139t^2-405s-869t+328$, $-25s^3+176s^2t-2st^2-25t^3-24s^2-680st+139t^2+234s+413t-31$, $9s^4+9s^3t+9s^2t^2+9st^3-64s^3+92s^2t-69st^2+7t^3+23s^2-445st-33t^2+281s+693t-427$; $-7s^3-175stu-63s^2+168tu+643s-200$, $9s^3t+18s^2t^2+18st^3-12s^3-351s^2t-487st^2-134t^3+357s^2+2656st+1490t^2-2491s-5306t+4734$.
\item[{$[4;5]$}] $9s^2t^2+9st^3-3s^2t-60st^2-4t^3+6s^2+29st+20t^2-42s+52t+12$, $-31s^2t-5st^2+27s^2+118st+4t^2-65s-96t+12$, $9s^3t+9s^2t^2+s^3-73s^2t-21st^2-12s^2+150st+12t^2+71s-96t-92$; $-7stu-3s^2-12tu-9s+140$, $-9s^2t^2-9st^3+27s^2t+86st^2+4t^3-30s^2-229st-52t^2+232s+164t-196$.
\item[{$[4;6]$}] $-\tfrac{1}{5}(675s^4-1395s^2t^2-45st^3+675t^4-2690s^3-13020s^2t+5245st^2-2980t^3+12975s^2+53845st-1070t^2-29821s-54340t+14547)$, $\tfrac{1}{5}(675s^4-1395s^2t^2-45st^3+675t^4-2690s^3-13020s^2t+5245st^2-2980t^3+12975s^2+53845st-1070t^2-29821s-54340t+14547)$, $-\tfrac{1}{5}(675s^4-90s^3t-1485s^2t^2-45st^3+675t^4-6320s^3+17100s^2t+1885st^2-2980t^3+7825s^2-55555st+6010t^2+2491s+44700t-437)$; $\tfrac{1}{5}(675s^4-2700s^2tu-10810s^3+23030stu+70170s^2-19400tu-191534s+109768)$, $-\tfrac{1}{5}(675s^4+4050s^3t+8190s^2t^2+5490st^3-13660s^3-76170s^2t-96840st^2-19520t^3+124500s^2+446290st+212160t^2-530324s-737360t+758608)$.
\item[{$[4;7]$}] $-\tfrac{1}{24}(s-2)\,q$, $\tfrac{1}{24}(s-2)\,q$, $\tfrac{1}{24}(s-2)\,q$; $\tfrac{1}{24}(s-2)(15stu+5s^2-20tu-35s-12)$, $\tfrac{1}{24}(s-2)\,q$, with $q=15s^2t+15st^2-5s^2-110st-20t^2+35s+120t+12$.
\end{itemize}}
\noindent
We give all the polynomials for both correlators in the ancillary file.
In this basis the condition that the contact terms of the two correlators come from the same interactions is $\alpha^{(k)}_{\phi M,[d;j]}=\alpha^{(k)}_{\phi\phi,[d;j]}$ on the polynomials with partners, while the four remaining coefficients are free.
Section~\ref{sec:lowE} shows that our amplitudes satisfy this condition for every coefficient determined from the mixed correlator.
The four polynomials without a partner have $\alpha^{(0)}_{\phi M}=0$, and from the bootstrap we find the coefficients in Table~\ref{tab:wilson}.

\begin{table}[tp]
\centering
\footnotesize
\renewcommand{\arraystretch}{1.2}
\setlength{\tabcolsep}{4pt}
\resizebox{\textwidth}{!}{%
\begin{tabular}{llllll}
\toprule
$[d;j]$ & vertex & $\alpha^{(0)}$ & $\alpha^{(1)}$ & $\alpha^{(2)}$ & $\alpha^{(3)}$\\ \midrule
$[1;1]$ & $F\phi(D\phi)^2$ & $0$ & $-\pi^2$ & $51\zeta_3$ & $-\tfrac{173+4x}{17}\pi^4$\\
$[2;1]$ & $F^4$, adj. & $\tfrac{1}{4}\pi^2$ & $-\tfrac{243}{8}\zeta_3$ & $\big(\tfrac{32495}{3264}+\tfrac{x}{17}\big)\pi^4$ & --\\
$[2;2]$ & $F^4$, alt. & $\tfrac{1}{4}\pi^2$ & $-\tfrac{105}{8}\zeta_3$ & $\big(\tfrac{34771}{16320}+\tfrac{x}{17}\big)\pi^4$ & --\\
$[2;3]$ & $D^2F\phi(D\phi)^2$ & $0$ & $-\tfrac{9}{4}\zeta_3$ & $-\tfrac{101}{480}\pi^4$ & \begin{tabular}[t]{@{}l@{}}$\tfrac{551}{4}\pi^2\zeta_3$\\$+\big(\tfrac{1208739}{1088}-\tfrac{621}{34}x\big)\zeta_5$\end{tabular}\\
$[3;1]$ & $D^2F^4$, adj.\ $s$ & $\tfrac{3}{2}\zeta_3$ & $-\tfrac{241}{320}\pi^4$ & \begin{tabular}[t]{@{}l@{}}$\tfrac{289}{2}\pi^2\zeta_3$\\$+\big(\tfrac{632283}{272}+\tfrac{207}{17}x\big)\zeta_5$\end{tabular} & --\\
$[3;2]$ & $D^2F^4$, adj.\ $t$ & $\tfrac{3}{2}\zeta_3$ & $-\tfrac{83}{320}\pi^4$ & \begin{tabular}[t]{@{}l@{}}$-\tfrac{113}{8}\pi^2\zeta_3$\\$+\big(\tfrac{288579}{544}+\tfrac{207}{17}x\big)\zeta_5$\end{tabular} & --\\
$[3;3]$ & $D^2F^4$, alt.\ $s+t$ & $\tfrac{3}{2}\zeta_3$ & $-\tfrac{343}{960}\pi^4$ & \begin{tabular}[t]{@{}l@{}}$\tfrac{53}{4}\pi^2\zeta_3$\\$+\big(\tfrac{549087}{544}+\tfrac{207}{17}x\big)\zeta_5$\end{tabular} & --\\
$[3;4]$ & $D^4F\phi(D\phi)^2$ & $0$ & $-\tfrac{5}{224}\pi^4$ & $-10\pi^2\zeta_3-\tfrac{10905}{16}\zeta_5$ & \begin{tabular}[t]{@{}l@{}}$\big(\tfrac{147257}{1632}-\tfrac{275}{29988}x\big)\pi^6$\\$+\big(\tfrac{2843325}{272}-\tfrac{1125}{119}x\big)\zeta_3^2$\end{tabular}\\
$[3;5]$ & $D^4F\phi(D\phi)^2$ & $0$ & $\tfrac{155}{84}\pi^4$ & $-\tfrac{795}{4}\pi^2\zeta_3-\tfrac{24285}{4}\zeta_5$ & \begin{tabular}[t]{@{}l@{}}$\big(\tfrac{15622621}{29376}+\tfrac{53660}{22491}x\big)\pi^6$\\$+\big(\tfrac{18986775}{544}-\tfrac{12000}{119}x\big)\zeta_3^2$\end{tabular}\\
$[4;1]$ & $D^4F^4$, adj.\ $s^2$ & $\tfrac{7}{12}\pi^4$ & $-\tfrac{665}{8}\pi^2\zeta_3-\tfrac{16275}{4}\zeta_5$ & \begin{tabular}[t]{@{}l@{}}$\big(\tfrac{29922667}{58752}+\tfrac{743}{918}x\big)\pi^6$\\$+\big(\tfrac{6292965}{136}-\tfrac{1050}{17}x\big)\zeta_3^2$\end{tabular} & --\\
$[4;2]$ & $D^4F^4$, adj.\ $st$ & $\tfrac{7}{48}\pi^4$ & $\tfrac{315}{2}\pi^2\zeta_3-1575\zeta_5$ & \begin{tabular}[t]{@{}l@{}}$\big(-\tfrac{193441}{864}+\tfrac{17}{27}x\big)\pi^6$\\$+\big(\tfrac{1875195}{544}-\tfrac{4200}{17}x\big)\zeta_3^2$\end{tabular} & --\\
$[4;3]$ & $D^4F^4$, adj.\ $t^2$ & $\tfrac{7}{12}\pi^4$ & $-\tfrac{315}{2}\pi^2\zeta_3+\tfrac{315}{2}\zeta_5$ & \begin{tabular}[t]{@{}l@{}}$\big(-\tfrac{467957}{3672}+\tfrac{743}{918}x\big)\pi^6$\\$+\big(\tfrac{3859065}{272}-\tfrac{1050}{17}x\big)\zeta_3^2$\end{tabular} & --\\
$[4;4]$ & $D^4F^4$, alt.\ $s^2+t^2$ & $\tfrac{7}{12}\pi^4$ & $-\tfrac{665}{8}\pi^2\zeta_3-\tfrac{1995}{2}\zeta_5$ & \begin{tabular}[t]{@{}l@{}}$\big(-\tfrac{3705509}{58752}+\tfrac{743}{918}x\big)\pi^6$\\$+\big(\tfrac{447825}{544}-\tfrac{1050}{17}x\big)\zeta_3^2$\end{tabular} & --\\
$[4;5]$ & $D^4F^4$, alt.\ $st$ & $\tfrac{7}{48}\pi^4$ & $\tfrac{2065}{4}\pi^2\zeta_3-\tfrac{14595}{2}\zeta_5$ & \begin{tabular}[t]{@{}l@{}}$\big(\tfrac{1121005}{1728}+\tfrac{17}{27}x\big)\pi^6$\\$-\big(\tfrac{1587285}{272}+\tfrac{4200}{17}x\big)\zeta_3^2$\end{tabular} & --\\
$[4;6]$ & $D^6F\phi(D\phi)^2$ & $0$ & $\tfrac{273}{2}\zeta_5$ & $-\tfrac{7519}{360}\pi^6-\tfrac{2751}{2}\zeta_3^2$ & --\\
$[4;7]$ & $\langle\phi\phi MM\rangle$ only & $0$ & $2835\pi^2\zeta_3-58590\zeta_5$ & $\tfrac{112717}{16}\pi^6-\tfrac{3462291}{2}\zeta_3^2$ & --\\
$[5;1]$ & $D^6F^4$, adj.\ $s^3$ & $\tfrac{63}{2}\zeta_5$ & $-\tfrac{53}{10}\pi^6-\tfrac{1197}{4}\zeta_3^2$ & -- & --\\
$[5;2]$ & $D^6F^4$, adj.\ $s^2t$ & $-\tfrac{105}{4}\pi^2\zeta_3+315\zeta_5$ & $-\tfrac{1361}{2016}\pi^6+\tfrac{1635}{2}\zeta_3^2$ & -- & --\\
$[5;3]$ & $D^6F^4$, adj.\ $st^2$ & $-\tfrac{315}{4}\pi^2\zeta_3+945\zeta_5$ & $\tfrac{16241}{672}\pi^6-\tfrac{21015}{4}\zeta_3^2$ & -- & --\\
$[5;4]$ & $D^6F^4$, adj.\ $t^3$ & $\tfrac{63}{2}\zeta_5$ & $-\tfrac{6193}{5040}\pi^6-813\zeta_3^2$ & -- & --\\
$[5;5]$ & $D^6F^4$, alt.\ $s^3+t^3$ & $\tfrac{63}{2}\zeta_5$ & $-\tfrac{47}{30}\pi^6-\tfrac{1197}{4}\zeta_3^2$ & -- & --\\
$[5;6]$ & $D^6F^4$, alt.\ $st(s+t)$ & $-\tfrac{105}{4}\pi^2\zeta_3+315\zeta_5$ & $-\tfrac{33419}{2016}\pi^6+\tfrac{27795}{4}\zeta_3^2$ & -- & --\\
$[5;7]$ & $D^8F\phi(D\phi)^2$ & $0$ & $\tfrac{16}{21}\pi^6$ & -- & --\\
$[5;8]$ & $D^8F\phi(D\phi)^2$ & $0$ & $-\tfrac{3431}{1680}\pi^6+396\zeta_3^2$ & -- & --\\
$[5;9]$ & $\langle\phi \phi MM\rangle$ only & $0$ & $\frac{3201}8\pi^6-\frac{343035}4\zeta_3^2$ & -- & --\\
$[6;1]$ & $D^8F^4$, adj.\ $s^4$ & $\tfrac{11}{2}\pi^6$ & -- & -- & --\\
$[6;2]$ & $D^8F^4$, adj.\ $s^3t$ & $\tfrac{33}{40}\pi^6-\tfrac{2079}{4}\zeta_3^2$ & -- & -- & --\\
$[6;3]$ & $D^8F^4$, adj.\ $s^2t^2$ & $\tfrac{253}{32}\pi^6-\tfrac{10395}{2}\zeta_3^2$ & -- & -- & --\\
$[6;4]$ & $D^8F^4$, adj.\ $st^3$ & $\tfrac{33}{40}\pi^6-\tfrac{2079}{4}\zeta_3^2$ & -- & -- & --\\
$[6;5]$ & $D^8F^4$, adj.\ $t^4$ & $\tfrac{11}{10}\pi^6$ & -- & -- & --\\
$[6;6]$ & $D^8F^4$, alt.\ $s^4+t^4$ & $\tfrac{11}{10}\pi^6$ & -- & -- & --\\
$[6;7]$ & $D^8F^4$, alt.\ $st(s^2+t^2)$ & $\tfrac{33}{40}\pi^6-\tfrac{2079}{4}\zeta_3^2$ & -- & -- & --\\
$[6;8]$ & $D^8F^4$, alt.\ $s^2t^2$ & $\tfrac{253}{32}\pi^6-\tfrac{10395}{2}\zeta_3^2$ & -- & -- & --\\
$[6;9]$ & $D^{10}F\phi(D\phi)^2$ & $0$ & -- & -- & --\\
\bottomrule
\end{tabular}}
\caption{Coefficients of the polynomial Mellin amplitudes in the expansion~\eqref{Mexp}. For all the polynomials with a partner we find $\alpha_{\phi M}=\alpha_{\phi \phi}$ as expected from supersymmetry.}
\label{tab:wilson}
\end{table}
\newpage

\section{OPE data}
\label{app:data}

In this appendix we collect the OPE data on the first three Regge trajectories, $\ell=\delta-1,\delta-3,\delta-5$ for $A$ and $D$, $\ell=\delta-\frac12,\delta-\frac52,\delta-\frac92$ for $B$ and $\ell=\delta-\frac32,\delta-\frac72,\delta-\frac{11}2$ for $C$.
When several operators share the same family, level and spin, the amplitude only sees sums over them, which we denote by angle brackets.
On the leading trajectories we assume a single operator at each level (Section~\ref{sec:second}), so that there, for instance, $\langle f^{(0)}(\hat\tau^{(2)})^2\rangle=f^{(0)}(\hat\tau^{(2)})^2$.
The data of orders $\nu^0$ and $\nu^{-1/2}$ are fixed by $\langle\phi\phi\phi\phi\rangle$ on every trajectory.
At order $\nu^{-1}$, the mixed system fixes $\langle f^{(4)}\rangle$, $\langle f^{(0)}(\hat\tau^{(2)})^2\rangle$ and the sum $\langle f^{(0)}\hat\tau^{(4)}\rangle+\langle f^{(2)}\hat\tau^{(2)}\rangle$ on every trajectory, and the two terms of the sum separately only on the leading ones.
The coefficients $f^{(1)}$ and $f^{(3)}$ follow from~\eqref{tau1f1} and~\eqref{f3rel}, with $c_A=\frac98$, $c_D=-\frac{11}8$ and the $p_A$, $p_D$ of Section~\ref{sec:ope}.
With the relations for $f^{(5)}$ in the ancillary file, the data on the leading trajectories are complete through order $\nu^{-5/4}$, except the split $f^{(5)}_A-3f^{(5)}_D$, which the next order fixes.

\subsection{\texorpdfstring{$\langle f^{(0)}\rangle$}{<f(0)>}}

Let us introduce the functions
\es{rkernels}{
r^{AD}_j(\delta)&=\frac{\delta^{\delta+1-2j}}{4^{\delta+1}(\tfrac12)_{\delta-1}}\ec\qquad
r^{B}_j(\delta)=\frac{\delta^{\delta+1-2j}}{4^{\delta}(\tfrac52-j)_{\delta-1}(2\delta+5-4j)}\ec\\
r^{C}_j(\delta)&=\frac{\delta^{\delta+1-2j}}{4^{\delta}(\tfrac52-j)_{\delta-1}(2\delta+1-4j)}\ec
}
and the cubic $Q(\delta)=5\delta^3+38\delta^2+127\delta+70$.
On the first three trajectories the leading OPE coefficients are
\es{f0data}{
f^{(0)}_{A,\ell=\delta-1}&=-\frac{3r^{AD}_1}{\delta}\ec&
\langle f^{(0)}\rangle_{A,\ell=\delta-3}&=-\frac{(\delta+3)(2\delta-5)}{2}r^{AD}_2\ec\\
f^{(0)}_{B,\ell=\delta-\frac12}&=-3(\delta+1)r^{B}_1\ec&
\langle f^{(0)}\rangle_{B,\ell=\delta-\frac52}&=-\frac{(\delta-2)(\delta-1)(\delta+3)}{2}r^{B}_2\ec\\
f^{(0)}_{C,\ell=\delta-\frac32}&=-(\delta-1)r^{C}_1\ec&
\langle f^{(0)}\rangle_{C,\ell=\delta-\frac72}&=-\frac{(\delta-3)(\delta-2)(\delta+3)}{6}r^{C}_2\ec\\
\langle f^{(0)}\rangle_{A,\ell=\delta-5}&=-\frac{(2\delta-9)(2\delta-3)Q(\delta)}{120}r^{AD}_3\ec&
\langle f^{(0)}\rangle_{B,\ell=\delta-\frac92}&=\frac{(\delta-3)(\delta-4)Q(\delta)}{120}r^{B}_3\ec\\
\langle f^{(0)}\rangle_{C,\ell=\delta-\frac{11}2}&=\frac{(\delta-5)(\delta-4)Q(\delta)}{360}r^{C}_3\ec
}
with $\langle f^{(0)}\rangle_D=\frac13\langle f^{(0)}\rangle_A$ on every trajectory.
The same cubic $Q(\delta)$ appears in all three families on the third trajectory.

\subsection{\texorpdfstring{$\langle f^{(0)}\hat\tau^{(2)}\rangle$}{<f(0) tau(2)>}}

The ratio $\langle f^{(0)}\hat\tau^{(2)}\rangle/\langle f^{(0)}\rangle$ is the average of $\hat\tau^{(2)}$ over the degenerate operators, weighted by $f^{(0)}$, and on the first three trajectories it is
\es{q2data1}{
\frac{\langle f^{(0)}\hat\tau^{(2)}\rangle_{A,\ell=\delta-1}}{f^{(0)}_{A,\ell=\delta-1}}={}&\frac{3\delta(\delta-1)}{4}\ec\\
\frac{\langle f^{(0)}\hat\tau^{(2)}\rangle_{B,\ell=\delta-\frac12}}{f^{(0)}_{B,\ell=\delta-\frac12}}={}&\frac{6\delta^2-4\delta+1}{8}\ec\\
\frac{\langle f^{(0)}\hat\tau^{(2)}\rangle_{C,\ell=\delta-\frac32}}{f^{(0)}_{C,\ell=\delta-\frac32}}={}&\frac{6\delta^2-8\delta+3}{8}\ec
}
\es{q2data2}{
\frac{\langle f^{(0)}\hat\tau^{(2)}\rangle_{A,\ell=\delta-3}}{\langle f^{(0)}\rangle_{A,\ell=\delta-3}}={}&\frac{9\delta^3+22\delta^2-45\delta+18}{12(\delta+3)}\ec\\
\frac{\langle f^{(0)}\hat\tau^{(2)}\rangle_{B,\ell=\delta-\frac52}}{\langle f^{(0)}\rangle_{B,\ell=\delta-\frac52}}={}&\frac{18\delta^3+50\delta^2-81\delta+9}{24(\delta+3)}\ec\\
\frac{\langle f^{(0)}\hat\tau^{(2)}\rangle_{C,\ell=\delta-\frac72}}{\langle f^{(0)}\rangle_{C,\ell=\delta-\frac72}}={}&\frac{18\delta^3+38\delta^2-87\delta+99}{24(\delta+3)}\ec
}
and
\es{q2data3}{
\frac{\langle f^{(0)}\hat\tau^{(2)}\rangle_{A,\ell=\delta-5}}{\langle f^{(0)}\rangle_{A,\ell=\delta-5}}={}&\frac{p^{(q)}_{A,3}(\delta)}{60Q(\delta)}\ec\\
\frac{\langle f^{(0)}\hat\tau^{(2)}\rangle_{B,\ell=\delta-\frac92}}{\langle f^{(0)}\rangle_{B,\ell=\delta-\frac92}}={}&\frac{p^{(q)}_{B,3}(\delta)}{120Q(\delta)}\ec\\
\frac{\langle f^{(0)}\hat\tau^{(2)}\rangle_{C,\ell=\delta-\frac{11}2}}{\langle f^{(0)}\rangle_{C,\ell=\delta-\frac{11}2}}={}&\frac{p^{(q)}_{C,3}(\delta)}{120Q(\delta)}\ec
}
where
\es{q2data3aux}{
p^{(q)}_{A,3}(\delta)={}&225\delta^5+1685\delta^4+3761\delta^3-5981\delta^2+5470\delta-4200\ec\\
p^{(q)}_{B,3}(\delta)={}&450\delta^5+3520\delta^4+8137\delta^3-12142\delta^2-295\delta-15750\ec\\
p^{(q)}_{C,3}(\delta)={}&450\delta^5+3220\delta^4+7207\delta^3-9502\delta^2+29795\delta+3150\ed
}
For $A$ and $D$ the first-order match fixes only $\langle f^{(0)}_A\hat\tau^{(2)}_A\rangle+3\langle f^{(0)}_D\hat\tau^{(2)}_D\rangle$, since these data multiply the leading terms of the superblocks, which satisfy $\cG^D=3\cG^A$.
The second-order match of $\langle\phi\phi\phi\phi\rangle$ also fixes $\langle f^{(0)}_A\hat\tau^{(2)}_A\rangle = 3\langle f^{(0)}_D\hat\tau^{(2)}_D\rangle$, without assuming non-degeneracy.

\subsection{\texorpdfstring{$\langle f^{(2)}\rangle$}{<f(2)>}}

On the first three trajectories
\es{f2data1}{
\frac{\langle f^{(2)}\rangle_{A,\ell=\delta-1}}{f^{(0)}_{A,\ell=\delta-1}}={}&-\frac{224\delta^3-240\delta^2+400\delta-435}{384}+\delta^3\zeta_3\ec\\
\frac{\langle f^{(2)}\rangle_{D,\ell=\delta-1}}{f^{(0)}_{D,\ell=\delta-1}}={}&-\frac{224\delta^3-240\delta^2+400\delta-219}{384}+\delta^3\zeta_3\ec\\
\frac{\langle f^{(2)}\rangle_{B,\ell=\delta-\frac12}}{f^{(0)}_{B,\ell=\delta-\frac12}}={}&-\frac{224\delta^3-240\delta^2-224\delta-435}{384}+\delta^3\zeta_3\ec\\
\frac{\langle f^{(2)}\rangle_{C,\ell=\delta-\frac32}}{f^{(0)}_{C,\ell=\delta-\frac32}}={}&-\frac{224\delta^3-240\delta^2+256\delta+93}{384}+\delta^3\zeta_3\ec
}
\es{f2data2}{
\frac{\langle f^{(2)}\rangle_{A,\ell=\delta-3}}{\langle f^{(0)}\rangle_{A,\ell=\delta-3}}={}&-\frac{p^{(2)}_{A,2}(\delta)}{1152(\delta+3)}+\delta^3\zeta_3\ec\\
\frac{\langle f^{(2)}\rangle_{D,\ell=\delta-3}}{\langle f^{(0)}\rangle_{D,\ell=\delta-3}}={}&-\frac{p^{(2)}_{D,2}(\delta)}{1152(\delta+3)}+\delta^3\zeta_3\ec\\
\frac{\langle f^{(2)}\rangle_{B,\ell=\delta-\frac52}}{\langle f^{(0)}\rangle_{B,\ell=\delta-\frac52}}={}&-\frac{p^{(2)}_{B,2}(\delta)}{1152(\delta+3)}+\delta^3\zeta_3\ec\\
\frac{\langle f^{(2)}\rangle_{C,\ell=\delta-\frac72}}{\langle f^{(0)}\rangle_{C,\ell=\delta-\frac72}}={}&-\frac{p^{(2)}_{C,2}(\delta)}{1152(\delta+3)}+\delta^3\zeta_3\ec
}
where
\es{f2data2aux}{
p^{(2)}_{A,2}(\delta)={}&672\delta^4+5200\delta^3-5664\delta^2+5751\delta-11691\ec\\
p^{(2)}_{D,2}(\delta)={}&672\delta^4+5200\delta^3-5664\delta^2+6399\delta-9747\ec\\
p^{(2)}_{B,2}(\delta)={}&672\delta^4+5200\delta^3-7536\delta^2+3879\delta-459\ec\\
p^{(2)}_{C,2}(\delta)={}&672\delta^4+5200\delta^3-6096\delta^2+6903\delta-4347\ec
}
and
\es{f2data3}{
\frac{\langle f^{(2)}\rangle_{A,\ell=\delta-5}}{\langle f^{(0)}\rangle_{A,\ell=\delta-5}}={}&-\frac{p^{(2)}_{A,3}(\delta)}{28800Q(\delta)}+\delta^3\zeta_3\ec\\
\frac{\langle f^{(2)}\rangle_{D,\ell=\delta-5}}{\langle f^{(0)}\rangle_{D,\ell=\delta-5}}={}&-\frac{p^{(2)}_{D,3}(\delta)}{28800Q(\delta)}+\delta^3\zeta_3\ec\\
\frac{\langle f^{(2)}\rangle_{B,\ell=\delta-\frac92}}{\langle f^{(0)}\rangle_{B,\ell=\delta-\frac92}}={}&-\frac{p^{(2)}_{B,3}(\delta)}{28800Q(\delta)}+\delta^3\zeta_3\ec\\
\frac{\langle f^{(2)}\rangle_{C,\ell=\delta-\frac{11}2}}{\langle f^{(0)}\rangle_{C,\ell=\delta-\frac{11}2}}={}&-\frac{p^{(2)}_{C,3}(\delta)}{28800Q(\delta)}+\delta^3\zeta_3\ec
}
where
\es{f2data3aux}{
p^{(2)}_{A,3}(\delta)={}&84000\delta^6+1524400\delta^5+3121072\delta^4-1291717\delta^3+938090\delta^2\\
&\quad-30368175\delta-65787750\ec\\
p^{(2)}_{D,3}(\delta)={}&84000\delta^6+1524400\delta^5+3121072\delta^4-1210717\delta^3+1553690\delta^2\\
&\quad-28310775\delta-64653750\ec\\
p^{(2)}_{B,3}(\delta)={}&84000\delta^6+1524400\delta^5+2887072\delta^4-2134117\delta^3+2108090\delta^2\\
&\quad-9869775\delta-52683750\ec\\
p^{(2)}_{C,3}(\delta)={}&84000\delta^6+1524400\delta^5+3067072\delta^4-1288117\delta^3+2712890\delta^2\\
&\quad-20608575\delta-59991750\ed
}
For $A$ and $D$ the first-order match fixes only $\langle f^{(2)}\rangle_A+3\langle f^{(2)}\rangle_D$.
Requiring the order $\nu^{-5/4}$ of the amplitude to vanish fixes $\langle f^{(2)}\rangle_A-3\langle f^{(2)}\rangle_D=\frac9{16}f^{(0)}_A$ on every trajectory.

\subsection{\texorpdfstring{$\langle f^{(4)}\rangle$}{<f(4)>}}

On the first three trajectories
\es{f4data1}{
\frac{\langle f^{(4)}\rangle_{A,\ell=\delta-1}}{f^{(0)}_{A,\ell=\delta-1}}={}&\frac{\delta^6}{2}\zeta_3^2-\frac{3\delta^5}{2}\zeta_5+\frac{p^{(4)}_{A,1}(\delta)}{25067520}-\frac{\delta^3(3808\delta^3+5712\delta^2+18896\delta+19917)}{6528}\zeta_3\\
&\quad+\frac{\delta^2(52\delta^2-71\delta+11)}{34}\,x-\frac{\delta^3(144\delta+41)}{17}\zeta_3\,x\ec\\
\frac{\langle f^{(4)}\rangle_{D,\ell=\delta-1}}{f^{(0)}_{D,\ell=\delta-1}}={}&\frac{\delta^6}{2}\zeta_3^2-\frac{3\delta^5}{2}\zeta_5+\frac{p^{(4)}_{D,1}(\delta)}{25067520}-\frac{\delta^3(3808\delta^3+5712\delta^2+18896\delta+23589)}{6528}\zeta_3\\
&\quad+\frac{\delta^2(52\delta^2-71\delta+11)}{34}\,x-\frac{\delta^3(144\delta+41)}{17}\zeta_3\,x\ec\\
\frac{\langle f^{(4)}\rangle_{B,\ell=\delta-\frac12}}{f^{(0)}_{B,\ell=\delta-\frac12}}={}&\frac{\delta^6}{2}\zeta_3^2-\frac{3\delta^5}{2}\zeta_5+\frac{p^{(4)}_{B,1}(\delta)}{25067520}-\frac{\delta^3(3808\delta^3+5712\delta^2+11552\delta+9309)}{6528}\zeta_3\\
&\quad+\frac{\delta^2(52\delta^2-71\delta+11)}{34}\,x-\frac{\delta^3(144\delta+41)}{17}\zeta_3\,x\ec\\
\frac{\langle f^{(4)}\rangle_{C,\ell=\delta-\frac32}}{f^{(0)}_{C,\ell=\delta-\frac32}}={}&\frac{\delta^6}{2}\zeta_3^2-\frac{3\delta^5}{2}\zeta_5+\frac{p^{(4)}_{C,1}(\delta)}{25067520}-\frac{\delta^3(3808\delta^3+5712\delta^2+13184\delta+21549)}{6528}\zeta_3\\
&\quad+\frac{\delta^2(52\delta^2-71\delta+11)}{34}\,x-\frac{\delta^3(144\delta+41)}{17}\zeta_3\,x\ec
}
where
\es{f4data1aux}{
p^{(4)}_{A,1}(\delta)={}&4264960\delta^6+32222208\delta^5-52171520\delta^4+5929920\delta^3\\
&\quad+23036320\delta^2-46102368\delta+28258335\ec\\
p^{(4)}_{D,1}(\delta)={}&4264960\delta^6+32222208\delta^5-52171520\delta^4+14155200\delta^3\\
&\quad-30428000\delta^2+13237152\delta+3839535\ec\\
p^{(4)}_{B,1}(\delta)={}&4264960\delta^6+32222208\delta^5-68622080\delta^4-3339840\delta^3\\
&\quad+82375840\delta^2+141993792\delta+56043135\ec\\
p^{(4)}_{C,1}(\delta)={}&4264960\delta^6+32222208\delta^5-64966400\delta^4+1360320\delta^3\\
&\quad+11742880\delta^2-15118848\delta+644895\ec
}
\es{f4data2}{
\frac{\langle f^{(4)}\rangle_{A,\ell=\delta-3}}{\langle f^{(0)}\rangle_{A,\ell=\delta-3}}={}&\frac{\delta^6}{2}\zeta_3^2-\frac{3\delta^5}{2}\zeta_5+\frac{p^{(4)}_{A,2}(\delta)}{75202560(\delta+3)}-\frac{\delta^3\,z^{(4)}_{A,2}(\delta)}{19584(\delta+3)}\zeta_3+\frac{v^{(4)}_{2}(\delta)}{306(\delta+3)}\,x\\
&\quad-\frac{\delta^3(144\delta^2+1049\delta-741)}{17(\delta+3)}\zeta_3\,x\ec\\
\frac{\langle f^{(4)}\rangle_{D,\ell=\delta-3}}{\langle f^{(0)}\rangle_{D,\ell=\delta-3}}={}&\frac{\delta^6}{2}\zeta_3^2-\frac{3\delta^5}{2}\zeta_5+\frac{p^{(4)}_{D,2}(\delta)}{75202560(\delta+3)}-\frac{\delta^3\,z^{(4)}_{D,2}(\delta)}{19584(\delta+3)}\zeta_3+\frac{v^{(4)}_{2}(\delta)}{306(\delta+3)}\,x\\
&\quad-\frac{\delta^3(144\delta^2+1049\delta-741)}{17(\delta+3)}\zeta_3\,x\ec\\
\frac{\langle f^{(4)}\rangle_{B,\ell=\delta-\frac52}}{\langle f^{(0)}\rangle_{B,\ell=\delta-\frac52}}={}&\frac{\delta^6}{2}\zeta_3^2-\frac{3\delta^5}{2}\zeta_5+\frac{p^{(4)}_{B,2}(\delta)}{75202560(\delta+3)}-\frac{\delta^3\,z^{(4)}_{B,2}(\delta)}{19584(\delta+3)}\zeta_3+\frac{v^{(4)}_{2}(\delta)}{306(\delta+3)}\,x\\
&\quad-\frac{\delta^3(144\delta^2+1049\delta-741)}{17(\delta+3)}\zeta_3\,x\ec\\
\frac{\langle f^{(4)}\rangle_{C,\ell=\delta-\frac72}}{\langle f^{(0)}\rangle_{C,\ell=\delta-\frac72}}={}&\frac{\delta^6}{2}\zeta_3^2-\frac{3\delta^5}{2}\zeta_5+\frac{p^{(4)}_{C,2}(\delta)}{75202560(\delta+3)}-\frac{\delta^3\,z^{(4)}_{C,2}(\delta)}{19584(\delta+3)}\zeta_3+\frac{v^{(4)}_{2}(\delta)}{306(\delta+3)}\,x\\
&\quad-\frac{\delta^3(144\delta^2+1049\delta-741)}{17(\delta+3)}\zeta_3\,x\ec
}
where
\es{f4data2aux}{
p^{(4)}_{A,2}(\delta)={}&12794880\delta^7+283715584\delta^6+968372992\delta^5-713575360\delta^4\\
&\quad-1747611360\delta^3-120158784\delta^2-2132934147\delta+2987874135\ec\\
p^{(4)}_{D,2}(\delta)={}&12794880\delta^7+283715584\delta^6+968372992\delta^5-688899520\delta^4\\
&\quad-1690621920\delta^3+221777856\delta^2-487694547\delta-943846425\ec\\
p^{(4)}_{B,2}(\delta)={}&12794880\delta^7+283715584\delta^6+919021312\delta^5-1077446080\delta^4\\
&\quad-1472847840\delta^3-697421664\delta^2+1232967933\delta-643660425\ec\\
p^{(4)}_{C,2}(\delta)={}&12794880\delta^7+283715584\delta^6+929988352\delta^5-988665280\delta^4\\
&\quad-932721120\delta^3-33801504\delta^2-903915747\delta+336837015\ec\\
z^{(4)}_{A,2}(\delta)={}&11424\delta^4+117776\delta^3+41184\delta^2+492471\delta-288171\ec\\
z^{(4)}_{D,2}(\delta)={}&11424\delta^4+117776\delta^3+41184\delta^2+503487\delta-255123\ec\\
z^{(4)}_{B,2}(\delta)={}&11424\delta^4+117776\delta^3+19152\delta^2+438615\delta-251451\ec\\
z^{(4)}_{C,2}(\delta)={}&11424\delta^4+117776\delta^3+24048\delta^2+480231\delta-170667\ec\\
v^{(4)}_{2}(\delta)={}&468\delta^5+24165\delta^4-33740\delta^3-6006\delta^2-3240\delta+8316\ec
}
and
\es{f4data3}{
\frac{\langle f^{(4)}\rangle_{A,\ell=\delta-5}}{\langle f^{(0)}\rangle_{A,\ell=\delta-5}}={}&\frac{\delta^6}{2}\zeta_3^2-\frac{3\delta^5}{2}\zeta_5+\frac{p^{(4)}_{A,3}(\delta)}{28200960000Q(\delta)}-\frac{\delta^3\,z^{(4)}_{A,3}(\delta)}{489600Q(\delta)}\zeta_3+\frac{v^{(4)}_{3}(\delta)}{7650Q(\delta)}\,x\\
&\quad-\frac{\delta^3\,w^{(4)}_{3}(\delta)}{17Q(\delta)}\zeta_3\,x\ec\\
\frac{\langle f^{(4)}\rangle_{D,\ell=\delta-5}}{\langle f^{(0)}\rangle_{D,\ell=\delta-5}}={}&\frac{\delta^6}{2}\zeta_3^2-\frac{3\delta^5}{2}\zeta_5+\frac{p^{(4)}_{D,3}(\delta)}{28200960000Q(\delta)}-\frac{\delta^3\,z^{(4)}_{D,3}(\delta)}{489600Q(\delta)}\zeta_3+\frac{v^{(4)}_{3}(\delta)}{7650Q(\delta)}\,x\\
&\quad-\frac{\delta^3\,w^{(4)}_{3}(\delta)}{17Q(\delta)}\zeta_3\,x\ec\\
\frac{\langle f^{(4)}\rangle_{B,\ell=\delta-\frac92}}{\langle f^{(0)}\rangle_{B,\ell=\delta-\frac92}}={}&\frac{\delta^6}{2}\zeta_3^2-\frac{3\delta^5}{2}\zeta_5+\frac{p^{(4)}_{B,3}(\delta)}{28200960000Q(\delta)}-\frac{\delta^3\,z^{(4)}_{B,3}(\delta)}{489600Q(\delta)}\zeta_3+\frac{v^{(4)}_{3}(\delta)}{7650Q(\delta)}\,x\\
&\quad-\frac{\delta^3\,w^{(4)}_{3}(\delta)}{17Q(\delta)}\zeta_3\,x\ec\\
\frac{\langle f^{(4)}\rangle_{C,\ell=\delta-\frac{11}2}}{\langle f^{(0)}\rangle_{C,\ell=\delta-\frac{11}2}}={}&\frac{\delta^6}{2}\zeta_3^2-\frac{3\delta^5}{2}\zeta_5+\frac{p^{(4)}_{C,3}(\delta)}{28200960000Q(\delta)}-\frac{\delta^3\,z^{(4)}_{C,3}(\delta)}{489600Q(\delta)}\zeta_3+\frac{v^{(4)}_{3}(\delta)}{7650Q(\delta)}\,x\\
&\quad-\frac{\delta^3\,w^{(4)}_{3}(\delta)}{17Q(\delta)}\zeta_3\,x\ec
}
where
\es{f4data3aux}{
p^{(4)}_{A,3}(\delta)={}&23990400000\delta^9+921068160000\delta^8+7984394758400\delta^7\\
&\quad+1665338161088\delta^6+14628107375392\delta^5-87780160421600\delta^4\\
&\quad-135799141421625\delta^3-114859775454750\delta^2-523039289866875\delta\\
&\quad+1189947459881250\ec\\
p^{(4)}_{D,3}(\delta)={}&23990400000\delta^9+921068160000\delta^8+7984394758400\delta^7\\
&\quad+1711605361088\delta^6+15216582095392\delta^5-84651907244000\delta^4\\
&\quad-126056264397225\delta^3-94696072530750\delta^2-679472947996875\delta\\
&\quad+1047187122581250\ec\\
p^{(4)}_{B,3}(\delta)={}&23990400000\delta^9+921068160000\delta^8+7891860358400\delta^7\\
&\quad+204910321088\delta^6+13772305180192\delta^5-81022435246400\delta^4\\
&\quad-125727060233625\delta^3+13273737365250\delta^2-675905228206875\delta\\
&\quad+799350118481250\ec\\
p^{(4)}_{C,3}(\delta)={}&23990400000\delta^9+921068160000\delta^8+7912423558400\delta^7\\
&\quad+544301041088\delta^6+16563826165792\delta^5-72631011689600\delta^4\\
&\quad-118826673941625\delta^3-78416648049150\delta^2-656691655282875\delta\\
&\quad+884255442761250\ec\\
z^{(4)}_{A,3}(\delta)={}&1428000\delta^6+29586800\delta^5+88765424\delta^4+177707131\delta^3\\
&\quad+447616810\delta^2-885862575\delta-1503195750\ec\\
z^{(4)}_{D,3}(\delta)={}&1428000\delta^6+29586800\delta^5+88765424\delta^4+179084131\delta^3\\
&\quad+458082010\delta^2-850886775\delta-1483917750\ec\\
z^{(4)}_{B,3}(\delta)={}&1428000\delta^6+29586800\delta^5+86011424\delta^4+163814731\delta^3\\
&\quad+431154010\delta^2-745653375\delta-1404663750\ec\\
z^{(4)}_{C,3}(\delta)={}&1428000\delta^6+29586800\delta^5+86623424\delta^4+170607931\delta^3\\
&\quad+462978010\delta^2-682678575\delta-1374675750\ec\\
v^{(4)}_{3}(\delta)={}&58500\delta^7+6214725\delta^6+18810853\delta^5-49670309\delta^4\\
&\quad-63920059\delta^3-73005790\delta^2+36085500\delta+71820000\ec\\
w^{(4)}_{3}(\delta)={}&720\delta^4+11437\delta^3+41158\delta^2-57865\delta-37450\ed
}
The coefficients of $\zeta_3^2$ and $\zeta_5$ are the same on every trajectory, and those of $x$ and $\zeta_3x$ are the same for the four families on each trajectory.

\subsection{\texorpdfstring{$\langle f^{(0)}(\hat\tau^{(2)})^2\rangle$}{<f(0) tau(2)^2>}}

On the first three trajectories
\es{s22data1}{
\frac{\langle f^{(0)}(\hat\tau^{(2)})^2\rangle_{A,\ell=\delta-1}}{f^{(0)}_{A,\ell=\delta-1}}={}&\frac{9\delta^2(\delta-1)^2}{16}\ec\\
\frac{\langle f^{(0)}(\hat\tau^{(2)})^2\rangle_{B,\ell=\delta-\frac12}}{f^{(0)}_{B,\ell=\delta-\frac12}}={}&\frac{(6\delta^2-4\delta+1)^2}{64}\ec\\
\frac{\langle f^{(0)}(\hat\tau^{(2)})^2\rangle_{C,\ell=\delta-\frac32}}{f^{(0)}_{C,\ell=\delta-\frac32}}={}&\frac{(6\delta^2-8\delta+3)^2}{64}\ec
}
\es{s22data2}{
\frac{\langle f^{(0)}(\hat\tau^{(2)})^2\rangle_{A,\ell=\delta-3}}{\langle f^{(0)}\rangle_{A,\ell=\delta-3}}={}&\frac{p^{(s)}_{A,2}(\delta)}{2448(\delta+3)}+\frac{4(2\delta-3)(103\delta-12)}{51(\delta+3)}\,x\ec\\
\frac{\langle f^{(0)}(\hat\tau^{(2)})^2\rangle_{B,\ell=\delta-\frac52}}{\langle f^{(0)}\rangle_{B,\ell=\delta-\frac52}}={}&\frac{p^{(s)}_{B,2}(\delta)}{9792(\delta+3)}+\frac{4(2\delta-3)(103\delta-12)}{51(\delta+3)}\,x\ec\\
\frac{\langle f^{(0)}(\hat\tau^{(2)})^2\rangle_{C,\ell=\delta-\frac72}}{\langle f^{(0)}\rangle_{C,\ell=\delta-\frac72}}={}&\frac{p^{(s)}_{C,2}(\delta)}{9792(\delta+3)}+\frac{4(2\delta-3)(103\delta-12)}{51(\delta+3)}\,x\ec
}
where
\es{s22data2aux}{
p^{(s)}_{A,2}(\delta)={}&1377\delta^5+2601\delta^4-13345\delta^3+33387\delta^2-28368\delta-7668\ec\\
p^{(s)}_{B,2}(\delta)={}&5508\delta^5+14076\delta^4-49300\delta^3+108252\delta^2-112095\delta-8181\ec\\
p^{(s)}_{C,2}(\delta)={}&5508\delta^5+6732\delta^4-48892\delta^3+174348\delta^2-167583\delta-2061\ec
}
and
\es{s22data3}{
\frac{\langle f^{(0)}(\hat\tau^{(2)})^2\rangle_{A,\ell=\delta-5}}{\langle f^{(0)}\rangle_{A,\ell=\delta-5}}={}&\frac{p^{(s)}_{A,3}(\delta)}{61200Q(\delta)}+\frac{8(2\delta-5)(2575\delta^3+18029\delta^2-2684\delta-1680)}{255Q(\delta)}\,x\ec\\
\frac{\langle f^{(0)}(\hat\tau^{(2)})^2\rangle_{B,\ell=\delta-\frac92}}{\langle f^{(0)}\rangle_{B,\ell=\delta-\frac92}}={}&\frac{p^{(s)}_{B,3}(\delta)}{244800Q(\delta)}+\frac{8(2\delta-5)(2575\delta^3+18029\delta^2-2684\delta-1680)}{255Q(\delta)}\,x\ec\\
\frac{\langle f^{(0)}(\hat\tau^{(2)})^2\rangle_{C,\ell=\delta-\frac{11}2}}{\langle f^{(0)}\rangle_{C,\ell=\delta-\frac{11}2}}={}&\frac{p^{(s)}_{C,3}(\delta)}{244800Q(\delta)}+\frac{8(2\delta-5)(2575\delta^3+18029\delta^2-2684\delta-1680)}{255Q(\delta)}\,x\ec
}
where
\es{s22data3aux}{
p^{(s)}_{A,3}(\delta)={}&172125\delta^7+1269900\delta^6+1384480\delta^5-5865386\delta^4\\
&\quad+41554451\delta^3-91749730\delta^2-15501600\delta-17892000\ec\\
p^{(s)}_{B,3}(\delta)={}&688500\delta^7+5538600\delta^6+7445320\delta^5-26142104\delta^4\\
&\quad+123590729\delta^3-366590410\delta^2-11234625\delta+40083750\ec\\
p^{(s)}_{C,3}(\delta)={}&688500\delta^7+4620600\delta^6+4701520\delta^5-14120384\delta^4\\
&\quad+219230009\delta^3-405711490\delta^2-7997145\delta-141129450\ec
}
with $\langle f^{(0)}(\hat\tau^{(2)})^2\rangle_D=\frac13\langle f^{(0)}(\hat\tau^{(2)})^2\rangle_A$.
Together with $\langle f^{(0)}\hat\tau^{(2)}\rangle$, these give the variance of $\hat\tau^{(2)}$ over the degenerate operators that we use in Section~\ref{sec:var}.

\subsection{\texorpdfstring{$\langle f^{(0)}\hat\tau^{(4)}\rangle+\langle f^{(2)}\hat\tau^{(2)}\rangle$}{<f(0) tau(4)> + <f(2) tau(2)>}}

On the first three trajectories this sum, which we write as one bracket, is
\es{qpdata1}{
\frac{\langle f^{(0)}\hat\tau^{(4)}+f^{(2)}\hat\tau^{(2)}\rangle_{A,\ell=\delta-1}}{f^{(0)}_{A,\ell=\delta-1}}={}&-\frac{\delta\,p^{(k)}_{A,1}(\delta)}{8704}+\frac{3\delta^3(\delta-2)(\delta+1)}{4}\zeta_3-\frac{\delta^2(19\delta-11)}{17}\,x-2\delta^3\zeta_3\,x\ec\\
\frac{\langle f^{(0)}\hat\tau^{(4)}+f^{(2)}\hat\tau^{(2)}\rangle_{D,\ell=\delta-1}}{f^{(0)}_{D,\ell=\delta-1}}={}&-\frac{\delta\,p^{(k)}_{D,1}(\delta)}{8704}+\frac{3\delta^3(\delta-2)(\delta+1)}{4}\zeta_3-\frac{\delta^2(19\delta-11)}{17}\,x-2\delta^3\zeta_3\,x\ec\\
\frac{\langle f^{(0)}\hat\tau^{(4)}+f^{(2)}\hat\tau^{(2)}\rangle_{B,\ell=\delta-\frac12}}{f^{(0)}_{B,\ell=\delta-\frac12}}={}&-\frac{p^{(k)}_{B,1}(\delta)}{52224}+\frac{\delta^3(6\delta^2-4\delta-11)}{8}\zeta_3-\frac{\delta^2(19\delta-11)}{17}\,x-2\delta^3\zeta_3\,x\ec\\
\frac{\langle f^{(0)}\hat\tau^{(4)}+f^{(2)}\hat\tau^{(2)}\rangle_{C,\ell=\delta-\frac32}}{f^{(0)}_{C,\ell=\delta-\frac32}}={}&-\frac{p^{(k)}_{C,1}(\delta)}{52224}+\frac{\delta^3(6\delta^2-8\delta-9)}{8}\zeta_3-\frac{\delta^2(19\delta-11)}{17}\,x-2\delta^3\zeta_3\,x\ec
}
where
\es{qpdata1aux}{
p^{(k)}_{A,1}(\delta)={}&3808\delta^4-2176\delta^3+6208\delta^2-12163\delta+7395\ec\\
p^{(k)}_{D,1}(\delta)={}&3808\delta^4-2176\delta^3+6208\delta^2-8491\delta+3723\ec\\
p^{(k)}_{B,1}(\delta)={}&22848\delta^5-5440\delta^4-17696\delta^3-56930\delta^2+22508\delta-6987\ec\\
p^{(k)}_{C,1}(\delta)={}&22848\delta^5-20672\delta^4+29088\delta^3-38434\delta^2-14280\delta+8415\ec
}
\es{qpdata2}{
\frac{\langle f^{(0)}\hat\tau^{(4)}+f^{(2)}\hat\tau^{(2)}\rangle_{A,\ell=\delta-3}}{\langle f^{(0)}\rangle_{A,\ell=\delta-3}}={}&-\frac{p^{(k)}_{A,2}(\delta)}{78336(\delta+3)}+\frac{\delta^3(9\delta^3+22\delta^2-63\delta-36)}{12(\delta+3)}\zeta_3\\
&\quad-\frac{v^{(k)}_{2}(\delta)}{153(\delta+3)}\,x-2\delta^3\zeta_3\,x\ec\\
\frac{\langle f^{(0)}\hat\tau^{(4)}+f^{(2)}\hat\tau^{(2)}\rangle_{D,\ell=\delta-3}}{\langle f^{(0)}\rangle_{D,\ell=\delta-3}}={}&-\frac{p^{(k)}_{D,2}(\delta)}{78336(\delta+3)}+\frac{\delta^3(9\delta^3+22\delta^2-63\delta-36)}{12(\delta+3)}\zeta_3\\
&\quad-\frac{v^{(k)}_{2}(\delta)}{153(\delta+3)}\,x-2\delta^3\zeta_3\,x\ec\\
\frac{\langle f^{(0)}\hat\tau^{(4)}+f^{(2)}\hat\tau^{(2)}\rangle_{B,\ell=\delta-\frac52}}{\langle f^{(0)}\rangle_{B,\ell=\delta-\frac52}}={}&-\frac{p^{(k)}_{B,2}(\delta)}{156672(\delta+3)}+\frac{\delta^3(18\delta^3+50\delta^2-117\delta-99)}{24(\delta+3)}\zeta_3\\
&\quad-\frac{v^{(k)}_{2}(\delta)}{153(\delta+3)}\,x-2\delta^3\zeta_3\,x\ec\\
\frac{\langle f^{(0)}\hat\tau^{(4)}+f^{(2)}\hat\tau^{(2)}\rangle_{C,\ell=\delta-\frac72}}{\langle f^{(0)}\rangle_{C,\ell=\delta-\frac72}}={}&-\frac{p^{(k)}_{C,2}(\delta)}{156672(\delta+3)}+\frac{\delta^3(18\delta^3+38\delta^2-123\delta-9)}{24(\delta+3)}\zeta_3\\
&\quad-\frac{v^{(k)}_{2}(\delta)}{153(\delta+3)}\,x-2\delta^3\zeta_3\,x\ec
}
where
\es{qpdata2aux}{
p^{(k)}_{A,2}(\delta)={}&34272\delta^6+297568\delta^5-357024\delta^4+1327589\delta^3-1712994\delta^2\\
&\quad+686727\delta-1584630\ec\\
p^{(k)}_{D,2}(\delta)={}&34272\delta^6+297568\delta^5-357024\delta^4+1360637\delta^3-1632210\delta^2\\
&\quad+521487\delta-1518534\ec\\
p^{(k)}_{B,2}(\delta)={}&68544\delta^6+617984\delta^5-723296\delta^4+2217530\delta^3-2601318\delta^2\\
&\quad-1316133\delta-557091\ec\\
p^{(k)}_{C,2}(\delta)={}&68544\delta^6+572288\delta^5-894112\delta^4+3307706\delta^3-3059842\delta^2\\
&\quad+431229\delta-2733057\ec\\
v^{(k)}_{2}(\delta)={}&171\delta^4+6284\delta^3-6396\delta^2-5211\delta+1728\ec
}
and
\es{qpdata3}{
\frac{\langle f^{(0)}\hat\tau^{(4)}+f^{(2)}\hat\tau^{(2)}\rangle_{A,\ell=\delta-5}}{\langle f^{(0)}\rangle_{A,\ell=\delta-5}}={}&-\frac{p^{(k)}_{A,3}(\delta)}{29376000Q(\delta)}+\frac{\delta^3\,z^{(k)}_{A,3}(\delta)}{60Q(\delta)}\zeta_3-\frac{v^{(k)}_{3}(\delta)}{3825Q(\delta)}\,x-2\delta^3\zeta_3\,x\ec\\
\frac{\langle f^{(0)}\hat\tau^{(4)}+f^{(2)}\hat\tau^{(2)}\rangle_{D,\ell=\delta-5}}{\langle f^{(0)}\rangle_{D,\ell=\delta-5}}={}&-\frac{p^{(k)}_{D,3}(\delta)}{29376000Q(\delta)}+\frac{\delta^3\,z^{(k)}_{D,3}(\delta)}{60Q(\delta)}\zeta_3-\frac{v^{(k)}_{3}(\delta)}{3825Q(\delta)}\,x-2\delta^3\zeta_3\,x\ec\\
\frac{\langle f^{(0)}\hat\tau^{(4)}+f^{(2)}\hat\tau^{(2)}\rangle_{B,\ell=\delta-\frac92}}{\langle f^{(0)}\rangle_{B,\ell=\delta-\frac92}}={}&-\frac{p^{(k)}_{B,3}(\delta)}{58752000Q(\delta)}+\frac{\delta^3\,z^{(k)}_{B,3}(\delta)}{120Q(\delta)}\zeta_3-\frac{v^{(k)}_{3}(\delta)}{3825Q(\delta)}\,x-2\delta^3\zeta_3\,x\ec\\
\frac{\langle f^{(0)}\hat\tau^{(4)}+f^{(2)}\hat\tau^{(2)}\rangle_{C,\ell=\delta-\frac{11}2}}{\langle f^{(0)}\rangle_{C,\ell=\delta-\frac{11}2}}={}&-\frac{p^{(k)}_{C,3}(\delta)}{58752000Q(\delta)}+\frac{\delta^3\,z^{(k)}_{C,3}(\delta)}{120Q(\delta)}\zeta_3-\frac{v^{(k)}_{3}(\delta)}{3825Q(\delta)}\,x-2\delta^3\zeta_3\,x\ec
}
where
\es{qpdata3aux}{
p^{(k)}_{A,3}(\delta)={}&64260000\delta^8+1255416000\delta^7+2712611680\delta^6-643158593\delta^5\\
&\quad+21671778923\delta^4-54454590865\delta^3-53379965475\delta^2\\
&\quad-133748502750\delta-17024175000\ec\\
p^{(k)}_{D,3}(\delta)={}&64260000\delta^8+1255416000\delta^7+2712611680\delta^6-581193593\delta^5\\
&\quad+22135827923\delta^4-53418811465\delta^3-55027132875\delta^2\\
&\quad-132242064750\delta-18180855000\ec\\
p^{(k)}_{B,3}(\delta)={}&128520000\delta^8+2553672000\delta^7+5768147360\delta^6-2832192466\delta^5\\
&\quad+37482798496\delta^4-99461403425\delta^3-183993254850\delta^2\\
&\quad-132289700625\delta+170037393750\ec\\
p^{(k)}_{C,3}(\delta)={}&128520000\delta^8+2467992000\delta^7+4727339360\delta^6+212842094\delta^5\\
&\quad+55919948236\delta^4-90058068815\delta^3-102018290610\delta^2\\
&\quad-291934896075\delta-268455174750\ec\\
z^{(k)}_{A,3}(\delta)={}&225\delta^5+1685\delta^4+3311\delta^3-9401\delta^2-5960\delta-10500\ec\\
z^{(k)}_{D,3}(\delta)={}&225\delta^5+1685\delta^4+3311\delta^3-9401\delta^2-5960\delta-10500\ec\\
z^{(k)}_{B,3}(\delta)={}&450\delta^5+3520\delta^4+7237\delta^3-18982\delta^2-23155\delta-28350\ec\\
z^{(k)}_{C,3}(\delta)={}&450\delta^5+3220\delta^4+6307\delta^3-16342\delta^2+6935\delta-9450\ec\\
v^{(k)}_{3}(\delta)={}&21375\delta^6+1617575\delta^5+6181637\delta^4-12845147\delta^3\\
&\quad-30786920\delta^2+6597900\delta+8064000\ed
}
On the leading trajectories the two terms are fixed separately, with $\langle f^{(2)}\hat\tau^{(2)}\rangle=f^{(2)}\hat\tau^{(2)}$ and $\hat\tau^{(4)}$ given in~\eqref{tau4}.

\bibliographystyle{JHEP}
\bibliography{ABJMVen}

\end{document}